\pdfoutput=1
\documentclass[11pt]{article}
\usepackage[margin=1in]{geometry}
\usepackage{amsmath,amssymb,amsthm,booktabs,enumitem,xcolor}
\usepackage{pgfplots}
\pgfplotsset{compat=1.16}
\usetikzlibrary{arrows.meta}
\usepackage[colorlinks=true,linkcolor=blue!50!black,citecolor=blue!50!black,urlcolor=blue!50!black]{hyperref}
\newtheorem{theorem}{Theorem}
\newtheorem{lemma}[theorem]{Lemma}
\newtheorem{proposition}[theorem]{Proposition}
\newtheorem{corollary}[theorem]{Corollary}
\theoremstyle{definition}\newtheorem{definition}[theorem]{Definition}
\theoremstyle{remark}\newtheorem{remark}[theorem]{Remark}
\newcommand{\idea}[1]{\paragraph{#1}}
\newcommand{\step}[2]{\medskip\noindent\textbf{Step #1: #2.}}
\newcommand{\E}{\mathbb{E}}
\newcommand{\A}{\mathcal{A}}
\setlist{itemsep=2pt,topsep=4pt}
\title{The Exact Welfare Guarantee of Buyer-Offering\\ with a Reserve in Bilateral Trade}
\author{Saurav Bellam\\ \small The University of Texas at Austin\\ \small \texttt{sauravbellam@utexas.edu}
\and Kensei Nara\\ \small Seikei University\\ \small \texttt{kensei.nara11@gmail.com}}
\date{December 2026}
\begin{document}
\maketitle

\begin{abstract}
In bilateral trade, the best fixed price guarantees about $0.738$ of the optimal social welfare. Dobzinski and Shaulker (2026) showed that a simple mechanism does better: the buyer makes a take-it-or-leave-it offer, but may not offer less than a reserve price chosen by the designer. We determine its guarantee exactly. For every pair of independent distributions of the seller's cost and the buyer's value, some reserve obtains at least a $\rho^\ast=0.80150\ldots$ fraction of the optimal welfare, and no larger constant has this property. The constant has a closed form in terms of the exponential integral; the best previous lower bound was $0.784$.
In the worst case the seller's costs follow an equal-revenue law, so that a high buyer type offers exactly the reserve, whatever it is, and lower buyer types are distributed so that every reserve loses the same welfare. To prove that nothing is worse, we show that every seller has a best randomized reserve, which uses the seller's distribution alone and is the fixed point of a contraction; that a worst pair of distributions exists, with a single buyer value above all costs; and that a worst seller makes this buyer offer the reserve. The last step is computer-assisted: three finite families of inequalities are certified in exact integer arithmetic.
A reserve is also the best restriction of the buyer's offers: no set of allowed prices guarantees more than $\rho^\ast$. By a characterization of Dobzinski and Shaulker, $\rho^\ast$ is therefore the best welfare guarantee among deterministic, Bayesian incentive compatible, ex post individually rational, budget-balanced mechanisms in which the seller has a dominant strategy. Against sellers with at most three costs the guarantee is $0.8496\ldots$, the value of the three-point version of the worst instance; this equality is formalized in Lean~4. With four costs that version is no longer worst.
\end{abstract}

\section{Introduction}\label{sec:intro}

A seller owns an item that is worth a private cost $c$ to him, and a buyer values it at a private value $v$; the two are drawn independently from known distributions. Whenever $v>c$ the item should change hands, and by the theorem of Myerson and Satterthwaite~\cite{MS83} no mechanism that is individually rational, incentive compatible and budget balanced achieves this in general. A large literature asks how much of the optimal \emph{social welfare}, the value of whoever ends up with the item, simple mechanisms can guarantee.

Two mechanisms have served as benchmarks. Under a \emph{fixed price} the designer posts a price and trade takes place if both parties agree; the best fixed price guarantees exactly a $0.73802\ldots$ fraction of the optimal welfare~\cite{JGC26,LDYSLZ26}, a value approached in a series of papers~\cite{BD21,KPV22,LRW23,CW23,GdK26}. Under the \emph{buyer's offer} the buyer names a take-it-or-leave-it price; she shades her offer, and the guarantee is $1-1/e$~\cite{DS24}. Dobzinski and Shaulker~\cite{DS26} combined the two: the designer announces a \emph{reserve} $r$, the buyer may offer any price $p\ge r$, and the seller accepts if the price covers his cost. The seller keeps a dominant strategy. They proved that some reserve always obtains a $0.746$ fraction of the optimal welfare, which made \emph{buyer-offering with a reserve} the first mechanism shown to beat every fixed price.

How much can it guarantee? A lower bound alone does not say: it leaves open whether a better analysis, or a better rule for choosing the reserve, would give more. A preprint of the first author~\cite{Bel26} proved the lower bound $0.784$ and, in its versions~1 and~2, described an instance on which no reserve obtains more than a constant $\rho^\ast=0.8015\ldots$; it asked whether $\rho^\ast$ is the answer. It is. This paper contains both halves: the instance, with its proof, and the proof that nothing is worse.

\begin{theorem}\label{thm:main}
Let $\gamma=\inf_{F,G}\sup_{r\ge0}W_r(F,G)/W^\ast(F,G)$ be the welfare guarantee of buyer-offering with a reserve, where the infimum is over all pairs of independent distributions on $[0,\infty)$ with finite means and positive first-best welfare.
\begin{enumerate}[label=(\alph*)]
\item $\gamma=\rho^\ast=0.801503735134186\ldots$, the smallest value of the instances of Section~\ref{sec:ub}. This holds for every rule by which the buyer breaks ties.
\item With ties broken against welfare, the infimum is attained by an instance of Section~\ref{sec:ub}.
\item For every seller distribution $F$ with positive mean there is a probability measure $\mu_F$ on reserves, determined by $F$ alone, under which every single buyer value $v$ loses at most a $1-\rho^\ast$ fraction of its first-best welfare in expectation.
\end{enumerate}
\end{theorem}

\begin{corollary}[A reserve is the best set of allowed prices]\label{cor:menus}
Let the designer choose an arbitrary set $P\subseteq[0,\infty)$ of allowed prices in place of a reserve: the buyer stays out or offers a price in $P$, and the seller accepts if the price covers his cost. Write $W_P(F,G)$ for the resulting welfare. Then
\[\inf_{F,G}\ \sup_{P}\ \frac{W_P(F,G)}{W^\ast(F,G)}\ =\ \rho^\ast\]
for every rule by which the buyer breaks ties, where the supremum is over the sets $P$ in which every buyer value has a best choice.
\end{corollary}

A reserve $r$ is the set $[r,\infty)$ and a fixed price $p$ is the set $\{p\}$, so the corollary covers both benchmarks and everything between them, for example a finite list of prices. Its meaning goes beyond offers. The mechanisms studied by Dobzinski and Shaulker~\cite{DS26} are ex post individually rational and budget balanced. Among these they show~\cite[Proposition~2.6]{DS26} that every deterministic, Bayesian incentive compatible mechanism in which the seller has a dominant strategy can be implemented by letting the buyer choose from a set of take-it-or-leave-it prices. Hence \emph{among deterministic, Bayesian incentive compatible, ex post individually rational, budget-balanced mechanisms in which the seller has a dominant strategy, the best welfare guarantee is exactly $\rho^\ast$, and a reserve attains it.} This settles, for deterministic mechanisms and for this side of the market, the question of~\cite{DS26} about the exact guarantee of mechanisms in which one party has a dominant strategy. The proof is short once Theorem~\ref{thm:main} and the worst instance are available (Appendix~\ref{app:ub}): if the value of the high buyer of that instance is lowered slightly, every buyer strictly prefers the lowest price that a set allows, so the set acts like a reserve at that price.

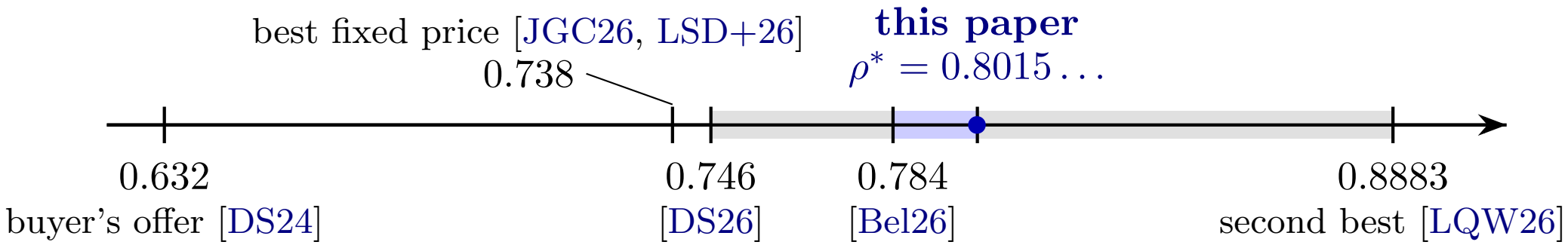
\begin{figure}[ht]
\centering
\begin{tikzpicture}[x=42cm,y=1cm,font=\small]
\draw[thick,-{Stealth[length=2.5mm]}] (0,0)--(0.292,0);
\fill[black!12] (0.126,-0.12) rectangle (0.2683,0.12);
\fill[blue!20] (0.164,-0.12) rectangle (0.1816,0.12);
\draw[thick] (0,0)--(0.292,0);
\foreach \x in {0.012,0.118,0.126,0.164,0.1816,0.2683} \draw[thick] (\x,-0.16)--(\x,0.16);
\fill[blue!70!black] (0.1815,0) circle (2.2pt);
\node[below,align=center] at (0.012,-0.2) {$0.632$\\[-1pt]\footnotesize buyer's offer~\cite{DS24}};
\node[above,align=center] at (0.088,0.2) {\footnotesize best fixed price~\cite{JGC26,LDYSLZ26}\\[-1pt]$0.738$};
\draw[thin] (0.100,0.45)--(0.118,0.18);
\node[below,align=center] at (0.126,-0.2) {$0.746$\\[-1pt]\footnotesize \cite{DS26}};
\node[below,align=center] at (0.166,-0.2) {$0.784$\\[-1pt]\footnotesize \cite{Bel26}};
\node[above,align=center,blue!50!black] at (0.1815,0.2) {\textbf{this paper}\\[-1pt]$\rho^\ast=0.8015\ldots$};
\node[below,align=center] at (0.2683,-0.2) {$0.8883$\\[-1pt]\footnotesize second best~\cite{LQW26}};
\end{tikzpicture}
\caption{Welfare guarantees in bilateral trade, as fractions of the optimal welfare. The lower bound $0.784$ for buyer-offering with a reserve is from~\cite{Bel26}; the guarantee equals $\rho^\ast$ (light blue: the interval between the two). The grey band is the range $[0.746,\,0.8883]$ in which the guarantee was known to lie before~\cite{Bel26}: between the bound of~\cite{DS26} and the second best.}
\label{fig:line}
\end{figure}

Figure~\ref{fig:line} places this value among the known guarantees.

\paragraph{What the exact value tells us.} A lower bound says that a mechanism is at least so good. Only a matching instance says why it is not better, and what a designer should do about it. The three parts of Theorem~\ref{thm:main} answer three questions of this kind.
\begin{itemize}
\item \emph{How far does a reserve price go?} Adding a reserve to the buyer's offer is a small step beyond a fixed price, and it keeps a dominant strategy for the seller. The best fixed price guarantees $0.738$ and the second best, which bounds every mechanism of this kind, guarantees $0.8883$~\cite{LQW26}. The reserve closes $0.063$ of this gap of $0.150$, about two fifths, and no rule for choosing the reserve closes more. By Corollary~\ref{cor:menus} no other set of allowed prices closes more either. Within the Bayesian incentive compatible, ex post individually rational, budget-balanced mechanisms of~\cite{DS26}, the remaining $0.087$ therefore requires randomization, a dominant strategy for the buyer in place of the seller, or no dominant strategy at all.
\item \emph{What limits it?} Part~(b) identifies the obstacle: a seller with an equal-revenue law, against whom a buyer with a high value shades her offer all the way down to the reserve, whatever the reserve is. The worst case is one explicit family with two parameters. A mechanism that is to do better has to stop this buyer from shading, and a reserve alone cannot.
\item \emph{What should the designer do?} By part~(c) the optimal reserve is random and depends on the seller's distribution alone, so the designer needs no information about the buyer. Randomization is essential here: a single deterministic reserve chosen from the seller's distribution guarantees at most $0.7159$~\cite{DS26}, which is less than the best fixed price.
\end{itemize}
The proof also provides two tools that are not tied to this constant: the best randomized reserve of a seller as the fixed point of a contraction, which replaces a minimax argument by a construction, and a way to compare two sellers reserve by reserve on the scale of first-best gains. With the fixed price~\cite{JGC26,LDYSLZ26} and the buyer's offer~\cite{DS24}, this is one of the few simple mechanisms whose welfare guarantee is known exactly, and the first of them that beats every fixed price. (The second best also beats every fixed price, and its worst-case ratio is known exactly~\cite{LQW26}; but it is the optimal mechanism for each pair of distributions and not a simple rule.)

\paragraph{The trade-off, and the worst instance.} A reserve trades off two losses. A \emph{high} reserve shuts out the buyers whose values lie below it. A \emph{low} reserve lets a buyer with a high value make a low offer, which the sellers with intermediate costs reject. To defeat every reserve an instance needs both losses at every price, in the right proportion. In the instance of Section~\ref{sec:ub} the seller's costs follow an equal-revenue law on an interval, so that a buyer with one high value $H$ is indifferent among all prices of the interval: whatever reserve is chosen there, she offers exactly the reserve and misses all the costs above it. Below her there is a density of low buyer types, chosen so that raising the reserve shuts out new buyers at exactly the rate at which it repairs the high buyer's offer. Every reserve then loses the same welfare. Two parameters remain, and the best choice gives $\rho^\ast$.

\paragraph{Why nothing is worse: three steps.} The lower bound of~\cite{Bel26} chooses the reserve from a few summary statistics of the seller's distribution, and numerically such rules stop near $0.785$. Our proof uses the whole distribution.

\emph{(1) Every seller has a best randomized reserve.} For a fixed seller, the welfare lost under a reserve and the first-best welfare are linear in the buyer's distribution. So if one \emph{random} reserve loses at most a $\lambda$ fraction of the first-best welfare for every single buyer value, then for every buyer distribution some reserve in its support loses at most that fraction. A buyer inside the range of the costs is hurt by the reserves above her value, which shut her out; so her condition is a lower bound on the mass of the reserves below her value. Taking these lower bounds with equality from left to right defines a distribution function $N_\lambda$, the fixed point of a contraction (Proposition~\ref{prop:canon}). It is the smallest one that any admissible random reserve can have, and the seller admits a guarantee of $1-\lambda$ if and only if $N_\lambda\le1$: if $N_\lambda$ exceeds $1$ somewhere, an explicit buyer with finitely many values defeats every reserve. This extends the construction of~\cite{Bel26} for finitely many costs, and it replaces a minimax argument by a constructive one.

\emph{(2) A worst pair exists and has one high buyer value.} A compactness argument, in which the adverse tie-breaking rule supplies the needed semicontinuity, gives a worst pair. Cutting the seller's distribution from above shows that the buyer of a worst pair has values above the seller's largest cost $T$, and the criterion of step~(1) shows that one such value $H$ suffices (Lemma~\ref{lem:attain}). If this buyer offers the reserve under every reserve, that is, if $(H-s)F(s)$ is nonincreasing, a first-order argument over all such sellers has a bang-bang solution: $F$ is constant up to some cost and equal-revenue above it (Lemma~\ref{lem:oneswitch}). This is the seller of Section~\ref{sec:ub}.

\emph{(3) A worst seller makes the high buyer offer the reserve.} This is the heart of the proof. Suppose that under some reserves the high buyer strictly prefers a higher price. We build a second seller from her \emph{best attainable profit} at each reserve; against it, every buyer who trades offers the reserve. The two sellers are compared reserve by reserve, where a reserve is named by its first-best gains $z=E(r)$ and not by its price. On an interval of reserves on which the original high buyer bids above the reserve, the mechanism realizes more gains from her than the second seller would give, and the lower buyer types realize less; the first effect outweighs the second after averaging with the density of the best random reserve (Lemma~\ref{lem:bridge}). The comparison concerns the worst case only; it does not say that the second seller is worse at each reserve. One kind of interval, the one that starts where the random reserve starts, escapes this argument, and we exclude it by an estimate with three computer-checked certificates (Lemma~\ref{lem:startup}).

\paragraph{A secondary result: finitely many costs.} Write $\gamma_k$ for the guarantee against sellers with at most $k$ costs. The instance of Section~\ref{sec:ub} has a version with $k$ costs and $k$ buyer values; let $\rho_k$ be its smallest value. It was shown in~\cite{Bel26} that $\gamma_2=\rho_2=0.8706\ldots$ and conjectured that $\gamma_k=\rho_k$ for all $k$. We prove that $\gamma_3=\rho_3=0.8496\ldots$ and that $\gamma_4<\rho_4$ (Theorem~\ref{thm:finite}): with four costs the four-point version is not the worst instance. The canonical reserve of step~(1) is the tool for the lower bound; the result for three costs is formalized in Lean~4~\cite{Lean4} with Mathlib~\cite{Mathlib}, from the definition of the mechanism to the final statement.

\paragraph{Related work.} For welfare, Blumrosen and Dobzinski~\cite{BD21} showed that a randomized fixed price guarantees $1-1/e$; the guarantee of the best fixed price was narrowed in~\cite{KPV22,LRW23,CW23,GdK26} and determined in~\cite{JGC26,LDYSLZ26}. The buyer's offer guarantees $1-1/e$, even for correlated values~\cite{DS24}. For buyer-offering with a reserve, \cite{DS26} proved $0.746$ by bounding each of $19$ reserves separately against each buyer value, and \cite{Bel26} proved $0.784$ by bounding many reserves jointly for one seller; both choose the reserve by \emph{levels}, a scale on which the worst seller is not visible, and neither is tight. The upper bound $\rho^\ast$ first appeared in versions~1 and~2 of the preprint~\cite{Bel26}; it is presented here with its proof. That paper also contains the explicit lower bound $0.784$, the canonical reserve for finitely many costs and the reduction of the three-cost case to an explicit inequality, which we use, and results on gains from trade, for which buyer-offering with a reserve has no constant guarantee. In the worst case the second-best welfare is the fraction $0.8883$ (rounded) of the first best~\cite{LQW26}. For sellers with three costs, Jung proved the lower bounds $0.82$, for a cube of the seller's parameters~\cite{Jun26a}, and $0.835$, for all sellers with three costs~\cite{Jun26b}; Theorem~\ref{thm:finite} gives the exact value. For the mirror-image mechanism, in which the seller makes the offer and the designer caps the price, Jung~\cite{Jun26c} gives an instance on which every cap obtains less than $0.793291$ of the optimal welfare. His bound is for the convention that a seller whose best profit is zero stays out, and it holds however she breaks ties between offers with a positive profit. With this convention, which is the one of adverse ties here, a cap guarantees strictly less than a reserve. Babaioff, Nisan and Shaulker~\cite{BNS26} compare Bayesian, deterministic dominant-strategy and randomized dominant-strategy mechanisms for gains from trade when the mechanism may burn money.

\paragraph{Computer assistance.} The proof of Theorem~\ref{thm:main} is by hand except for one case of its last step (Theorem~\ref{thm:hand} says exactly which). That case rests on three estimates, each of which is a finite list of inequalities between rational numbers that a short program checks in exact integer arithmetic (Section~\ref{sec:cert}). The programs use no floating-point arithmetic and no numerical optimizer, and the three computations are repeated in Lean~4, where their success is checked by the kernel (Appendix~\ref{app:cert}). The constant $\rho^\ast$ is enclosed in ball arithmetic. Theorem~\ref{thm:finite} uses two certified polynomial inequalities, and its statement for three costs has a formal proof in Lean~4.

\section{Model and preliminaries}\label{sec:model}

\paragraph{Setting.} The seller has a private cost $c\ge0$ with distribution function $F$, and the buyer a private value $v\ge0$ with distribution $G$. They are independent and have finite means, and both distributions are known to the designer and to the buyer. The \emph{welfare} of an outcome is $v$ if trade occurs and $c$ otherwise; the first-best welfare is $W^\ast(F,G)=\E[\max(v,c)]$.

\begin{definition}[Buyer-offering with a reserve]
The designer announces a reserve $r\ge0$. The buyer, knowing $v$, either stays out or offers a price $p\ge r$. The seller accepts if and only if $c\le p$. The buyer's expected profit from offering $p$ is $(v-p)F(p)$ and from staying out it is $0$; she chooses an action that maximizes her profit.
\end{definition}
Since $F$ is nondecreasing and right-continuous, the profit $(v-p)F(p)$ is upper semicontinuous in $p$ on $[0,v]$, where $v-p\ge0$. (Above $v$ it need not be: there the profit is negative and jumps down where $F$ jumps up.) If $r\le v$ the profit therefore attains its maximum over $[r,v]$, and this is its maximum over all allowed prices, because a price above $v$ gives no positive profit. If $r>v$ no allowed price gives a positive profit, and staying out is optimal. We write $W_r(F,G)$ for the expected welfare under the reserve $r$. Unless we say otherwise, ties are broken \emph{against welfare}: among her optimal actions the buyer takes one with the smallest welfare. This is the lowest optimal price or, if the optimal profit is zero, staying out. Every other tie-breaking rule gives at least this welfare under every reserve, so lower bounds proved for adverse ties hold for all rules.

\paragraph{Notation.} Throughout, $m=\E[c]$,
\[E(x)=\E[(x-c)^+]=\int_0^xF(t)\,dt,\qquad w^\ast(x)=m+E(x)=\E[\max(x,c)],\]
so $E(x)$ is the first-best \emph{gain} of a buyer with value $x$ and $w^\ast(x)$ her first-best welfare, and $W^\ast=\int w^\ast\,dG$. We write $L(r,v)$ for the welfare lost by the value $v$ under the reserve $r$, with adverse ties, and $\lambda$ for a loss fraction, $\rho=1-\lambda$.

\paragraph{Three facts.} We use the following throughout.

\emph{(F1) Gains.} A buyer with value $v$ who trades at the price $p$ generates the expected gains $\E[(v-c)\mathbf 1_{c\le p}]=(v-p)F(p)+E(p)$: her profit plus the seller's expected surplus. Hence the gains under a reserve $r$ are at least her optimal profit plus $E(r)$ whenever she trades.

\emph{(F2) Losses.} If $r\ge v$ the buyer stays out and $L(r,v)=E(v)$. If $r<v$ and $E(v)>0$ her optimal profit is positive; let $p_r(v)$ be her lowest optimal price. Then $L(r,v)=\int_{(p_r(v),v)}(v-c)\,dF(c)$. As $r$ increases in $[0,v)$ the price $p_r(v)$ does not decrease: either the old price is still allowed, and then it is still the lowest optimal one, or all allowed prices are higher. So $L(\cdot,v)$ is nonincreasing on $[0,v)$.

\emph{(F3) One random reserve for all buyer values.} Fix $F$ and $\lambda\in(0,1)$, and suppose that a probability measure $\mu$ on reserves satisfies
\begin{equation}\label{eq:stark}\int L(r,v)\,d\mu(r)\ \le\ \lambda\,w^\ast(v)\qquad\text{for every value }v.\end{equation}
Then for every buyer distribution $G$ some reserve obtains at least $(1-\lambda)W^\ast(F,G)$: integrating~\eqref{eq:stark} over $v\sim G$ shows that the reserve drawn from $\mu$ loses at most $\lambda W^\ast$ in expectation.

\section{The upper bound}\label{sec:ub}

This section presents the instance on which no reserve obtains more than $\rho^\ast$. It first appeared in versions~1 and~2 of~\cite{Bel26}. The proof is in Appendix~\ref{app:ub}.

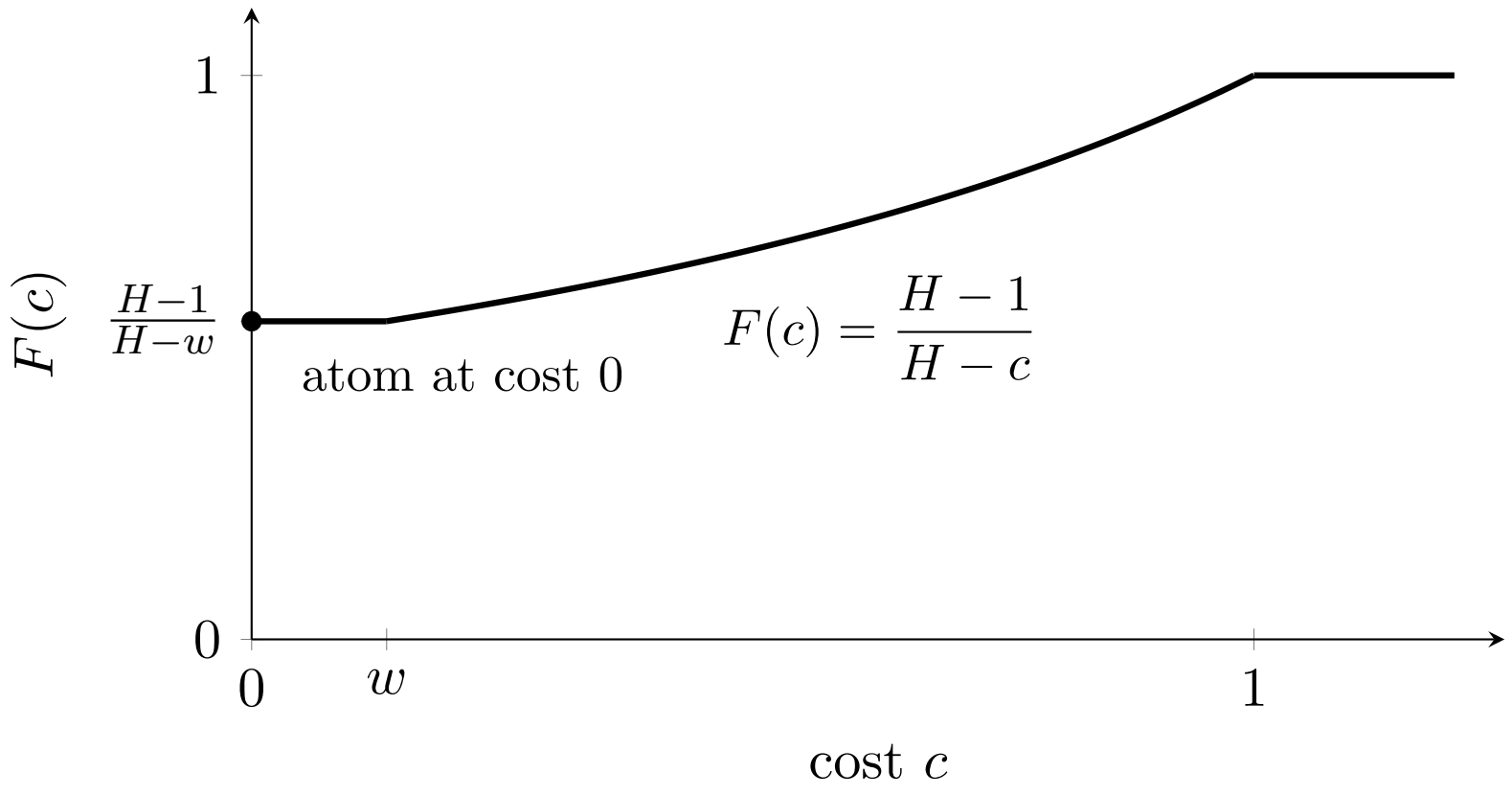
\begin{figure}[ht]
\centering
\begin{tikzpicture}
\begin{axis}[width=0.62\textwidth,height=0.36\textwidth,xmin=0,xmax=1.25,ymin=0,ymax=1.12,
 axis lines=left,xlabel={cost $c$},ylabel={$F(c)$},
 xtick={0,0.1347,1},xticklabels={$0$,$w$,$1$},ytick={0,0.564,1},yticklabels={$0$,$\frac{H-1}{H-w}$,$1$},clip=false]
\addplot[very thick,black] coordinates {(0,0.564) (0.1347,0.564)};
\addplot[domain=0.1347:1,samples=80,very thick,black] {1.1198/(2.1198-x)};
\addplot[very thick,black] coordinates {(1,1) (1.2,1)};
\addplot[only marks,mark=*,mark size=1.8pt] coordinates {(0,0.564)};
\node[font=\small,anchor=west] at (axis cs:0.03,0.47) {atom at cost $0$};
\node[font=\small,anchor=north west] at (axis cs:0.45,0.68) {$F(c)=\dfrac{H-1}{H-c}$};
\end{axis}
\end{tikzpicture}
\caption{The seller of Theorem~\ref{thm:ub}, drawn for the parameters $H_0$ and $w_0$ of Step~6 of its proof (Appendix~\ref{app:ub}). On $[w,1]$ the costs follow the equal-revenue law of the value $H$, so the buyer with value $H$ is indifferent between all prices in that range.}
\label{fig:ubseller}
\end{figure}

\idea{The idea: make every reserve equally bad.} A reserve fails if one of the two losses of Section~\ref{sec:intro} is large. To defeat all reserves at once the instance needs both losses at every price, in the right proportion.
\begin{itemize}
\item \emph{A buyer who always offers the reserve.} Take a buyer with a high value $H$ and a seller whose costs on $[w,1]$ follow the law $F(c)=\frac{H-1}{H-c}$ (Figure~\ref{fig:ubseller}). Then her profit $(H-p)F(p)=H-1$ is the same at every price in $[w,1]$. Whatever reserve $r$ the designer picks in this range she may offer exactly $r$, and she misses every seller whose cost lies above it. For this buyer a \emph{lower} reserve is worse.
\item \emph{Buyers who are shut out.} Add low buyers, with values spread over $[w,1]$ according to a density $\beta$. A reserve $r$ shuts out those below $r$. For these buyers a \emph{higher} reserve is worse.
\item \emph{Balance.} Choose $\beta$ so that, as the reserve rises, the welfare lost by shutting out low buyers grows at exactly the rate at which the high buyer's loss shrinks. Then every reserve in $[w,1]$ loses the same welfare $L$, the designer has no good choice, and the instance has the value $1-L/W^\ast$.
\end{itemize}
The balance condition is a linear differential equation for $\beta$, which the exponential integral solves. Two parameters remain, the high value $H$ and the lowest positive cost $w$, and the best choice gives $\rho^\ast$.

\begin{theorem}[\cite{Bel26}]\label{thm:ub}
For every $\delta>0$ there is an instance $(F,G)$ such that, for every tie-breaking rule,
\[\sup_r W_r(F,G)\ \le\ (\rho^\ast+\delta)\,W^\ast(F,G),\]
where $\rho^\ast=0.80150373513\ldots$ is the infimum of the values $\rho(H,w)$ of the instances defined in the proof (Step~6). In particular, the welfare guarantee of buyer-offering with a reserve is at most $0.8016$.
\end{theorem}

We write $\rho(H,w)$ for the value of the instance with parameters $H>1$ and $0<w<1$; it is given in closed form in Step~6 of the proof, and $\rho^\ast=\inf\rho(H,w)$. The instance has two features that the rest of the paper shows to be forced. The seller is \emph{flat, then equal-revenue}: $F(s)=\frac{H-1}{H-\max\{w,s\}}$ on $[0,1]$. And the high buyer's profit $(H-s)F(s)$ from offering $s$ is nonincreasing in $s$, so that she offers the reserve whatever it is.

\section{The best randomized reserve of a seller}\label{sec:canon}

For a seller with finitely many costs, \cite{Bel26} constructs the smallest distribution function of a randomized reserve that satisfies the pointwise condition~\eqref{eq:stark}. The construction extends to every seller, and it becomes a criterion.

Fix a seller with $m>0$ and a target $\lambda\in(0,1)$; put $\rho=1-\lambda$, and let $\ell$ be the price with $E(\ell)=\lambda m/\rho$. For $c<v$ let $T_v(c)$ be the supremum of the reserves $r<v$ under which the value $v$ trades at a price below $c$ (zero if there are none); these reserves form an initial interval, because the lowest optimal price does not decrease when the reserve rises. For a continuous nondecreasing function $N\ge0$ that vanishes on $[0,\ell]$ put
\begin{gather*}S_N(v)=\int_{[0,v)}L(r,v)\,dN(r)=\int_{[0,v)}(v-c)\,N\bigl(T_v(c)\bigr)\,dF(c),\\
(\mathcal A N)(x)=\Bigl(\sup_{\ell<u\le x}\Bigl[\rho-\frac{\lambda m}{E(u)}+\frac{S_N(u)}{E(u)}\Bigr]\Bigr)^{+}.\end{gather*}
The bracket is the least mass that the reserves below $u$ must carry if the value $u$ is to satisfy~\eqref{eq:stark}, given that the mass further left is $N$.

\begin{proposition}[Canonical reserve]\label{prop:canon}
On every interval $[0,X]$ with $X>\ell$ the map $\mathcal A$ is monotone and is a contraction in the supremum norm, with factor $1-E(\ell)/E(X)$. Its fixed point $N_\lambda$ is continuous and nondecreasing on $[0,\infty)$, and:
\begin{enumerate}[label=(\roman*)]
\item if a probability measure $\mu$ on reserves satisfies~\eqref{eq:stark} for all $v\le x$, then $\mu[0,y)\ge N_\lambda(y)$ for all $y\le x$;
\item if $N_\lambda(X)\le1$, where $X=2h/\lambda$ and $F(h)\ge1-\lambda/2$, the measure $\mu_\lambda$ with distribution function $N_\lambda$ on $[0,X)$ and the remaining mass at $X$ satisfies~\eqref{eq:stark} for all $v$;
\item if $N_\lambda(x)>1$ for some $x$, there is a buyer with finitely many values, all at most $x$, against whom every reserve loses more than $\lambda W^\ast$.
\end{enumerate}
Consequently the guarantee against the seller $F$ is at least $1-\lambda$ if and only if $N_\lambda\le1$ everywhere, and this holds if and only if $N_\lambda(X)\le1$.
\end{proposition}
\begin{proof}[Outline; the proof is in Appendix~\ref{app:canon}]
Only costs above $\ell$ contribute to $S_{N_1}-S_{N_2}$, and $\int_{\ell<c<u}(u-c)\,dF(c)\le E(u)-E(\ell)$; this gives the contraction. Part~(i) is an induction along the iterates of $\mathcal A$ from $0$: a nonincreasing loss integrates to more against a measure with a larger distribution function, and (ii) is the fixed-point equation. For (iii) a buyer is built by recursion on the iterates: a value $u$ at which the bracket of the $j$th iterate is attained, together with, for each threshold $T_u(c)$, a scaled copy of the buyer built for the $(j-1)$st iterate at that threshold; the losses of the value $u$ below its thresholds cancel the slack of the copies. No minimax theorem is used. For the last statement, let $v\ge X$ and $r<v$. If $r\le h$ she may offer $h$; otherwise every price at which she trades is above $h$. In both cases her gains are at least $(v-h)F(h)$, so she loses at most $v(1-F(h))+h\le\lambda v\le\lambda w^\ast(v)$.
\end{proof}
Since the guarantee against every seller is at least $\gamma$, Proposition~\ref{prop:canon} with $\lambda=1-\gamma$ gives Theorem~\ref{thm:main}(c) once (a) is proved. For a seller with finitely many costs, $N_\lambda$ is, up to the top cost, the function constructed in~\cite{Bel26}.

\section{A worst pair, and its shape}\label{sec:worst}

\begin{lemma}[Existence]\label{lem:attain}
The infimum $\gamma$ is attained. Some attaining pair has a seller with a largest cost $T>0$ and a buyer with exactly one value $H$ above $T$; all her other values lie in $[0,T]$, and $T\le\gamma H$. For this pair $N_{1-\gamma}(T)<1$.
\end{lemma}
\begin{proof}[Outline; the proof is in Appendix~\ref{app:attain}]
Normalize $\E[c]+\E[v]=1$ along a minimizing sequence and pass to weak limits. For a fixed reserve the worst-case loss is upper semicontinuous under joint weak convergence of the seller and of a converging buyer value, and the loss of the buyer values above $M$ is at most $h/M+1/h$ for every $h\ge r$; hence the limit loses at least as much under every reserve, and it attains $\gamma$. Costs above the buyer's largest value can be cut off, which lowers $W^\ast$ and no loss. Conditioning the seller on $\{c\le U\}$ and letting $U\uparrow T$ in the resulting inequality gives $\gamma\,\E[(v-T)^+]\ge(1-\gamma)T$, hence $T\le\gamma H$. If $N_{1-\gamma}(T)$ were $1$, the buyers of Proposition~\ref{prop:canon}(iii) for targets slightly below $1-\gamma$ would have all their values in $[0,T]$, and a limit of them would attain $\gamma$ with no value above $T$, which contradicts $T\le\gamma H<H$. So for targets slightly below $1-\gamma$ the canonical reserve, with its remaining mass at $T$, fails at one value above $T$; the corresponding buyers have one value above $T$, and a limit of them is the buyer of the lemma.
\end{proof}

Fix such a pair. Let $\lambda=1-\gamma$ and $A=\gamma/\lambda$, and scale so that $m=A$; then the canonical reserve begins at the price whose gains are $E(\ell)=1$. Normalize the buyer to one unit of mass at $H$. The measure $\mu$ with distribution function $N_\lambda$ below $T$ and the remaining positive mass at $T$ satisfies~\eqref{eq:stark} for the values of this buyer, and every reserve loses at least $\lambda W^\ast$. Hence $\mu$-almost every reserve loses exactly $\lambda W^\ast$; in particular the reserve $T$ does, because $\mu(\{T\})>0$, and at $T$ the realized gains are those of the high buyer, $S:=E(H)=H-A$. So no reserve realizes more than $S$ in gains.

\begin{lemma}[One switch]\label{lem:oneswitch}
Suppose that, in addition, $(H-s)F(s)$ is nonincreasing on $[0,T]$, so that the high buyer offers the reserve under every reserve below $T$. Then, for some $a\in(\ell,T)$,
\[F(s)=\frac{H-T}{H-\max\{a,s\}}\qquad(0\le s\le T),\]
and the buyer of Theorem~\ref{thm:ub} is a worst buyer for this seller: after scaling $T$ to $1$, the seller and that buyer form the instance of Theorem~\ref{thm:ub} with parameters $(H/T,a/T)$, and this instance attains $\gamma$. So $\gamma=\rho(H/T,a/T)\ge\rho^\ast$. (The proof constructs this buyer. It does not identify the buyer of the pair we started from.)
\end{lemma}
\begin{proof}[Idea of the proof; the details are in Appendix~\ref{app:oneswitch}]
The hypothesis says that the high buyer never bids above the reserve. Then nobody does, and every quantity is explicit. The proof has four steps.
\begin{enumerate}[label=\arabic*.]
\item \emph{An equally bad buyer with a density.} For this seller we write down a second buyer: the value $H$ and low values with a density on $(\ell,T]$, chosen so that every reserve in $[\ell,T]$ loses the same amount. This is the construction of Section~\ref{sec:ub}. The canonical reserve shows that the common loss is exactly $\lambda W^\ast$, so the new pair is again a worst pair. With a density we can differentiate.
\item \emph{Describe the seller by one function.} Write
\[F(s)=\exp\Bigl(-\int_s^T\frac{\theta(t)}{H-t}\,dt\Bigr),\qquad0\le\theta\le1 .\]
Here $\theta=0$ where $F$ is flat, and $\theta=1$ where $F$ is equal-revenue for $H$, that is, where $(H-s)F(s)$ is constant. The hypothesis of the lemma is exactly $\theta\le1$.
\item \emph{No small change of the seller may help the adversary.} Move $\theta$ a little towards any other function $\eta$ with values in $[0,1]$. The new seller still admits the guarantee $\gamma$, because every seller does. Against the buyer of step~1 the old seller already loses as much as possible. Comparing the two to first order gives
\[\int_0^TK(t)\,\frac{\eta(t)-\theta(t)}{H-t}\,dt\ \ge0\qquad\text{for every }\eta,\]
with an explicit function $K$. So $\theta=0$ wherever $K>0$ and $\theta=1$ wherever $K<0$: the seller is flat or equal-revenue at every cost, and never in between.
\item \emph{Only one switch.} One shows $K'=FJ$ with $(E^2J)'>0$. So $K$ starts positive, decreases, and can turn back only once; and it cannot end positive, because then $F$ would reach $1$ before $T$. Hence $K>0$ on $[0,a)$ and $K<0$ on $(a,T)$: the seller is flat up to $a$ and equal-revenue from $a$ on.\qedhere
\end{enumerate}
\end{proof}

\section{Gain coordinates and the comparison}\label{sec:bridge}

We now show that the pair fixed in Section~\ref{sec:worst} satisfies the hypothesis of Lemma~\ref{lem:oneswitch}: the high buyer offers the reserve, whatever the reserve is.

\subsection{The plan}

Suppose she does not: under some reserves she strictly prefers a price above the reserve. We want a contradiction with the fact that the pair is a worst one. The argument has four moves.
\begin{enumerate}[label=\arabic*.]
\item \emph{Change the ruler.} Name a reserve by the first-best gains of a buyer whose value equals it, $z=E(r)$, and not by its price. On this scale the seller's surplus under the reserve is simply $z$, and the two sellers that we are going to compare can be put side by side.
\item \emph{Build a second seller.} Record, for each reserve, the best profit $P(z)$ that the high buyer can make. Then construct the seller against whom she makes exactly this profit \emph{by offering the reserve itself}. Against this ``projected'' seller nobody bids above the reserve, so Lemma~\ref{lem:oneswitch} would apply to it.
\item \emph{Compare the two sellers reserve by reserve.} Where the original high buyer offers the reserve, the two pairs realize the same gains from her. Where she bids higher, at a price $r(d)$ above the reserve $r(z)$, the original pair realizes $d-z$ \emph{more} from her, because the seller's surplus is $d$ and not $z$. The low buyers can pull the other way, but by a bounded amount.
\item \emph{Average.} Weigh the reserves by the density of the best random reserve. Two facts about the average then collide: because the original pair is a worst pair, the projected pair must lose at least as much on average (Lemma~\ref{lem:bridge}(i)); and because no seller is worse than $\gamma$, the projected pair cannot lose more than a certain amount (Lemma~\ref{lem:bridge}(ii)). The difference between the two is exactly the average of the extra gains of move~3, which must therefore be zero or negative. But it is positive on every interval on which the high buyer bids above the reserve (Lemma~\ref{lem:bridge}(iii)).
\end{enumerate}
The comparison is about the average only. It does not say that the projected seller is worse under each reserve.

\subsection{Reserves on the scale of gains}

Recall the normalization of Section~\ref{sec:worst}: the mean cost is $m=A=\gamma/\lambda$, so that the canonical reserve starts at the price with gains $E(\ell)=1$; the high value $H$ has unit mass; and $S=E(H)=H-A$ is her first-best gain. Put $t=E(T)$, the gains at the largest cost. By Theorem~\ref{thm:ub}, $\gamma\le0.8016$ and therefore $A\le501/124<4.05$.

\paragraph{The low buyers.} We describe a low value $v$ by its gains $u=E(v)$, and write $Q$ for the measure of the low values on this scale. A value with $u<1$ loses at most $u<\lambda(A+u)$ under every reserve, so it is never tight; hence $Q$ lives on $[1,t]$.

\paragraph{What we know about every reserve.} From Section~\ref{sec:worst}: every reserve loses at least $\lambda W^\ast$, and the reserve $T$ loses exactly $\lambda W^\ast$. Under the reserve $T$ only the high buyer trades, and she realizes all of her gains $S$. Since a smaller loss means larger gains,
\begin{equation}\label{eq:maxS}\text{no reserve realizes more than $S$ in gains.}\end{equation}
Also, the high buyer loses $\lambda H>0$ on average under $\mu$, so $\mu$ is not concentrated at $T$; this gives $1<t<S$.

\paragraph{The dictionary.} For $z\in[1,S]$ let $r(z)$ be the price with $E(r(z))=z$. Table~\ref{tab:dict} lists the quantities that we use and what they mean. Three of their properties matter.

\begin{table}[ht]
\centering\small
\begin{tabular}{lll}
\toprule
symbol & definition & meaning\\
\midrule
$r(z)$ & $E(r(z))=z$ & the reserve whose gains are $z$\\
$x(z)$ & $1/F(r(z))=r'(z)$ & price per unit of gains; $x\ge1$, nonincreasing\\
$Y(z)$ & $H-r(z)=\int_z^Sx$ & the high buyer's margin at the reserve\\
$P_0(z)$ & $Y(z)/x(z)$ & her profit $(H-r)F(r)$ if she offers the reserve\\
$P(z)$ & $\max_{z\le u\le S}P_0(u)$ & her best profit under the reserve\\
$G(z)$ & $S-z-P(z)$ & her loss if she earned $P(z)$ at the reserve itself\\
$g(z)$ & $P(z)-P_0(z)$ & what she gains by bidding above the reserve\\
\bottomrule
\end{tabular}
\caption{Gain coordinates for the worst pair.}
\label{tab:dict}
\end{table}

\emph{(a) The best profit falls slowly.} Raising the reserve from $r(u)$ to $r(z')$ costs the high buyer at most the gains in between: for $u<z'$,
\[P_0(u)-P_0(z')\ \le\ \bigl(r(z')-r(u)\bigr)F(r(u))\ \le\ \int_{r(u)}^{r(z')}F=z'-u .\]
Hence $P$ is nonincreasing and $1$-Lipschitz.

\emph{(b) The loss $G$ is nonnegative and nonincreasing.} Indeed $P_0(u)=(H-r(u))F(r(u))\le\int_{r(u)}^HF=S-u$, so $P(z)\le S-z$; and $G'=-1-P'\le0$ by~(a). On $[t,S]$ the seller accepts every price, $P_0=P=S-z$ and $G=0$.

\emph{(c) Contacts and gaps.} Call $z$ a \emph{contact} if $P(z)=P_0(z)$: under the reserve $r(z)$ the high buyer offers the reserve. The contacts form a closed set (the profit is upper semicontinuous). The remaining points form countably many \emph{gaps}: intervals $(a,d)$ whose endpoints are contacts, and possibly one interval $[1,d)$. On a gap $P$ is constant, and the lowest price at which the high buyer earns $P(z)$ is $r(d)$; so with adverse ties she bids $r(d)$. By (F1) her gains are her profit plus the seller's surplus at her bid:
\[\text{at a contact: }z+P(z);\qquad\text{in a gap: }d+P(z)\text{, which is }d-z\text{ more.}\]

\subsection{The projected seller}

\paragraph{The construction.} We look for a seller against whom a high buyer earns $P(z)$ by offering the reserve with gains $z$. In the notation of Table~\ref{tab:dict}, we want a nonincreasing $\bar x$ whose margin $\bar Y=\int_z^S\bar x$ satisfies $\bar Y/\bar x=P$. Since $\bar x=-\bar Y'$, this is the differential equation
\[\frac{\bar Y'}{\bar Y}=-\frac1P\quad\text{on }[1,t],\qquad\bar Y(z)=S-z\quad\text{on }[t,S],\]
and we define $\bar Y$ as its solution and $\bar x=\bar Y/P$. Below the gains $1$ we extend $\bar x$ by the constant $\bar x(1)$. The projected seller $\bar F$ is the one with these coordinates: $\bar r(z)=\int_0^z\bar x$ and $\bar F(\bar r(z))=1/\bar x(z)$. It has an atom at the cost $0$, its gain function is $\bar E(\bar r(z))=z$, the high value becomes $\bar H=\bar r(S)$, and its mean is $\bar m=\bar H-S$.

\paragraph{Four properties.}
\begin{itemize}
\item \emph{It is a seller.} $\bar x'=-\bar Y(1+P')/P^2\le0$ because $P'\ge-1$; so $\bar x$ is nonincreasing, and $\bar x\ge1$.
\item \emph{Against it, everybody offers the reserve.} The high buyer's profit from offering $\bar r(z)$ is $\bar Y(z)/\bar x(z)=P(z)$ for $z\ge1$ and $P(1)+1-z$ for $z\le1$. This is nonincreasing in $z$, so she never gains by bidding higher; the same then holds for every lower value.
\item \emph{Its margins shrink more slowly.} The original margin satisfies $Y'/Y=-1/P_0$, and $P_0\le P$. Comparing the two equations,
\begin{equation}\label{eq:Yratio}\frac{Y(u)}{Y(z)}\ \le\ \frac{\bar Y(u)}{\bar Y(z)}\quad(1\le z\le u<S),\qquad\frac{Y(z)}{\bar Y(z)}=\exp\int_z^S\Bigl(\frac1{P_0}-\frac1P\Bigr)\ \ge1 .\end{equation}
In particular $\bar x=\bar Y/P\le Y/P_0=x$.
\item \emph{Its mean is smaller.} Since $E(r(1))=1\le r(1)F(r(1))$, we have $r(1)\ge x(1)\ge\bar x(1)=\bar r(1)$. Adding $\int_1^Sx\ge\int_1^S\bar x$ gives $H\ge\bar H$. We write
\[\Delta:=H-\bar H=A-\bar m\ \ge0 .\]
Moreover $\bar m>0$: if the projected seller had cost $0$ only, then $G\equiv0$ and the original high buyer would lose nothing.
\end{itemize}
The number $\Delta$ measures how far the original seller is from its projection. It is zero exactly when the two coincide.

\paragraph{The random reserve of a seller against whom everybody offers the reserve.} Put
\[I(z)=\int_1^z\frac{ds}{\bar x(s)},\qquad D(z)=\frac1z-\frac{\bar x(z)\,I(z)}{z^2},\qquad J=\int_1^SG(z)\,D(z)\,dz .\]
Since $\bar x$ is nonincreasing, $\bar xI\le z-1$, and therefore $z^{-2}\le D\le z^{-1}$; in particular $D>0$. The role of $D$ is this. A low value of the projected pair with gains $u\in[1,t]$, facing the reserve with gains $z<u$, offers it and realizes
\[\bar k(z,u)=\underbrace{z}_{\text{seller's surplus}}+\underbrace{P(z)\,K(z,u)}_{\text{her profit}},\qquad K(z,u)=1-\frac{\bar Y(u)}{\bar Y(z)}\in[0,1),\]
and a short computation, using $D/\bar x=(I/z)'$, shows that the derivative in $u$ of $\int_1^u\bar k(z,u)D(z)\,dz$ is $uD(u)+\bar x(u)I(u)/u=1$. Hence
\begin{equation}\label{eq:idD}\int_1^u\bar k(z,u)\,D(z)\,dz=u-1\qquad(1\le u\le t).\end{equation}
In words: if reserves are drawn with the density $\gamma D$, every low value realizes $\gamma(u-1)$ and loses $u-\gamma(u-1)=\lambda(A+u)$, which is exactly a $\lambda$ fraction of her first-best welfare when the mean is $A$. And $\gamma J$ is what the high value loses under this random reserve.

\subsection{The comparison}

Let $B(z)$ be the gains that the original pair realizes under the reserve $r(z)$ minus the gains that the projected pair realizes under $\bar r(z)$, where a buyer value with gains $u$ in one pair is matched with the value with gains $u$ in the other.

\begin{lemma}[The comparison]\label{lem:bridge}
\begin{enumerate}[label=(\roman*)]
\item Because the original pair is a worst pair,
\[J-\int_1^tB(z)\,D(z)\,dz\ \ge\ \frac HA .\]
\item Because no seller is worse than $\gamma$,
\[J\ \le\ \frac HA-\mu_\ast\Delta,\qquad\text{where}\quad\mu_\ast=\frac1A\Bigl(1+\frac{G(1)}{1+P(1)}\Bigr)>0 .\]
\item Because a higher bid helps: $B(z)\ge0$ at every contact, and for every gap $(a,d)$ whose left endpoint $a$ is a contact,
\[\int_a^dB(z)\,D(z)\,dz>0 .\]
\end{enumerate}
\end{lemma}

\begin{proof}[Proof of (i)]
\emph{Idea: average the losses of both pairs with the same weights, and use that every reserve of the original pair loses at least $\lambda W^\ast$.}

Let $\nu$ be the measure on $[1,t]$ with the density $\gamma D$ on $[1,t)$ and the rest of the unit mass, $1-\gamma\int_1^tD$, at $t$. (This rest may be negative; that will not matter.)

\emph{The projected pair.} By~\eqref{eq:idD} a low value loses $\lambda(A+u)$ on average. The high value loses $G(z)$ under $\bar r(z)$ and nothing at $t$; on average, $\gamma J$. In total the projected pair loses
\[\lambda\int(A+u)\,dQ(u)+\gamma J .\]

\emph{The original pair.} Let $\Lambda(z)$ be its total loss under $r(z)$. We know $\Lambda(z)\ge\lambda W^\ast$ for $z<t$ and $\Lambda(t)=\lambda W^\ast$. Write $\int\Lambda\,d\nu=\lambda W^\ast+\int_1^t(\Lambda-\lambda W^\ast)\gamma D$; the density is nonnegative, so
\[\int\Lambda\,d\nu\ \ge\ \lambda W^\ast=\lambda\Bigl(H+\int(A+u)\,dQ(u)\Bigr).\]

\emph{The difference.} The two pairs have the same first-best gains, value by value. So their losses under matching reserves differ by the difference of realized gains, $\Lambda(z)=(\text{projected loss})-B(z)$, and $B(t)=0$. Averaging,
\[\lambda\Bigl(H+\int(A+u)\,dQ\Bigr)\ \le\ \lambda\int(A+u)\,dQ+\gamma J-\gamma\int_1^tB\,D .\]
Cancel the common term and divide by $\gamma$; since $\lambda/\gamma=1/A$, this is~(i).
\end{proof}

\begin{proof}[Proof of (ii)]
\emph{Idea: the projected seller is a seller like any other, so its own best random reserve guarantees $\gamma$; write out what this says for the high value.}

The guarantee against $\bar F$ is at least $\gamma$. By Proposition~\ref{prop:canon} its canonical distribution function, at the target $\lambda$, is at most $1$, and at the value $\bar H$ its integrated loss is at most $\lambda\bar w^\ast(\bar H)=\lambda\bar H$.

\emph{Its density.} Against $\bar F$ everybody offers the reserve, so the canonical function solves its equation with equality, as in Step~1 of the proof of Lemma~\ref{lem:oneswitch}. Its mean is $\bar m$ and not $A$, so in gain coordinates it starts at $z_0:=\bar m/A=1-\Delta/A\in(0,1]$ and not at $1$. Repeating the computation behind~\eqref{eq:idD} from $z_0$, its density is $\gamma D_{z_0}$ with
\[D_{z_0}(z)=\frac1z-\frac{\bar x(z)}{z^2}\int_{z_0}^z\frac{ds}{\bar x(s)}=\begin{cases}z_0/z^2,&z_0\le z\le1,\\[3pt] D(z)-(1-z_0)\,\dfrac{\bar x(z)}{\bar x(1)\,z^2},&z\ge1.\end{cases}\]

\emph{The high value's loss.} Under a reserve with gains $z\le1$ she loses $S-z-(P(1)+1-z)=G(1)$; under one with $z\ge1$ she loses $G(z)$. So
\[\frac{\lambda\bar H}{\gamma}=\frac{\bar H}A\ \ge\ \int_{z_0}^1\frac{z_0}{z^2}\,G(1)\,dz+\int_1^SG\,D_{z_0}=J+(1-z_0)\Bigl[G(1)-\int_1^SG(z)\,\frac{\bar x(z)}{\bar x(1)\,z^2}\,dz\Bigr].\]

\emph{Bounding the bracket.} We have $G\le G(1)$; the weight $\bar x/\bar x(1)$ lies in $[0,1]$ and has total mass $\int_1^S\bar x/\bar x(1)=\bar Y(1)/\bar x(1)=P(1)$; and $z^{-2}$ is decreasing. The integral is largest when the weight sits as far left as possible, on $[1,1+P(1)]$:
\[\int_1^SG\,\frac{\bar x}{\bar x(1)z^2}\ \le\ G(1)\int_1^{1+P(1)}\frac{dz}{z^2}=G(1)\,\frac{P(1)}{1+P(1)} .\]
So the bracket is at least $G(1)/(1+P(1))$. With $1-z_0=\Delta/A$ and $\bar H=H-\Delta$ we get $J\le H/A-\mu_\ast\Delta$.
\end{proof}

\begin{proof}[Proof of (iii)]
\emph{Idea: in a gap the high buyer adds $d-z$; show that the low buyers take away at most a fraction $\beta<1$ of a comparable amount, and that the density $D$ does not favor the part of the gap where they take the most.}

\emph{Step 1: the low buyers lose at most $g\,K$.} A low value with gains $u>z$ can always offer the reserve. In the original pair this gives her the profit $P_0(z)\bigl(1-Y(u)/Y(z)\bigr)$, which is at least $P_0(z)K(z,u)$ by~\eqref{eq:Yratio}; and by (F1) her gains are at least this profit plus $z$. In the projected pair she realizes $z+P(z)K(z,u)$. With $k$ for the original gains,
\begin{equation}\label{eq:lowdef}\bar k(z,u)-k(z,u)\ \le\ g(z)\,K(z,u).\end{equation}
At a contact $g=0$, and the high buyer realizes the same in both pairs; so $B\ge0$ there.

\emph{Step 2: how much low mass there can be.} Let $(a,d)$ be a gap with a contact $a$, and $p=P(a)$. Under the reserve $r(a)$ the high buyer realizes $a+p$ and a low value with gains $u>a$ at least $a+pK(a,u)$. By~\eqref{eq:maxS} the total is at most $S$:
\[a+p+a\,Q(a,t]+p\,Z_a\ \le\ S,\qquad Z_a:=\int_{(a,t]}K(a,u)\,dQ(u).\]
Since $K\le1$ we have $Z_a\le Q(a,t]$, and so $(a+p)Z_a\le S-a-p=G(a)$:
\[Z_a\ \le\ \beta:=\frac{G(a)}{a+p}.\]

\emph{Step 3: a pointwise bound in the gap.} Let $a<z<d$. The high buyer realizes $d-z$ more than in the projected pair. For the low values, $g(z)=P_0(a)-P_0(z)\le z-a$ by property~(a), and $K(z,u)\le K(a,u)$; so by~\eqref{eq:lowdef} they lose at most $(z-a)Z_a\le\beta(z-a)$ in total. Hence
\[B(z)\ \ge\ (d-z)-\beta\,(z-a).\]
The first term is large at the left end of the gap and the second at the right end. It remains to show that the average of the right-hand side with the weight $D$ is positive.

\emph{Step 4: $\beta<1$, and $\beta<\frac12$ in the unfavorable case.} The seller's mean limits how large $G(a)$ can be. Since $P_0\le p$ beyond $a$, the margin decays at least at the rate $1/p$: $Y(a)\ge Y(S-p)\,e^{(S-p-a)/p}\ge p\,e^{G(a)/p}$. And $r(a)\ge a\,x(a)=aY(a)/p$. Adding the two,
\begin{equation}\label{eq:budget}(a+p)\,e^{G(a)/p}\ \le\ r(a)+Y(a)=H=a+p+G(a)+A .\end{equation}
Suppose $\beta\ge1$, that is, $G(a)\ge a+p$. Put $\varrho=p/a$ and use $a\ge1$ and $e^y\ge1+y+y^2/2$ in~\eqref{eq:budget}:
\[A\ \ge\ (a+p)\bigl(e^{1+1/\varrho}-2\bigr)\ \ge\ \frac{(1+\varrho)(1+4\varrho+\varrho^2)}{2\varrho^2}\ >\ \frac{41}{10},\]
the last step because $\varrho(\varrho^2-\frac{16}5\varrho+5)+1>0$. This contradicts $A<4.05$. So $\beta<1$. In the same way, if $a^2-a>2p$ (so that $a>1+2\varrho$) and $\beta\ge\frac12$, then $A\ge(a+p)\bigl(e^{(1+1/\varrho)/2}-\frac32\bigr)\ge\frac{(1+2\varrho)(1+\varrho)(\varrho^2+6\varrho+1)}{8\varrho^2}>\frac{41}{10}$; so in that case $\beta<\frac12$.

\emph{Step 5: the shape of $D$ on the gap.} On the gap $P\equiv p$, so $\bar x'/\bar x=-1/p$, and $R:=\bar xI$ satisfies $R'=1-R/p$. Solving, with $y=z/p$,
\[p\,D(z)=\frac{y-1+\kappa e^{-y}}{y^2}=:M(y),\qquad M'(y)=\frac{2-y-\kappa e^{-y}(y+2)}{y^3},\]
for a constant $\kappa$. Because $(2-y)e^y/(2+y)$ is strictly decreasing, $M'$ is either positive and then negative, or of one sign.

\emph{Step 6: the average is positive.} There are two cases.
\begin{itemize}
\item \emph{$a^2-a\le2p$.} Then $D'(a+)=R(a)/(pa^2)-2D(a)/a\le0$, since $R(a)\le a-1$ and $D(a)\ge a^{-2}$. By Step~5, $D$ is nonincreasing on the whole gap. A nonincreasing weight puts at least as much on the left half as on the right, so $\int_a^d(z-a)D\le\int_a^d(d-z)D$, and
\[\int_a^d\bigl[(d-z)-\beta(z-a)\bigr]D\ \ge\ (1-\beta)\int_a^d(d-z)\,D\ >0 .\]
\item \emph{$a^2-a>2p$.} Then $\beta<\frac12$ by Step~4. Where $M'>0$ its numerator has the derivative $-1+\kappa e^{-y}(y+1)<-y^2/(y+2)<0$, so $M$ is concave there; together with $M>0$ this makes $D(z)/(z-a)$ nonincreasing on $(a,d]$. So $D$ puts no more weight to the right than the density proportional to $z-a$ does, whose mean of $z-a$ is $\frac23(d-a)$. Hence $\int_a^d(z-a)D\le2\int_a^d(d-z)D$, and
\[\int_a^d\bigl[(d-z)-\beta(z-a)\bigr]D\ \ge\ (1-2\beta)\int_a^d(d-z)\,D\ >0 .\qedhere\]
\end{itemize}
\end{proof}

\subsection{Conclusion when the reserve does not start in a gap}\label{sec:nogap}

Suppose that $z=1$ is a contact. Then every gap has a contact at its left end, and Lemma~\ref{lem:bridge}(iii) gives
\[\int_1^tB\,D\ \ge0,\qquad\text{with strict inequality if there is a gap.}\]
On the other hand, (i) and (ii) give
\[\int_1^tB\,D\ \le\ J-\frac HA\ \le\ -\mu_\ast\Delta\ \le0 .\]
So there is no gap, and $\Delta=0$. No gap means $P_0=P$: the high buyer's profit from offering the reserve is nonincreasing on $[r(1),H]$. And $\Delta=\bigl(r(1)-\bar x(1)\bigr)+\int_1^S(x-\bar x)=0$ forces $r(1)=x(1)$, that is, $r(1)F(r(1))=E(r(1))=\int_0^{r(1)}F$, which is possible only if $F$ is constant on $[0,r(1)]$. Altogether $(H-s)F(s)$ is nonincreasing on $[0,T]$: this is the hypothesis of Lemma~\ref{lem:oneswitch}.

\section{No gap at the start, and the certificates}\label{sec:cert}

The remaining case is a gap $[1,d)$ that begins where the canonical reserve begins.

\begin{lemma}[No gap at the start]\label{lem:startup}
There is no gap of the form $[1,d)$.
\end{lemma}
\begin{proof}[Idea of the proof; the details are in Appendix~\ref{app:startup}]
A gap $[1,d)$ escapes Lemma~\ref{lem:bridge}(iii) because it has no contact at its left end: the bound on the low buyers in Step~2 of that proof used the reserve $r(a)$ at a contact. We replace it by three estimates. Write $p=P(1)$ for the high buyer's best profit on the gap, $q=P_0(1)<p$ for her profit from offering the first reserve, $\sigma=p/q-1$, $L=d-1$ for the length of the gap, $k=G(1)/p$, and $g=P-P_0$.
\begin{enumerate}[label=\arabic*.]
\item \emph{There are few low buyers.} Under reserves just below $r(1)$ every low buyer trades and the high buyer already bids $r(d)$. Since no reserve realizes more than $S$,
\[Q[1,t]+q\int K(1,u)\,dQ(u)\ \le\ S-d-p=:J_0 .\]
\item \emph{A gap at the start costs mean.} A gap means $P_0<P$, so the original margins decay faster than the projected ones, and the original seller has a larger mean:
\[\Delta\ \ge\ e^k\Bigl[\sigma+\Bigl(1+\frac1q\Bigr)\int_0^L\frac{g}{p-g}\,ds\Bigr].\]
By Lemma~\ref{lem:bridge}(ii) a large $\Delta$ makes $J$ small.
\item \emph{One inequality.} Insert both estimates into Lemma~\ref{lem:bridge}(i). If $(\mu',\varepsilon)$ is any pair with $J+\mu'\Delta\le H/A+\varepsilon$, a gap at the start requires
\[0\ \le\ \varepsilon-\mu'e^k\sigma+\int_0^L\Bigl[D(1+s)\Bigl(J_0\,\frac{h\,g}{g+(1+q)h}-(L-s)\Bigr)-\mu'e^k\Bigl(1+\frac1q\Bigr)\frac{g}{p-g}\Bigr]ds,\]
where $h(s)=p\,(e^{(L-s)/p}-1)$ and $D(1+s)$ is explicit. The first term in the bracket is what the low buyers can take, the second is what the high buyer adds, and the third is the price of the lost mean.
\item \emph{The inequality fails.} This is where the computer is used. Three certified facts show that the right-hand side is negative for every admissible $(p,k,\sigma,L)$ and every function $g$:
\begin{itemize}
\item \emph{$S<54$}, so the parameters lie in a bounded box (Proposition~\ref{prop:S54});
\item \emph{better pairs $(\mu',\varepsilon)$} than the one of Lemma~\ref{lem:bridge}(ii) for $20\le S\le54$ (Proposition~\ref{prop:dual} and Table~\ref{tab:bands});
\item \emph{the inequality itself}, by a branch-and-bound over the box in which the unknown function $g$ is removed by concavity (Proposition~\ref{prop:startup}).\qedhere
\end{itemize}
\end{enumerate}
\end{proof}

\begin{table}[ht]
\centering\small
\begin{tabular}{lcccccccc}
\toprule
$S\in$ & $[20,24]$ & $[24,29]$ & $[29,30]$ & $[30,32]$ & $[32,36]$ & $[36,42]$ & $[42,48]$ & $[48,54]$\\
\midrule
$\mu_0$ & $0.60$ & $0.70$ & $0.80$ & $0.80$ & $0.90$ & $1.00$ & $1.15$ & $1.30$\\
$\varepsilon$ & $0.03$ & $0.03$ & $0.01$ & $0$ & $0$ & $0$ & $0$ & $0$\\
\bottomrule
\end{tabular}
\caption{Certified pairs $(\mu_0,\varepsilon)$ with $J+\mu_0\Delta<H/A+\varepsilon$ (Proposition~\ref{prop:dual}). In Lemma~\ref{lem:startup} and Appendix~\ref{app:startup} an admissible pair is written $(\mu',\varepsilon)$; these are the pairs with $\mu'=\mu_0$.}
\label{tab:bands}
\end{table}

\paragraph{The certificates.} Each of the three facts is proved by a dual argument that turns it into finitely many inequalities between rational numbers; Appendix~\ref{app:cert} states them as Propositions~\ref{prop:S54}, \ref{prop:dual} and~\ref{prop:startup} and proves them in full. The first two certificates consist of a mesh, a reference curve and multipliers for each of $17$ and $150$ intervals of $S$; their smallest margins are $0.062$ and $0.0052$. The third is a branch-and-bound over about $10^5$ boxes, in which the unknown function $g$ is eliminated on each cell by concavity. The inequality that is excluded has no slack as the gap shrinks, and near that limit it is replaced by two scale-free sufficient conditions.

\paragraph{What does not depend on the computer.} Only Lemma~\ref{lem:startup} is computer-assisted, and only in part. The next statement, and its proof, use no certificate.

\begin{theorem}[Without the computer]\label{thm:hand}
Let $(F,G)$ be the worst pair of Lemma~\ref{lem:attain}, in the normalization of Section~\ref{sec:bridge}.
\begin{enumerate}[label=(\alph*)]
\item If the canonical reserve does not start inside a gap, then the seller $F$ is, after scaling, the seller of an instance of Section~\ref{sec:ub}, this instance is again a worst pair, and $\gamma=\rho^\ast$.
\item It does not start inside a gap if $A\,P(1)^2\le4e$; in particular, if the high buyer's best profit at the first reserve is $P(1)\le1.63$.
\item $S<2A^3\bigl(1+\ln(1+A)\bigr)^2<904$.
\end{enumerate}
Consequently $\gamma=\rho^\ast$ unless a worst pair has a gap at the start with $P(1)>1.63$ and $S<904$.
\end{theorem}
\begin{proof}
(a) This is Section~\ref{sec:nogap} followed by Lemma~\ref{lem:oneswitch}.

(c) \emph{In words.} The high buyer has to lose an amount that grows in proportion to $S$, but a seller with mean $A$ can make her lose only an amount of the order $\sqrt S$.

\emph{In formulas.} By the first statement of Proposition~\ref{prop:S54}, whose proof is by hand, $1+S/A\le\int_1^S(S-z-P)\,D_x$. Step~1 of the same proof, with $A$ in the place of $A_0$, bounds the two factors of the integrand: $S-z-P\le\sqrt{2AS}$, and $\int_1^SD_x\le1+\ln(1+A)$. Hence
\[\frac SA\ <\ \sqrt{2AS}\,\bigl(1+\ln(1+A)\bigr).\]
Square this and divide by $S/A^2$: this is the first inequality of~(c). The second uses $A\le501/124$.

(b) \emph{In words.} Suppose there is a gap at the start. If the high buyer's profit $p$ at the first reserve is small, then her loss is small, and with it the budget of the low buyers (Step~2 of Appendix~\ref{app:startup}). Then what the low buyers can take in the gap is less than the price of the mean that the gap costs, even at the lowest price that we know, $\mu_\ast\ge1/A$. So the necessary inequality fails.

\emph{In formulas.} Suppose there is a gap $[1,d)$, and use the notation of Appendix~\ref{app:startup}. The pair $(\mu_\ast,0)$ of Lemma~\ref{lem:bridge}(ii) is admissible, and $\mu_\ast\ge1/A$. In the necessary inequality~\eqref{eq:necessary} we simplify three terms, each in the direction that makes the right-hand side larger:
\[\frac{h\,g}{g+(1+q)h}\ \le\ \frac g{1+q},\qquad0<D\le1,\qquad\frac g{p-g}\ \ge\ \frac gp .\]
The first drops $g$ from the denominator, the second bounds the density, and the third bounds the price of the mean from below. This gives
\[0\ \le\ -\mu_\ast e^k\sigma-\int_0^L(L-s)\,D(1+s)\,ds+\int_0^Lg(s)\Bigl[\frac{J_0}{1+q}-\mu_\ast e^k\,\frac{1+q}{q\,p}\Bigr]ds .\]
The first two terms are negative, because $\sigma>0$ and $L>0$. In the bracket, the first term is what the low buyers take per unit of $g$ and the second is what the mean costs per unit of $g$. Their ratio is less than one: using $J_0<pk$, then $q/(1+q)^2\le\frac14$, then $e^k\ge e\,k$ and $\mu_\ast\ge1/A$,
\[\frac{J_0}{1+q}\Big/\Bigl(\mu_\ast e^k\,\frac{1+q}{q\,p}\Bigr)=\frac{J_0\,q\,p}{\mu_\ast e^k(1+q)^2}\ <\ \frac{p^2k}{4}\cdot\frac{A}{e\,k}=\frac{A\,p^2}{4e}\ \le1 .\]
So the bracket is not positive, the right-hand side is negative, and this is a contradiction. Finally $4e/A\ge4e/4.05>1.63^2$, so $P(1)\le1.63$ implies $A\,P(1)^2\le4e$.
\end{proof}
Part~(b) is far from what is needed: at the worst instance $P(1)\approx16$ in this normalization. We do not have a proof of Lemma~\ref{lem:startup} without the computer. The scalar inequality in the proof of~(b) is proved in Lean~4. Theorem~\ref{thm:main}(a) is stated there in a structural form, without proof (Section~\ref{sec:open}).

\begin{proof}[Proof of Theorem~\ref{thm:main}]
By Lemmas~\ref{lem:bridge} and~\ref{lem:startup} and Section~\ref{sec:nogap}, the pair of Lemma~\ref{lem:attain} satisfies the hypothesis of Lemma~\ref{lem:oneswitch}. So, by that lemma, its seller is, after scaling, the seller of an instance of Section~\ref{sec:ub}, this instance is again a worst pair, and $\gamma=\rho(H/T,a/T)\ge\rho^\ast$. By Theorem~\ref{thm:ub}, $\gamma\le\rho^\ast$. Hence $\gamma=\rho^\ast$, the infimum that defines $\rho^\ast$ is attained, and this instance attains $\gamma$, which is~(b). Adverse ties give the smallest welfare, and Theorem~\ref{thm:ub} holds for every tie-breaking rule; this completes~(a). Part~(c) is Proposition~\ref{prop:canon} with $\lambda=1-\gamma$, since the guarantee against every seller is at least $\gamma$.
\end{proof}

\begin{remark}\label{rem:unique}
The supplementary material~\cite{Supp} contains two refinements that we do not use: $\rho$ has a unique minimizer, at $H=2.11983574\ldots$, $w=0.13473384\ldots$, with $\rho^\ast=0.80150373513418632624\ldots$; and, up to a common scaling of costs and values, the instance at this minimizer is the only pair that attains $\gamma$ with adverse ties.
\end{remark}

\section{A secondary result: finitely many costs}\label{sec:finite}

Let $\gamma_k$ be the guarantee against sellers with at most $k$ costs, with ties broken against welfare, and $\rho_k$ the smallest value of the $k$-point version of the instance of Section~\ref{sec:ub} (Appendix~\ref{app:finite}). By~\cite{Bel26}, $\gamma_2=\rho_2=0.8706\ldots$, and it was conjectured there that $\gamma_k=\rho_k$ for all $k$.

\begin{theorem}\label{thm:finite}
\begin{enumerate}[label=(\alph*)]
\item $\gamma_3=\rho_3=0.8496333061\ldots$
\item $\gamma_4\le0.83797<\rho_4$: there is a seller with four costs and a buyer with five values against which no reserve obtains more than $0.83797$ of the optimal welfare, while $\rho_4\ge0.838$.
\end{enumerate}
\end{theorem}
This theorem is not used in the proof of Theorem~\ref{thm:main}, and its proof is only partly contained in this paper: Appendix~\ref{app:finite} proves part~(b) from an explicit instance and describes the proof of part~(a), whose reduction is in~\cite{Bel26} and whose certificates and formalization are in the supplementary material~\cite{Supp}. Part~(a) uses the canonical reserve: by Proposition~\ref{prop:canon} only the buyer values above the largest cost have to be checked, and the check reduces to two polynomial inequalities that are certified by computer; the equality is also formalized in Lean~4, and the decimal expansion of $\rho_3$ is a numerical evaluation. Part~(b) is an explicit instance. So the natural discretization of the worst instance is worst for three costs and not for four. By Theorem~\ref{thm:main}, $\gamma_k\ge\rho^\ast$ for every $k$, and $\gamma_k\to\rho^\ast$, because the instances of Section~\ref{sec:ub} can be discretized.

\section{Discussion}\label{sec:open}

\paragraph{A shorter proof.} The proof of Theorem~\ref{thm:main} is by hand up to Lemma~\ref{lem:startup}, whose proof rests on three certificates. Theorem~\ref{thm:hand} states what is proved without them; we do not know a proof of the remaining case without computation. As a first step towards a formal proof, the ancillary file \texttt{lean\_statement/ExactGuarantee.lean} defines the mechanism for arbitrary distributions in Lean~4 with Mathlib and states Theorem~\ref{thm:main}(a) in the following form, which needs no special functions: \emph{a guarantee that holds against every flat-then-equal-revenue seller holds against every seller}. The statement is this reduction only: it quantifies over all integrable selections of best responses, it does not contain the number $\rho^\ast$, and its proof is left as one declared \texttt{sorry}. So it is a formal statement, not a formal proof, of any part of Theorem~\ref{thm:main}. The scalar inequality of Theorem~\ref{thm:hand}(b) is proved in the same file. The file compiles against Mathlib and is separate from the Lean project of the certificates, which uses the core library only. The three certificates are checked in Lean's kernel (Appendix~\ref{app:cert}); the arguments that reduce Lemma~\ref{lem:startup} to them are not formalized.

\paragraph{Explicit reserves.} The reserve of Theorem~\ref{thm:main}(c) is the fixed point of Proposition~\ref{prop:canon}. Reserves that depend on the seller only through levels and one further number obtain $0.784$~\cite{Bel26} and, numerically, not much more. How much of the seller's distribution must an explicit rule use to reach $\rho^\ast$?

\paragraph{The buyer's distribution alone.} For buyers with finitely many values, \cite{Bel26} gives a randomized reserve that depends on the buyer's distribution only and guarantees $0.784-\varepsilon$ against every seller. Can such a reserve guarantee $\rho^\ast$?

\paragraph{Randomization, and the other side.} Corollary~\ref{cor:menus} concerns deterministic mechanisms in which the seller has a dominant strategy, in the setting of~\cite{DS26}. A randomized mechanism is not covered. What is the best welfare guarantee of a randomized mechanism in which the seller has a dominant strategy? And what is it when the buyer has the dominant strategy, so that the seller chooses from a set of prices?

\paragraph{Finitely many costs, and the cap.} This paper does not determine $\gamma_k$ for $k\ge4$; Theorem~\ref{thm:finite}(b) gives only $\gamma_4\le0.83797$. The supplementary notes~\cite{Supp} contain computer-assisted arguments for more: exact values of $\gamma_k$ for $4\le k\le7$, with $\gamma_4=0.8379155\ldots$, and $\gamma_k<\rho_k$ for every $k\ge4$. These statements are not claimed here. Their proofs are not included in this paper, and nothing in it depends on them. The mirror-image mechanism, in which the seller makes the offer and the designer caps the price, guarantees strictly less than a reserve does, when a seller whose best profit is zero stays out: with this convention Jung~\cite{Jun26c} gives an instance on which every cap obtains less than $0.793291<\rho^\ast$ of the optimal welfare. Against buyers with two values its guarantee is $\rho_2$~\cite{Bel26}. Its exact guarantee is open.

\section*{Author contributions}
The mechanism and the question are due to~\cite{DS26}. This paper grew out of~\cite{Bel26} and of the correspondence that followed it, and the two authors worked on it jointly. S.B. found the worst instance and proved the upper bound (Theorem~\ref{thm:ub}), introduced the canonical reserve for sellers with finitely many costs and the conjecture on $\gamma_k$~\cite{Bel26}, proved the corollary on sets of allowed prices (Corollary~\ref{cor:menus}), wrote out the proofs of the three certificate propositions (Appendix~\ref{app:cert}), and wrote the Lean verification of the certificates. K.N. extended the canonical reserve to arbitrary sellers (Proposition~\ref{prop:canon}), proved the existence and the shape of a worst pair (Lemmas~\ref{lem:attain} and~\ref{lem:oneswitch}) and the comparison (Lemmas~\ref{lem:bridge} and~\ref{lem:startup}), produced the certificates and their checking programs, and proved Theorem~\ref{thm:finite} with its Lean formalization. S.B. re-derived the proofs of the lower bound, re-verified the certificates with independently written programs, and wrote the paper. Both authors approved the final text.

\section*{Acknowledgments}
The authors met through~\cite{Bel26}: K.N. wrote to S.B. with a proof of the three-cost case and a counterexample for four costs.

\appendix

\section{Proof of Theorem~\ref{thm:ub}}\label{app:ub}

The proof first appeared in versions~1 and~2 of~\cite{Bel26}. In this appendix $g$ denotes the gain function $E$ of the seller of the instance.

\paragraph{The plan.} We describe a family of instances with two parameters, $H>1$ and $0<w<1$. The seller is fixed by the parameters. The buyer has one high value and a density of low values, and the density is the unknown. The proof has seven steps.
\begin{itemize}
\item Steps~1 and~2 find out what every buyer does under a reserve $r$, and write down the welfare $L(r)$ that is lost.
\item Step~3 asks for a density of low buyers that makes $L(r)$ the same for every reserve. This is a differential equation.
\item Step~4 solves the equation, and Step~5 checks that the solution is a density.
\item Step~6 computes the value of the instance and chooses the parameters.
\item Step~7 removes the one place where the argument relied on how the buyer breaks a tie.
\end{itemize}

\begin{proof}
\medskip\noindent\textbf{The instance.}
\begin{itemize}
\item \emph{Seller.} The cost is $0$ with probability $\frac{H-1}{H-w}$ and otherwise lies in $[w,1]$, with distribution function $F(c)=\frac{H-1}{H-c}$ on $[w,1]$. So $F$ is constant on $[0,w]$, it has no atom at $w$, and $F(1)=1$.
\item \emph{Buyer.} The value is $H$ with probability $b_H$ (the \emph{high} buyer) and otherwise has a density $\beta$ on $[w,1]$ (the \emph{low} buyers). Both $b_H$ and $\beta$ are chosen below.
\end{itemize}
The seller is built for the high buyer: $(H-p)F(p)=H-1$ for every price $p$ in $[w,1]$. Her profit is the same at all these prices. A distribution with this property is called an equal-revenue distribution for the value $H$.

\step{1}{What every buyer does under a reserve $r\in[w,1]$}

\begin{enumerate}[label=(\roman*)]
\item \emph{The high buyer offers the reserve.} Her profit from a price $p\in[w,1]$ is $H-1$, the same for every $p$. From a price $p>1$ it is $H-p$, which is smaller. So all prices in $[r,1]$ are best for her, and in the worst case for welfare she offers the lowest one, $r$. Then she misses every seller whose cost is above $r$.
\item \emph{A low buyer with value $x>r$ offers the reserve.} Her profit from a price $p\in[r,x]$ is $(x-p)\frac{H-1}{H-p}$. A higher price lowers her margin $x-p$ and raises the probability of acceptance. The product is $(H-1)\bigl(1-\frac{H-x}{H-p}\bigr)$, which is strictly decreasing in $p$ because $x<H$: for her the lower margin weighs more. So she offers $r$.
\item \emph{A low buyer with value $x\le r$ does not trade.} If $x<r$ every allowed price exceeds her value. If $x=r$ her profit from the price $r$ is zero, so with adverse ties she stays out; the low values have a density, so this single value does not affect the welfare under any tie-breaking rule.
\item \emph{Reserves outside $[w,1]$ do no better.}
\begin{itemize}
\item \emph{A reserve $r<w$ leads to the same trades as the reserve $w$.} There is no cost in $(0,w]$, so a price in $[r,w]$ is accepted by the cost-$0$ seller only. A low buyer's profit from a price $p<w$ is $(x-p)\frac{H-1}{H-w}$, which is decreasing in $p$ and continues the profit in (ii) at $p=w$. The high buyer's profit from such a price, $(H-p)\frac{H-1}{H-w}$, exceeds $H-1$. So every buyer offers $r$ and trades with the cost-$0$ seller only, exactly as under the reserve $w$.
\item \emph{A reserve in $(1,H)$ leads to the same trades as the reserve $1$:} the low buyers are shut out, and the high buyer offers the reserve, with the positive profit $H-r$, and trades with every seller. Under the reserve $H$ her profit is zero. With adverse ties she stays out; if she trades instead, the trades are again those of the reserve $1$. So the reserve $H$ obtains at most the welfare of the reserve $1$.
\item \emph{A reserve above $H$ leads to no trade.}
\end{itemize}
\end{enumerate}

\step{2}{The loss of a reserve}

A low buyer with value $x$ has the first-best gain
\[g(x)=\int_{c\le x}(x-c)\,dF(c)=\int_0^xF=(H-1)\Bigl[\frac{w}{H-w}+\ln\frac{H-w}{H-x}\Bigr].\]
(The first term in the bracket is the area under $F$ up to $w$, and the logarithm is $\int_w^x\frac{dc}{H-c}$.) By Step~1, the welfare that is lost under a reserve $r\in[w,1]$, compared with the first best, has three parts:
\[L(r)=\underbrace{\int_w^r\beta(x)g(x)\,dx}_{\text{low buyers who are shut out}}+\underbrace{\int_r^1\beta(x)\!\int_r^x(x-c)\,dF(c)\,dx}_{\text{low buyers who offer }r}
+\underbrace{b_H(H-1)\ln\frac{H-r}{H-1}}_{\text{the high buyer, who offers }r}.\]
A low buyer who is shut out loses all of her gain. A low buyer who offers $r$ misses the costs between $r$ and her value. The high buyer misses the costs above $r$, and $\int_r^1(H-c)\,dF(c)=\int_r^1\frac{H-1}{H-c}\,dc=(H-1)\ln\frac{H-r}{H-1}$.

\step{3}{A density of low buyers for which every reserve loses the same}

\emph{In words.} As the reserve rises, the first part of $L(r)$ grows: more low buyers are shut out. The other two parts shrink: the buyers who trade miss fewer sellers. We want a density $\beta$ for which the three changes cancel at every $r$. Then the designer has no good reserve.

\emph{In formulas.} It is convenient to describe $\beta$ through the function
\[\phi(r)=\frac1{b_H}\int_r^1\beta(x)\,(x-r)\,dx,\qquad\text{for which}\qquad\phi''=\frac\beta{b_H},\quad\phi(1)=\phi'(1)=0 .\]
Differentiate the three parts of $L$ with respect to $r$, using $F'(r)=\frac{H-1}{(H-r)^2}$.
\begin{itemize}
\item The first part has the derivative $\beta(r)\,g(r)$.
\item In the second part the inner integral vanishes at $x=r$, so only the lower limit of the inner integral contributes: the derivative is $-F'(r)\int_r^1\beta(x)(x-r)\,dx=-b_H\,\phi(r)\,\frac{H-1}{(H-r)^2}$.
\item The third part has the derivative $-b_H\,\frac{H-1}{H-r}$.
\end{itemize}
So $L'\equiv0$ if and only if $\beta g=b_H\frac{H-1}{H-r}\bigl(1+\frac{\phi}{H-r}\bigr)$. Dividing by $b_H$,
\begin{equation}\label{eq:ode}\phi''(r)\,g(r)=\frac{H-1}{H-r}\Bigl(1+\frac{\phi(r)}{H-r}\Bigr).\end{equation}
This is a linear differential equation of second order for $\phi$, with the two conditions $\phi(1)=\phi'(1)=0$.

\step{4}{Solving the equation}

\emph{A better variable.} Put $t=\frac{w}{H-w}+\ln\frac{H-w}{H-r}$. Then $g=(H-1)\,t$ and $dt/dr=1/(H-r)$. For a function of $r$ this gives $\phi'=\frac{\phi_t}{H-r}$ and $\phi''=\frac{\phi_{tt}+\phi_t}{(H-r)^2}$, where the subscripts denote derivatives with respect to $t$. Insert this into~\eqref{eq:ode} and multiply by $(H-r)^2/(H-1)$:
\[t\,\phi_{tt}+t\,\phi_t-\phi=H-r.\]
\emph{Its solutions.} The equation without the right-hand side has the two solutions $t$ and $tE_1(t)-e^{-t}$, where $E_1(t)=\int_t^\infty\frac{e^{-s}}s\,ds$ is the exponential integral. (For the second one use $E_1'(t)=-e^{-t}/t$: its first derivative is $E_1(t)$ and its second derivative is $-e^{-t}/t$.) And $-(H-r)$ solves the equation with the right-hand side, because $\frac{d}{dt}(H-r)=-(H-r)$. Therefore
\[\phi(r)=-(H-r)+C_1t+C_2\bigl(tE_1(t)-e^{-t}\bigr).\]
\emph{The constants.} Write $t_1=t(1)$. The condition $\phi'(1)=0$ says $\phi_t(t_1)=0$, that is, $(H-1)+C_1+C_2E_1(t_1)=0$. Insert this into $\phi(1)=0$; the terms with $E_1(t_1)$ cancel and $-(H-1)(1+t_1)-C_2e^{-t_1}=0$ remains. So
\[C_2=-(H-1)(1+t_1)e^{t_1},\qquad C_1=-(H-1)-C_2E_1(t_1).\]

\step{5}{The solution is a density, and the probabilities add up to one}

\emph{In words.} We have to check that $\beta=b_H\phi''$ is positive, and to choose $b_H$ so that the total probability is one.

\emph{In formulas.} Let $\psi=(H-r)+\phi=C_1t+C_2(tE_1(t)-e^{-t})$. By~\eqref{eq:ode}, $\phi''=\frac{(H-1)\,\psi}{(H-r)^2\,g}$, so we need $\psi>0$. As a function of $t$,
\[\psi_{tt}=-C_2\,\frac{e^{-t}}t>0\qquad\text{and}\qquad\psi_t(t_1)=C_1+C_2E_1(t_1)=-(H-1)<0 .\]
A convex function whose slope is negative at the right end $t_1$ is decreasing to the left of $t_1$. So $\psi\ge\psi(t_1)=H-1>0$ on $[w,1]$. Hence $\beta=b_H\phi''>0$ on $[w,1]$. Since $\phi''>0$ and $\phi'(1)=0$, we have $\phi'(w)<0$. The total mass of the low buyers is $\int_w^1\beta=-b_H\phi'(w)$, so the choice
\[b_H=\frac1{1-\phi'(w)}\in(0,1)\]
makes the total probability equal to one.

\step{6}{The value of the instance, and the choice of the parameters}

\emph{The common loss.} Every reserve in $[w,1]$ loses the same welfare $L$, and by Step~1(iv) no other reserve loses less. Evaluate $L$ at the reserve $1$, where all low buyers are shut out and the high buyer loses nothing: $L=L(1)=\int_w^1\beta g=b_H\int_w^1\phi''g$. With~\eqref{eq:ode},
\[L=b_H(H-1)\int_w^1\Bigl[\frac1{H-r}+\frac{\phi(r)}{(H-r)^2}\Bigr]dr .\]
This has a closed form. With $t_0=t(w)$, the substitution $dt=dr/(H-r)$ and $H-r=(H-w)e^{t_0-t}$ turns the integrand into a multiple of $e^{t}\bigl(C_1t+C_2(tE_1(t)-e^{-t})\bigr)$, and
\[L=\frac{b_H(H-1)}{(H-w)\,e^{t_0}}\Bigl[C_1(t-1)e^{t}+C_2\bigl((t-1)e^{t}E_1(t)-\ln t\bigr)\Bigr]_{t=t_0}^{t=t_1}.\]
\emph{The first-best welfare.} The high buyer contributes $b_HH$. A low buyer with value $x$ contributes $\E[c]+g(x)$, and $\int_w^1\beta g=L$. So
\[W^\ast=b_HH+(1-b_H)\E[c]+L,\qquad\E[c]=(H-1)\Bigl[\frac{H}{H-1}-\frac{H}{H-w}-\ln\frac{H-w}{H-1}\Bigr].\]
\emph{The value.} The best reserve obtains $W^\ast-L$. Write $\rho(H,w)=1-L/W^\ast$ for the value of the instance, and put
\[\rho^\ast=\inf_{H>1,\,0<w<1}\rho(H,w).\]
All the quantities above are explicit in terms of $\ln$, $\exp$ and $E_1$.

\emph{The numbers.} At $H_0=2.1198357$ and $w_0=0.1347338$ a rigorous evaluation in ball arithmetic (with Arb, at $256$ bits; the program is the ancillary file \texttt{equal\_revenue/certify\_arb.py}) gives $\rho(H_0,w_0)<0.8015037352$. Hence $\rho^\ast<0.8015037352<0.8016$. This one evaluation gives the last sentence of the theorem, and it is the only numerical fact about $\rho^\ast$ that the proof of the lower bound uses (as $\gamma\le0.8016$, that is, $A\le A_0=501/124$). It bounds $\rho^\ast$ from above only. The decimal expansion of $\rho^\ast$ and the uniqueness of the minimizer need a lower bound for $\rho$ on the whole parameter domain. This is a separate certified optimization~\cite{Supp}, checked there by two independently written programs: the infimum is a minimum, attained at a unique point $H^\ast=2.11983574\ldots$, $w^\ast=0.13473384\ldots$, and it is enclosed to $50$ decimal places; in particular
\[0.8015037351<\rho^\ast<0.8015037352 .\]
The digits of $\rho^\ast$ beyond this upper bound that are quoted in Theorems~\ref{thm:main} and~\ref{thm:ub} rest on that computation, which is not reproduced in this paper. The enclosure agrees with $\rho(H_0,w_0)$ to $14$ decimal places.

\step{7}{Removing the reliance on ties}

\emph{In words.} In Step~1(i) the high buyer is indifferent between all prices in $[r,1]$, and we assumed that she takes the lowest. A different tie-breaking rule could make her take a higher one. We lower her value slightly. Then she strictly prefers the lowest price, and the bound changes by little.

\emph{In formulas.} For $0<\varepsilon<H-1$ let $G_\varepsilon$ be the buyer of the instance with the high value $H$ replaced by $H-\varepsilon$, with the same mass $b_H$ and the same low buyers. This pair $(F,G_\varepsilon)$ is treated in the proof of Corollary~\ref{cor:menus} below. Steps~1, 3 and~4 of that proof use only Steps~1 to~6 of the present one, and they show, for every tie-breaking rule:
\begin{itemize}
\item against $F$ the profit of every value up to $H-\varepsilon$ is strictly decreasing in the price, so every value above the reserve offers the reserve;
\item every reserve loses at least $L-b_H\varepsilon$;
\item the first-best welfare of $(F,G_\varepsilon)$ is $W^\ast-b_H\varepsilon$, where $W^\ast$ and $L$ are those of Step~6.
\end{itemize}
A value that equals the reserve has zero profit, and only for her does the tie-breaking rule matter. For the low values this is a single point of a density, and the bound for the high value does not use what she does there. Hence, for every tie-breaking rule,
\[\sup_r\frac{W_r(F,G_\varepsilon)}{W^\ast(F,G_\varepsilon)}\ \le\ \frac{W^\ast-L}{W^\ast-b_H\varepsilon}\ \xrightarrow[\varepsilon\to0]{}\ \rho(H,w).\]
Given $\delta>0$, choose $(H,w)$ with $\rho(H,w)<\rho^\ast+\delta/2$ and then $\varepsilon$ small. This is an instance with the bound $\rho^\ast+\delta$ for every tie-breaking rule.
\end{proof}

\subsection*{Price menus: proof of Corollary~\ref{cor:menus}}

\paragraph{The idea.} On the instance above the high buyer is indifferent between all prices in $[w,1]$. If her value is lowered a little, she strictly prefers lower prices, like everybody else. Then, whatever set of prices the designer allows, every buyer who trades picks the lowest allowed price. So a set of prices does exactly what a reserve at its lowest price does, and a reserve cannot beat $\rho(H,w)$.

\emph{Lower bound.} A reserve $r$ is the set $[r,\infty)$, and every buyer value has a best choice in it (Section~\ref{sec:model}). So $\sup_PW_P\ge\sup_rW_r$ for every instance, and the infimum over the instances is at least $\rho^\ast$ by Theorem~\ref{thm:main}(a).

\emph{Upper bound.} Fix $H>1$ and $0<w<1$, and take the seller $F$, the density $\beta$, the mass $b_H$ and the common loss $L$ of the proof above; write $W_0^\ast$ for the first-best welfare of that instance. The distribution function $F$ is continuous on $[0,\infty)$: it equals $a_0=\frac{H-1}{H-w}$ on $[0,w]$, $\frac{H-1}{H-c}$ on $[w,1]$, and $1$ above. For $0<\varepsilon<H-1$ let $G_\varepsilon$ be the buyer of that instance with the high value $H$ replaced by $H-\varepsilon$, with the same mass $b_H$ and the same low buyers. We show that on $(F,G_\varepsilon)$ every set of prices obtains at most $W_0^\ast-L$, for every tie-breaking rule.

\step{1}{Every buyer strictly prefers a lower price}

Let $v\le H-\varepsilon$. The profit $u(v,p)=(v-p)F(p)$ is continuous in $p\ge0$. Its derivative in $p$ is
\begin{itemize}
\item $-a_0$ on $(0,w)$, where $F$ is constant;
\item $\frac{(H-1)(v-H)}{(H-p)^2}$ on $(w,1)$, which is negative because $v<H$;
\item $-1$ on $(1,\infty)$, where $F=1$.
\end{itemize}
So $u(v,\cdot)$ is strictly decreasing on $[0,\infty)$. For the value $H$ itself the middle derivative would be zero: that is the indifference of the original instance. Lowering her value by $\varepsilon$ makes the preference strict.

\step{2}{A set of prices acts like a reserve at its lowest price}

Let $P$ be a set for which every buyer value has a best choice, and let $r=\inf P$. If $P$ is empty nobody trades, as under a reserve above $H$. Otherwise there are three kinds of values.
\begin{itemize}
\item \emph{A value $v<r$ stays out.} Every allowed price exceeds $v$ and gives a negative profit, because $F>0$.
\item \emph{A value $v>r$ offers $r$.} Prices in $P$ close to $r$ give her a positive profit, so she does not stay out. By Step~1 a price $p\in P$ can be a best choice only if $P$ contains no smaller price. She has a best choice by assumption; so it is $r$, and $r\in P$.
\item \emph{A value $v=r$ is indifferent.} She has the profit $0$ from staying out and from the price $r$ (if $r\in P$), and a negative profit from any other price.
\end{itemize}
These are also the choices under the reserve $r$, by Step~1 again. Hence $W_P(F,G_\varepsilon)$ is the welfare of the reserve $r$ under some tie-breaking rule for the value $v=r$.

\step{3}{Every reserve loses at least $L-b_H\varepsilon$}

Consider a reserve $r$ and any tie-breaking rule. By Step~1 every value above $r$ offers $r$.
\begin{itemize}
\item \emph{$r\le1$.} The low buyers behave as in Step~1 of the proof of Theorem~\ref{thm:ub} and lose what they lose there. The high buyer loses $\int_{(r,1]}(H-\varepsilon-c)\,dF(c)$. This is less than in the original instance, by $\varepsilon$ times the probability $1-F(r)$ of the costs that she misses. So the loss is $L-b_H\,\varepsilon\,(1-F(r))\ge L-b_H\varepsilon$. The same holds for $r<w$, where the trades are those of the reserve $w$.
\item \emph{$r>1$.} All low buyers are shut out and lose $\int_w^1\beta g=L(1)=L$, and the high buyer's loss is nonnegative.
\end{itemize}

\step{4}{Conclusion}

The first-best gain of a value $x\ge1$ is $x-\E[c]$, so lowering the high value by $\varepsilon$ lowers the first-best welfare by $b_H\varepsilon$: the first-best welfare of $(F,G_\varepsilon)$ is $W^\ast_0-b_H\varepsilon$. By Steps~2 and~3, for every $P$,
\begin{gather*}W_P(F,G_\varepsilon)\ \le\ W^\ast_0-b_H\varepsilon-(L-b_H\varepsilon)=W_0^\ast-L,\qquad\text{so}\\ \sup_P\frac{W_P(F,G_\varepsilon)}{W^\ast(F,G_\varepsilon)}\ \le\ \frac{W_0^\ast-L}{W_0^\ast-b_H\varepsilon}\ \xrightarrow[\varepsilon\to0]{}\ \frac{W_0^\ast-L}{W_0^\ast}=\rho(H,w).\end{gather*}
Taking the infimum over $H$ and $w$ gives the upper bound $\inf\rho(H,w)$, which is $\rho^\ast$. \qed

\begin{remark}\label{rem:menus}
The upper bound uses only the instance of Theorem~\ref{thm:ub}; the equality needs Theorem~\ref{thm:main}. The corollary is stated for the sets $P$ in which every buyer value has a best choice, because otherwise the welfare of $P$ is not defined by the model. Closed sets, and in particular reserves, fixed prices and finite lists of prices, have this property.
\end{remark}

\section{The canonical reserve: proof of Proposition~\ref{prop:canon}}\label{app:canon}

\paragraph{What the proposition is about.} Fix a seller and a loss fraction $\lambda$. By (F3), a random reserve that loses at most the fraction $\lambda$ of the first-best welfare \emph{at every single buyer value} guarantees $1-\lambda$ against every buyer. We call such a random reserve \emph{admissible}. The proposition describes the admissible random reserves of a seller completely: there is a smallest one, it can be computed, and if it does not exist then some buyer defeats every reserve.

\paragraph{The idea behind the construction.} Consider a buyer whose value $u$ lies inside the range of the costs. A reserve \emph{above} her value shuts her out, and she loses everything. A reserve \emph{below} her value lets her trade, and she loses less. So her condition~\eqref{eq:stark} is satisfied only if enough of the reserve's mass lies below $u$: it is a \emph{lower} bound on the mass of the reserves below $u$. How large the bound is depends on how the mass below $u$ is distributed, because lower reserves let her shade more. We take all these lower bounds with equality, from left to right. The result is the function $N_\lambda$.

\paragraph{Roadmap.} Lemma~\ref{lem:loss} describes the loss of one buyer value under all reserves. Steps~1 and~2 show that ``take the lower bounds with equality'' defines a unique function $N_\lambda$, as the fixed point of a contraction. Step~3 shows that every admissible random reserve has at least this much mass to the left of every point. Steps~4 and~5 show that $N_\lambda$ is itself admissible when it stays below $1$. Step~6 shows that when it does not, an explicit buyer defeats every reserve. Step~7 puts the parts together.

\paragraph{Setting.} Fix a seller with $m>0$ and $\lambda\in(0,1)$; $\rho=1-\lambda$ and $E(\ell)=\lambda m/\rho$. The price $\ell$ exists and is unique because $E$ is continuous, strictly increasing once positive, and unbounded. A value $v\le\ell$ needs no protection: even if she never trades she loses $E(v)\le\lambda\,(m+E(v))$, because $\rho E(v)\le\rho E(\ell)=\lambda m$. This is why the canonical reserve starts at $\ell$.

\begin{lemma}[Structure of the loss]\label{lem:loss}
Let $E(v)>0$.
\begin{enumerate}[label=(\alph*)]
\item For $c<v$ the set $I_v(c)=\{r<v:\ p_r(v)<c\}$ of reserves under which the value $v$ misses the cost $c$ is an interval $[0,T_v(c))$ or $[0,T_v(c)]$ with $T_v(c)\le c$ (it may be empty, and then $T_v(c)=0$), and $T_v(c)$ is nondecreasing in $c$. Moreover
\begin{equation}\label{eq:lossform}L(r,v)=E(v)\,\mathbf 1_{r\ge v}+\int_{[0,v)}(v-c)\,\mathbf 1_{r\in I_v(c)}\,dF(c).\end{equation}
\item For fixed $r$ the function $v\mapsto L(r,v)$ is upper semicontinuous and left-continuous, and $L$ is jointly Borel.
\end{enumerate}
\end{lemma}
\emph{How to read it.} Part~(a) looks at the loss cost by cost. The value $v$ misses the cost $c$ if she bids below $c$. Raising the reserve pushes her bid up, so she misses $c$ under the low reserves and not under the high ones; $T_v(c)$ is the reserve at which she stops missing $c$. The formula says: her loss is the sum, over the costs below her value, of the gain $v-c$ from each cost that she misses. Part~(b) says how the loss changes with the value. As her value rises through a point her bid can jump, but only upward, and at the point of the jump she still makes the lower bid, because ties are adverse. A higher bid means a smaller loss. So the loss can jump only downward, and at a jump it has its value from the left.
\begin{proof}
(a) \emph{The reserves that miss $c$ form an initial interval.} By (F2) the lowest optimal price $p_r(v)$ is nondecreasing in $r<v$. So if she bids below $c$ under a reserve $r$, she also bids below $c$ under every lower reserve. And $p_r(v)\ge r$, so a reserve at or above $c$ never belongs to $I_v(c)$: thus $I_v(c)\subseteq[0,c)$ and $T_v(c)\le c$. A larger cost is missed under more reserves, so $T_v(c)$ is nondecreasing in $c$.

\emph{The formula.} If $r\ge v$ she stays out and loses $E(v)$. If $r<v$ she trades at the price $p_r(v)$ and loses exactly the gains of the costs in $(p_r(v),v)$; and $c>p_r(v)$ is the same as $r\in I_v(c)$.

(b) \emph{The optimal profit.} Let $\Pi_r(v)=\max\{0,\sup_{p\ge r}(v-p)F(p)\}$. For each price the profit $(v-p)F(p)$ is an affine function of $v$ whose slope is the acceptance probability $F(p)\in[0,1]$. A supremum of such functions is convex and $1$-Lipschitz in $v$. Because $F$ is right-continuous, the supremum may be taken over rational prices.

\emph{Its left derivative is the acceptance probability of the adverse action.} Call an action optimal at $v$ if it attains $\Pi_r(v)$; staying out counts as an action with acceptance probability $0$. We claim that the left derivative $\Pi_{r,-}'(v)$ is the smallest acceptance probability among the optimal actions at $v$. Let $v'<v$, let $s'$ be the acceptance probability of an action that is optimal at $v'$, and $s$ that of an action that is optimal at $v$. Using each action at the other value,
\[\Pi_r(v)\ \ge\ \Pi_r(v')+s'(v-v'),\qquad\Pi_r(v')\ \ge\ \Pi_r(v)-s\,(v-v').\]
So $s'\le\frac{\Pi_r(v)-\Pi_r(v')}{v-v'}\le s$: the slope from the left is at most every optimal acceptance probability at $v$. Conversely, let $v'\uparrow v$. Along a subsequence the optimal actions at $v'$ converge to an action at $v$, and their acceptance probabilities converge to some $s_\ast$. The limit action is optimal at $v$, with acceptance probability $s_\ast$ (the profit is upper semicontinuous in the price, and $\Pi_r$ is continuous). By the first inequality the left derivative is at least $s_\ast$. So the left derivative is attained by an optimal action, and it is the smallest.

\emph{The adverse price.} With adverse ties the buyer takes the lowest optimal price, which is the optimal action with the smallest acceptance probability. So her acceptance probability is $\Pi'_{r,-}(v)$, and when $\Pi_r(v)>0$ her price is $p_r(v)=v-\Pi_r(v)/\Pi'_{r,-}(v)$.

\emph{Semicontinuity.} The left derivative of a convex function is nondecreasing and left-continuous, hence also lower semicontinuous. So $p_r(\cdot)$ is left-continuous and lower semicontinuous where the profit is positive. The realized gains are $\Pi_r(v)+E(p_r(v))$ by (F1), and $E$ is continuous and nondecreasing; so the gains are left-continuous and lower semicontinuous there. Where the profit is zero the gains are zero, and the values with zero profit form an initial interval. So the gains are lower semicontinuous and left-continuous in $v$ everywhere, and $L(r,v)$ is $E(v)$ minus the gains.

\emph{Measurability.} $\Pi_r$ and its left derivative are described by countably many prices and difference quotients, which gives joint measurability.
\end{proof}

\paragraph{The loss under a random reserve.} Let $X>\ell$ and let $\mathcal N_X$ be the set of continuous nondecreasing functions $N\colon[0,X]\to[0,\infty)$ that vanish on $[0,\ell]$. Such an $N$ is the distribution function of an atomless measure $dN$. Integrate~\eqref{eq:lossform} against $dN$ over the reserves below $v$ and exchange the order of integration (Fubini). The cost $c$ is missed under the reserves in $I_v(c)$, and $dN$ gives the same mass $N(T_v(c))$ to $[0,T_v(c))$ and to $[0,T_v(c)]$. So
\begin{equation}\label{eq:SN}S_N(v):=\int_{[0,v)}L(r,v)\,dN(r)=\int_{[0,v)}(v-c)\,N\bigl(T_v(c)\bigr)\,dF(c)\qquad(0<v\le X).\end{equation}
In words: the gain $v-c$ from the cost $c$ is lost with the probability $N(T_v(c))$ that the reserve is low enough for her to miss it.

\paragraph{The map $\A$.} Put $\psi_N(u)=\rho-\lambda m/E(u)+S_N(u)/E(u)$ for $u\ge\ell$. Then $\psi_N(\ell)=0$, and $(\A N)(x)=\max\{0,\sup_{\ell\le u\le x}\psi_N(u)\}$ for $x\ge\ell$, $(\A N)(x)=0$ for $x\le\ell$. Here is where $\psi_N$ comes from. Suppose that a random reserve has the distribution function $N$ below $u$ and the mass $a$ below $u$ in total. The value $u$ loses $S_N(u)$ from the reserves below her, and $E(u)$ from each reserve at or above her, which have the mass $1-a$. Her condition~\eqref{eq:stark} is $S_N(u)+E(u)(1-a)\le\lambda\,(m+E(u))$. Solved for $a$, this is $a\ge\psi_N(u)$. So $\psi_N(u)$ is the least mass that the value $u$ needs below her, and $(\A N)(x)$ is the least mass that all values up to $x$ need below $x$.

\step{1}{$\A$ maps $\mathcal N_X$ into itself}

\emph{What has to be shown.} $\A N$ is nonnegative, nondecreasing and zero on $[0,\ell]$ by its definition. The point is that it is \emph{continuous}, although $\psi_N$ need not be.

\emph{$\psi_N$ can jump only downward.} By Lemma~\ref{lem:loss}(b) the loss $L(r,v)$ is upper semicontinuous and left-continuous in $v$. The losses are bounded by $X$ on $[0,X]$, and the single reserve $r=v$ has no mass. So we may pass to the limit under the integral: by bounded convergence $S_N$ is left-continuous, and by the reverse Fatou lemma it is upper semicontinuous. The same holds for $\psi_N$, because $E$ is continuous and positive on $[\ell,X]$.

\emph{The running maximum of such a function is continuous.} A running maximum can only jump upward. It has no jump at a point from the left, because the function is left-continuous: its value at the point is the limit of the values before it. It has no jump to the right of a point, because the function is upper semicontinuous: just after the point it is not larger than at the point. In particular a positive supremum is attained.

\step{2}{$\A$ is monotone and a contraction}

\emph{Monotone.} If $N_1\le N_2$ then $S_{N_1}\le S_{N_2}$ by~\eqref{eq:SN}, so $\A N_1\le\A N_2$. In words: more mass on low reserves lets every buyer shade more, so every buyer needs more mass below her.

\emph{A contraction, in words.} Changing $N$ changes the loss of the value $u$ only through the costs that she can miss under a reserve that $N$ charges. These are the costs above $\ell$. The costs up to $\ell$ carry a fixed share of her gains, at least $E(\ell)$, and this share is not affected. So a change of $N$ by $\epsilon$ changes $\psi_N(u)$ by less than $\epsilon$.

\emph{A contraction, in formulas.} Since $T_u(c)\le c$, a cost $c\le\ell$ has $N_i(T_u(c))=0$. Hence for $\ell<u\le X$, by~\eqref{eq:SN},
\[\bigl|S_{N_1}(u)-S_{N_2}(u)\bigr|\le\|N_1-N_2\|_\infty\int_{\ell<c<u}(u-c)\,dF(c)\le\|N_1-N_2\|_\infty\bigl(E(u)-E(\ell)\bigr).\]
The last step holds because $\int_{c<u}(u-c)\,dF(c)=E(u)$ and $\int_{c\le\ell}(u-c)\,dF(c)\ge\int_{c\le\ell}(\ell-c)\,dF(c)=E(\ell)$. Divide by $E(u)$ and use $E(u)\le E(X)$: $|\psi_{N_1}(u)-\psi_{N_2}(u)|\le(1-E(\ell)/E(X))\,\|N_1-N_2\|_\infty$. Taking the supremum over $u$ and the positive part does not increase a difference. So
\[\|\A N_1-\A N_2\|_\infty\ \le\ \Bigl(1-\frac{E(\ell)}{E(X)}\Bigr)\,\|N_1-N_2\|_\infty .\]

\emph{The fixed point.} By Steps~1 and~2 and Banach's fixed-point theorem, $\A$ has a unique fixed point in $\mathcal N_X$. The fixed points for different $X$ agree on the common domain, because $(\A N)(x)$ depends on $N$ below $x$ only; they define $N_\lambda$ on $[0,\infty)$. The iterates $N^{(0)}=0$, $N^{(j+1)}=\A N^{(j)}$ increase, because $\A$ is monotone and $\A0\ge0$, and they converge to $N_\lambda$ uniformly on compact sets.

\step{3}{Minimality: part~(i)}

\emph{In words.} Any random reserve that protects the values up to $x$ must satisfy all the lower bounds. The iterates $N^{(j)}$ are built from these lower bounds, starting from nothing. So by induction the random reserve has at least the mass $N^{(j)}$ below every point, and in the limit at least $N_\lambda$.

\emph{In formulas.} Let $\mu$ be a probability measure on reserves that satisfies~\eqref{eq:stark} for all $v\le x$. We show $N^{(j)}(y)\le\mu[0,y)$ for all $y\le x$ by induction on $j$; for $j=0$ there is nothing to show. Let $\ell<u\le y$. By (F2) the reserves at or above $u$ lose $E(u)$, so~\eqref{eq:stark} at $u$ reads
\begin{gather*}\int_{[0,u)}L(r,u)\,d\mu(r)+E(u)\bigl(1-\mu[0,u)\bigr)\le\lambda\bigl(m+E(u)\bigr),\qquad\text{that is,}\\ \mu[0,u)\ \ge\ \rho-\frac{\lambda m}{E(u)}+\frac1{E(u)}\int_{[0,u)}L(r,u)\,d\mu(r).\end{gather*}
Now bound the integral from below. By~\eqref{eq:lossform} the cost $c$ is missed under all reserves in $[0,T_u(c))$, and by the induction hypothesis $\mu$ gives this interval at least the mass $N^{(j)}(T_u(c))$:
\[\int_{[0,u)}L(r,u)\,d\mu(r)\ \ge\ \int(u-c)\,\mu[0,T_u(c))\,dF(c)\ \ge\ \int(u-c)\,N^{(j)}(T_u(c))\,dF(c)=S_{N^{(j)}}(u).\]
Hence $\mu[0,y)\ge\mu[0,u)\ge\psi_{N^{(j)}}(u)$ for all such $u$. Taking the supremum over $u$ gives $\mu[0,y)\ge N^{(j+1)}(y)$.

\step{4}{Far above the costs nothing has to be checked}

\emph{In words.} A buyer whose value is far above almost all costs loses little under any reserve below her value: she can always offer a price that almost every seller accepts, and such a price is small compared with her value.

\emph{In formulas.} Let $F(h)\ge1-\lambda/2$ and $X=2h/\lambda$. For $v\ge X$ and $r<v$ we claim $L(r,v)\le\lambda v\le\lambda w^\ast(v)$.
\begin{itemize}
\item If $r\le h$, the price $h$ is allowed, so her optimal profit is at least $(v-h)F(h)$, and her gains are at least her profit.
\item If $r>h$, she has a positive profit from offering $r$, so she trades, at a price above $h$. Then she trades with every cost up to $h$, and her gains are at least $(v-h)F(h)$.
\end{itemize}
In both cases $L(r,v)\le E(v)-(v-h)F(h)\le v\bigl(1-F(h)\bigr)+h$, using $E(v)\le v$. The first term is at most $\lambda v/2$, and $h=\lambda X/2\le\lambda v/2$.

\step{5}{Feasibility: part~(ii)}

\emph{In words.} If $N_\lambda$ has not exceeded one at the horizon $X$, it is the distribution function of a probability measure: put the mass that is left at the reserve $X$. This measure is admissible. The values up to $\ell$ need nothing; the values between $\ell$ and $X$ are protected by the fixed-point equation; and the values above $X$ are protected by Step~4.

\emph{In formulas.} Suppose $N_\lambda(X)\le1$, and let $\mu_\lambda$ be the measure with $\mu_\lambda[0,x)=N_\lambda(x)$ for $x\le X$ and the remaining mass $1-N_\lambda(X)$ at the reserve $X$.
\begin{itemize}
\item \emph{$v\le\ell$.} The loss is at most $E(v)\le\lambda w^\ast(v)$, as noted in the setting.
\item \emph{$\ell<v\le X$.} The fixed-point equation gives $N_\lambda(v)\ge\psi_{N_\lambda}(v)$. By the computation at the beginning of Step~3 this is~\eqref{eq:stark} at $v$.
\item \emph{$v>X$.} All reserves in the support of $\mu_\lambda$ are below $v$, and Step~4 applies to each of them.
\end{itemize}
So $\mu_\lambda$ satisfies~\eqref{eq:stark} for all $v$. By Step~3, applied to $\mu_\lambda$, we get $N_\lambda\le\mu_\lambda[0,\cdot)\le1$ everywhere.

\step{6}{A buyer who defeats every reserve: part~(iii)}

\emph{In words.} Suppose $N_\lambda(x)>1$: the values up to $x$ need more than the whole mass below $x$. We want a buyer, with finitely many values, against whom \emph{every} reserve loses more than the fraction $\lambda$. The buyer is built along the same recursion that built $N_\lambda$. Take the value $u$ whose lower bound is the binding one. She is hurt by every reserve at or above $u$. She is also hurt by the reserves below her thresholds $T_u(c)$, where she misses costs. To punish a reserve that avoids both, we add, for each threshold $t$, a smaller buyer who needs mass below $t$; this buyer exists by induction. The weights are chosen so that the harm that the value $u$ suffers from a reserve below a threshold is exactly what the smaller buyer was allowed as slack.

\emph{The statement that is proved by induction.} For every $j$, every $x$ and every $\delta>0$ there is a finite measure $Q$ with finite support in $(\ell,x]$ such that
\begin{equation}\label{eq:witness}\int\bigl[L(r,v)-\lambda w^\ast(v)\bigr]\,dQ(v)\ \ge\ N^{(j)}(x)-\mathbf 1_{r<x}-\delta\qquad\text{for every reserve }r.\end{equation}
The left-hand side is the loss of the buyer $Q$ under the reserve $r$ minus the fraction $\lambda$ of her first-best welfare. The right-hand side says: a reserve at or above $x$ exceeds the allowed loss by about $N^{(j)}(x)$, and a reserve below $x$ by about $N^{(j)}(x)-1$. If $N^{(j)}(x)>1$, both are positive.

\emph{The start.} For $j=0$, or if $N^{(j)}(x)=0$, take $Q=0$.

\emph{The binding value and its thresholds.} Otherwise $N^{(j)}(x)=\psi_{N^{(j-1)}}(u)$ for some $u\in(\ell,x]$, by Step~1. Group the costs $c<u$ into finitely many groups according to the value of $T_u(c)$; let $t_i$ be the infimum of $T_u(c)$ over the $i$th group and $w_i=\int_{\text{group }i}(u-c)\,dF(c)$ the gains of the value $u$ from the costs of the group. Since $N^{(j-1)}$ is uniformly continuous and $T_u(\cdot)$ is monotone, the groups can be chosen so fine that
\begin{gather*}\sum_iw_i\le E(u),\qquad\sum_iw_i\,N^{(j-1)}(t_i)\ \ge\ S_{N^{(j-1)}}(u)-\tfrac\delta2E(u),\\ L(r,u)\ \ge\ E(u)\mathbf 1_{r\ge u}+\sum_iw_i\mathbf 1_{r<t_i}.\end{gather*}
The first holds because the groups are disjoint. The second says that replacing $T_u(c)$ by $t_i$ within a group changes~\eqref{eq:SN} by little. The third is~\eqref{eq:lossform}: under a reserve $r<t_i$ the value $u$ misses all costs of the $i$th group, because $[0,t_i)\subseteq I_u(c)$ for these costs.

\emph{The buyer.} Let $Q_i$ satisfy~\eqref{eq:witness} for $(j-1,t_i,\delta/2)$, and put
\[Q=\frac1{E(u)}\Bigl(\delta_u+\sum_iw_iQ_i\Bigr),\]
where $\delta_u$ is a unit mass at the value $u$.

\emph{The verification.} Fix a reserve $r$. The value $u$ contributes $L(r,u)-\lambda(m+E(u))$, and each $Q_i$ contributes at least $N^{(j-1)}(t_i)-\mathbf 1_{r<t_i}-\frac\delta2$. So
\begin{align*}
E(u)\int\bigl[L-\lambda w^\ast\bigr]\,dQ&\ \ge\ E(u)\mathbf 1_{r\ge u}+\sum_iw_i\mathbf 1_{r<t_i}-\lambda\bigl(m+E(u)\bigr)\\
&\qquad+\sum_iw_i\bigl[N^{(j-1)}(t_i)-\mathbf 1_{r<t_i}-\tfrac\delta2\bigr]\\
&\ \ge\ E(u)\bigl[1-\mathbf 1_{r<u}\bigr]-\lambda m-\lambda E(u)+S_{N^{(j-1)}}(u)-\delta E(u).
\end{align*}
In the first two lines the terms $w_i\mathbf 1_{r<t_i}$ cancel: this is the cancellation described above. The last line uses the first two properties of the groups. Divide by $E(u)$: the right-hand side becomes $\psi_{N^{(j-1)}}(u)-\mathbf 1_{r<u}-\delta$, because $1-\lambda=\rho$. This equals $N^{(j)}(x)-\mathbf 1_{r<u}-\delta$, and $\mathbf 1_{r<u}\le\mathbf 1_{r<x}$ because $u\le x$. This proves~\eqref{eq:witness}.

\emph{Conclusion.} If $N_\lambda(x)>1$, choose $j$ and $\delta$ with $N^{(j)}(x)>1+2\delta$. Then the right-hand side of~\eqref{eq:witness} is larger than $\delta$ for every $r$. Normalize $Q$ to a probability measure $G$: for \emph{every} reserve $r$,
\[\int L(r,v)\,dG(v)\ \ge\ \lambda W^\ast(F,G)+\frac{\delta}{Q(\mathbb R)} .\]

\step{7}{The criterion}

If $N_\lambda\le1$ everywhere, then by Step~5 and (F3) the guarantee against $F$ is at least $1-\lambda$. If $N_\lambda(x)>1$ for some $x$, the buyer of Step~6 shows that it is smaller. By Step~5, $N_\lambda\le1$ everywhere if and only if $N_\lambda(X)\le1$.\qed

\begin{lemma}[Dependence on the target]\label{lem:lip}
$N_\lambda$ is nonincreasing in $\lambda$, and for $0<\lambda_0\le\lambda_1,\lambda_2<1$, $X>\ell_0$ and $x\le X$, with $\ell_0$ the activation price of $\lambda_0$,
\[\bigl|N_{\lambda_1}(x)-N_{\lambda_2}(x)\bigr|\ \le\ |\lambda_1-\lambda_2|\,\Bigl(1+\frac m{E(\ell_0)}\Bigr)\frac{E(X)}{E(\ell_0)}.\]
\end{lemma}
\emph{How to read it.} A larger allowed loss needs less protection, so the canonical reserve carries less mass. And the canonical reserve changes continuously with the target, at a controlled rate.
\begin{proof}
\emph{Monotone.} The bracket $\rho-\lambda m/E(u)+S_N(u)/E(u)$ decreases in $\lambda$, so the iterates do, and so does their limit.

\emph{Lipschitz, in words.} The two targets have different activation prices, so their maps take the supremum over different intervals and act on different spaces. We first write both on the larger interval. Then the two maps differ only through the target in the bracket, and the contraction does the rest.

\emph{Lipschitz, in formulas.} Let $\lambda_1\le\lambda_2$; the other case is the same with the names exchanged. Write $\ell_i$, $\rho_i=1-\lambda_i$, $\psi^i_N$ and $\A_i$ for the activation price, the target, the bracket and the map of $\lambda_i$, and $N_i$ for its fixed point. Since $E(\ell_i)=\lambda_im/\rho_i$ increases with $\lambda_i$, we have $\ell_0\le\ell_1\le\ell_2$. If $X\le\ell_1$ both fixed points vanish on $[0,X]$ and there is nothing to prove; let $X>\ell_1$.
\begin{itemize}
\item \emph{The second map on the larger interval.} $N_2$ vanishes on $[0,\ell_2]$. For $\ell_1\le u\le\ell_2$ every cost $c<u$ has $T_u(c)\le c<\ell_2$, so $N_2(T_u(c))=0$ and $S_{N_2}(u)=0$ by~\eqref{eq:SN}. Hence $\psi^2_{N_2}(u)=\rho_2-\lambda_2m/E(u)\le\rho_2-\lambda_2m/E(\ell_2)=0$ there. Adding these values of $u$ to the supremum does not change its positive part: $N_2(x)=(\A_2N_2)(x)=\max\{0,\sup_{\ell_1\le u\le x}\psi^2_{N_2}(u)\}$ for $x\ge\ell_1$.
\item \emph{The first map applied to $N_2$.} $N_2$ also vanishes on $[0,\ell_1]$, so it lies in the space on which $\A_1$ acts, and $(\A_1N_2)(x)=\max\{0,\sup_{\ell_1\le u\le x}\psi^1_{N_2}(u)\}$.
\item \emph{The two brackets.} For the same function $N_2$ and $\ell_1\le u\le X$, $\psi^1_{N_2}(u)-\psi^2_{N_2}(u)=(\lambda_2-\lambda_1)\,(1+m/E(u))$, which lies between $0$ and $\epsilon:=|\lambda_1-\lambda_2|\,(1+m/E(\ell_0))$, because $E(u)\ge E(\ell_1)\ge E(\ell_0)$. A supremum over the same interval and a positive part do not increase a difference, so $\|\A_1N_2-N_2\|_\infty\le\epsilon$.
\item \emph{The contraction.} By Step~2, $\A_1$ is a contraction on $[0,X]$ with the factor $1-E(\ell_1)/E(X)\le\kappa:=1-E(\ell_0)/E(X)$.
\end{itemize}
Hence, with $N_1=\A_1N_1$ and $N_2=\A_2N_2$,
\[\|N_1-N_2\|_\infty=\|\A_1N_1-\A_2N_2\|_\infty\le\|\A_1N_1-\A_1N_2\|_\infty+\|\A_1N_2-\A_2N_2\|_\infty\le\kappa\,\|N_1-N_2\|_\infty+\epsilon,\]
and $\|N_1-N_2\|_\infty\le\epsilon/(1-\kappa)=\epsilon\,E(X)/E(\ell_0)$.
\end{proof}

\section{A worst pair and its shape: proof of Lemma~\ref{lem:attain}}\label{app:attain}

\paragraph{What the lemma says, and why it is needed.} The guarantee $\gamma$ is an infimum over all pairs of distributions. The rest of the paper studies a pair at which the infimum is \emph{attained}, because for such a pair every small change must fail to make things worse, and this gives equations. The lemma says that a worst pair exists, and that one can be chosen with a simple shape: the seller has a largest cost $T$, and the buyer has exactly one value above $T$.

\paragraph{Roadmap.} Step~1 shows that some pair of distributions is worst, by a compactness argument; the only delicate point is that losses can only go up in the limit (Lemma~\ref{lem:usc}). Step~2 replaces its buyer by one with bounded support, using the defeating buyers of Proposition~\ref{prop:canon}. Step~3 shows that such a buyer must have values well above all costs: if the seller is cut just below his largest cost $T$, the pair cannot become worse, and this forces $T\le\gamma H$. Step~4 shows that the canonical reserve has mass to spare at $T$. Step~5 uses this to find a worst buyer with exactly one value above $T$.

\paragraph{Notation.} Write $\lambda^\ast=1-\gamma$. Thus $\lambda^\ast$ is the supremum, over all pairs, of the smallest loss fraction $\inf_r\int L(r,v)\,dG(v)/W^\ast(F,G)$: the fraction of the first-best welfare that even the best reserve loses. By Theorem~\ref{thm:ub}, $\lambda^\ast>0$. We write $L_F$ for the loss when it matters which seller is meant.

\begin{lemma}[Semicontinuity in the pair]\label{lem:usc}
Let $F_n\to F$ weakly, with bounded means, let $v_n\to v$ and fix $r$. Then $\limsup_nL_{F_n}(r,v_n)\le L_F(r,v)$.
\end{lemma}
\emph{How to read it.} If sellers and buyer values converge, the loss in the limit is at least the limit of the losses. The loss can jump \emph{up} in the limit, and the reason is the tie-breaking: in the limit the buyer may be exactly indifferent between two prices that she strictly ranked before, and adverse ties then give her the lower price. It cannot jump down.
\begin{proof}
It is easier to work with the realized gains, since the loss is the first-best gain minus the realized gains. Write $E_n,E$ for the gain functions.

\emph{The first-best gains converge.} $E_n(x_n)\to E(x)$ whenever $x_n\to x$, because $E_n(x)=\int_0^xF_n$ and $F_n\to F$ almost everywhere.

\emph{The optimal profit does not fall in the limit.} Let $\Pi_n,\Pi$ be the optimal profits of $v_n,v$ under the reserve $r$. Let $p\ge r$ be optimal for $v$, and let $q\downarrow p$ run through continuity points of $F$. Then $(v_n-q)F_n(q)\to(v-q)F(q)$, and as $q\downarrow p$ this tends to $(v-p)F(p)=\Pi$. So $\liminf\Pi_n\ge\Pi$.

\emph{The realized gains do not fall in the limit.} Let $A_n,A$ be the realized gains with adverse ties. If $\Pi=0$ then $A=0\le A_n$. Let $\Pi>0$. Pass to a subsequence along which $A_n$ converges to $\liminf A_n$, the adverse prices $p_n\in[r,v_n]$ converge to some price $p_\ast$, and $F_n(p_n)$ converges to some number $s$. Weak convergence gives $s\le F(p_\ast)$. Then
\[\Pi\ \le\ \lim\Pi_n=\lim\,(v_n-p_n)F_n(p_n)=(v-p_\ast)\,s\ \le\ (v-p_\ast)F(p_\ast)\ \le\ \Pi .\]
So all of these are equal: the price $p_\ast$ is optimal for $v$, and $s=F(p_\ast)$. By (F1) the realized gains are the profit plus the seller's surplus at the bid, so $A_n=\Pi_n+E_n(p_n)\to\Pi+E(p_\ast)$. The adverse price for $v$ is the \emph{lowest} optimal one, so it is at most $p_\ast$, and $E$ is nondecreasing; hence $\Pi+E(p_\ast)\ge A$. So $\liminf A_n\ge A$.

\emph{Conclusion.} $L_{F_n}(r,v_n)=E_n(v_n)-A_n$, and $E_n(v_n)\to E(v)$.
\end{proof}

\step{1}{A worst pair exists}

\emph{In words.} Take pairs whose loss fractions approach $\lambda^\ast$, bring them to a common scale, and pass to a limit. The limit pair loses at least as much under every reserve, by Lemma~\ref{lem:usc}. The only danger is that welfare escapes to infinity through very large buyer values; we show that such values lose little.

\emph{A converging sequence.} Let $(F_n,G_n)$ be pairs whose smallest loss fractions $\beta_n$ tend to $\lambda^\ast$, scaled so that $\E[c_n]+\E[v_n]=1$. Then $D_n:=W^\ast(F_n,G_n)\in[\frac12,1]$, because $\max(c,v)$ lies between $\frac12(c+v)$ and $c+v$. The means are bounded, so both sequences are tight, and along a subsequence $F_n\to F$, $G_n\to G$ weakly and $D_n\to D$. By Fatou's lemma $D^\ast:=W^\ast(F,G)\le D$.

\emph{Large buyer values lose little.} Fix a reserve $r$ and numbers $M>h\ge r$. By Markov's inequality $1-F_n(h)\le1/h$. A value $v>M$ may offer $h$, so by (F1) her gains are at least $(v-h)F_n(h)$, and
\[L_{F_n}(r,v)\ \le\ E_n(v)-(v-h)F_n(h)\ \le\ v-(v-h)\Bigl(1-\frac1h\Bigr)\ \le\ h+\frac vh .\]
Integrate over the values above $M$, using $\Pr[v_n>M]\le1/M$ and $\E[v_n]\le1$:
\[\int_{v>M}L_{F_n}(r,v)\,dG_n(v)\ \le\ \frac hM+\frac1h .\]

\emph{Passing to the limit.} Realize $v_n\to v$ almost surely (Skorokhod's theorem). The losses of the values up to $M$ are bounded by $M$, so Lemma~\ref{lem:usc} and the reverse Fatou lemma apply to them. Together with the bound for the large values,
\[\int L_F(r,v)\,dG(v)\ \ge\ \limsup_n\int L_{F_n}(r,v)\,dG_n(v)-\frac hM-\frac1h\ \ge\ \lambda^\ast D-\frac hM-\frac1h .\]
The second inequality holds because every reserve loses at least $\beta_nD_n$ against $(F_n,G_n)$. Let $M\to\infty$ and then $h\to\infty$: every reserve loses at least $\lambda^\ast D$ against $(F,G)$.

\emph{The limit pair is a worst pair.} A loss is at most the first-best gains, hence at most $D^\ast$; so $\lambda^\ast D\le D^\ast\le D$. In particular $D^\ast>0$, and the smallest loss fraction of $(F,G)$ is at least $\lambda^\ast D/D^\ast\ge\lambda^\ast$. It cannot be more than $\lambda^\ast$. So $(F,G)$ attains $\lambda^\ast$. Its seller has $m>0$, since otherwise the reserve $0$ loses nothing.

\step{2}{The buyer may be taken bounded}

\emph{In words.} Keep the seller $F$ of Step~1 and forget its buyer. For every target $\tau$ slightly below $\lambda^\ast$ the seller does not admit the guarantee $1-\tau$, so Proposition~\ref{prop:canon} gives a buyer who defeats every reserve at the level $\tau$, and this buyer has finitely many values in a fixed bounded interval. A limit of these buyers is a worst buyer with bounded support.

\emph{In formulas.} Let $F(h_0)\ge1-\lambda^\ast/4$ and $X_0=4h_0/\lambda^\ast$. For $\lambda^\ast/2\le\tau<\lambda^\ast$ the guarantee against $F$ is smaller than $1-\tau$. By Proposition~\ref{prop:canon}, $N_\tau(X)>1$ for the horizon $X=2h_0/\tau\le X_0$ of that target, and Step~6 of its proof gives a buyer $G_\tau$ on $[0,X_0]$ against whom every reserve loses at least $\tau W^\ast(F,G_\tau)$. Let $G'$ be a weak limit as $\tau\uparrow\lambda^\ast$. By Lemma~\ref{lem:loss}(b), $v\mapsto L(r,v)$ is upper semicontinuous and bounded on $[0,X_0]$, so the loss of a reserve can only go up in the limit; and $w^\ast$ is continuous, so the first-best welfare converges. Hence every reserve loses at least $\lambda^\ast W^\ast(F,G')$ against $G'$, and $W^\ast(F,G')\ge m>0$. So $(F,G')$ is a worst pair, and $G'$ has bounded support.

The same argument proves a statement that we use twice below: \emph{if buyers $G_\tau$ supported in a fixed compact set lose at least $\tau W^\ast$ under every reserve, a weak limit as $\tau\uparrow\lambda^\ast$ is a worst buyer for $F$.}

\step{3}{No costs above the buyer's values, and $T\le\gamma H$}

Let $(F,G)$ be a worst pair with $H:=\operatorname{ess\,sup}G<\infty$.

\emph{No costs above $H$.} If $\Pr[c>H]>0$, replace $c$ by $\min\{c,H\}$. No buyer value gains from a cost at or above $H$, and the acceptance probability of every price below $H$ is unchanged; so all losses are unchanged. But $W^\ast$ decreases strictly. The loss fraction would exceed $\lambda^\ast$, which is impossible. Hence $T:=\operatorname{ess\,sup}F\le H$, and $T>0$.

\emph{The largest cost must be far below the largest value, in words.} Consider the sellers with costs near the top, $c>U$ for some $U$ close to $T$. They contribute a lot to the first-best welfare, because $\max(c,v)\ge c$, but they can contribute to the loss only through buyers whose values are above their costs. If we remove these sellers, the pair that remains is not worse than a worst pair. Writing this out shows that the removed sellers must have carried at least their share $\lambda^\ast$ of loss, and that is possible only if the buyer has enough value above $T$.

\emph{Removing the top costs.} Let $U<T$ with $q:=F(U)>0$, and let $F^U$ be the law of $c$ given $c\le U$. We claim that for every reserve $r\le U$ and every value $v$,
\begin{equation}\label{eq:cond}q\,L_{F^U}(r,v)\ \ge\ L_F(r,v)-\E\bigl[(v-c)^+\mathbf 1_{c>U}\bigr].\end{equation}
The last term is the first-best gain from the removed sellers. To see the claim, compare what the buyer does against the two sellers. The profits of the prices in $[r,U]$ under $F^U$ are those under $F$ divided by $q$, and under $F^U$ a price above $U$ is worse than the price $U$.
\begin{itemize}
\item If under $F$ she stays out, she stays out under $F^U$.
\item If under $F$ she trades at a price $p\le U$, then $p$ is also her lowest optimal price under $F^U$, and $q$ times her gains under $F^U$ equals her gains under $F$.
\item If under $F$ she trades at a price above $U$, then under $F$ she trades with every cost up to $U$; her gains from these costs are the most that $q$ times her gains under $F^U$ can be.
\end{itemize}
In all cases $q$ times her gains under $F^U$ is at most her gains under $F$. And $q$ times her first-best gains under $F^U$ is $E(v)-\E[(v-c)^+\mathbf 1_{c>U}]$. Subtracting gives~\eqref{eq:cond}.

\emph{Integrating.} Under $F^U$ a reserve above $U$ loses at least as much as the reserve $U$, under which every value above $U$ trades with all costs. So for $(F^U,G)$ it is enough to consider reserves $r\le U$, and some such reserve loses at most $\lambda^\ast W^\ast(F^U,G)$. This reserve exists, and no limit is needed: the guarantee against the seller $F^U$ is at least $\gamma=1-\lambda^\ast$, so by Proposition~\ref{prop:canon} his canonical reserve at the target $\lambda^\ast$ is admissible, and by (F3) some reserve loses at most $\lambda^\ast W^\ast(F^U,G)$ against $G$. (If $F^U$ is the point mass at the cost $0$, the reserve $0$ loses nothing.) The same reserve loses at least $\lambda^\ast W^\ast(F,G)$ against the worst pair $(F,G)$. Integrate~\eqref{eq:cond} over $G$ at this reserve, and use $q\,W^\ast(F^U,G)=\E[\max(c,v)\mathbf 1_{c\le U}]$:
\begin{gather*}\lambda^\ast\,\E\bigl[\max(c,v)\mathbf 1_{c\le U}\bigr]\ \ge\ \lambda^\ast W^\ast(F,G)-\E\bigl[(v-c)^+\mathbf 1_{c>U}\bigr],\\ \text{that is,}\qquad\E\bigl[(v-c)^+\mathbf 1_{c>U}\bigr]\ \ge\ \lambda^\ast\,\E\bigl[\max(c,v)\mathbf 1_{c>U}\bigr].\end{gather*}
This is the statement in words above: the gains from the removed sellers are at least the fraction $\lambda^\ast$ of the welfare from them.

\emph{The limit $U\uparrow T$.} Divide by $\Pr[c>U]$ and let $U\uparrow T$. The conditional law of $c$ tends to the point mass at $T$. With $g=\E_G[(v-T)^+]$ we get $g\ge\lambda^\ast(T+g)$, that is, $\gamma\,g\ge\lambda^\ast T$. Since $g\le H-T$, also $\gamma(H-T)\ge\lambda^\ast T$, and so $T\le\gamma H$.

\step{4}{The canonical reserve has mass to spare at $T$: $N_{\lambda^\ast}(T)<1$}

\emph{In words.} $N_{\lambda^\ast}(T)$ is the mass that the buyer values up to $T$ force below $T$. If it were all of the mass, the values up to $T$ alone would already make the seller as bad as possible, and a worst buyer could be found with no value above $T$. Step~3 forbids this.

\emph{In formulas.} Let $F$ be the seller of a worst pair with bounded buyer, and suppose $N_{\lambda^\ast}(T)=1$. This value is attained as $\psi_{N_{\lambda^\ast}}(u)$ at some $u\le T$. For a target $\tau<\lambda^\ast$ the bracket at $u$ is strictly larger, and $N_\tau\ge N_{\lambda^\ast}$ by Lemma~\ref{lem:lip}; so $N_\tau(T)>1$. Step~6 of the proof of Proposition~\ref{prop:canon} with $x=T$ gives buyers with values in $[0,T]$ that lose at least $\tau W^\ast$ under every reserve. By the statement at the end of Step~2, a limit of them is a worst buyer $G'$ for $F$, with $\operatorname{ess\,sup}G'\le T$. But Step~3 gives $T\le\gamma\operatorname{ess\,sup}G'<\operatorname{ess\,sup}G'$, a contradiction.

\step{5}{A worst buyer with one value above $T$}

\emph{In words.} For a target $\tau$ slightly below $\lambda^\ast$ the seller cannot be protected. By Step~4 the canonical reserve of that target still has mass left at $T$, so it protects every value up to $T$. Hence it must fail at a value above $T$, and it fails at \emph{one} such value. The defeating buyer of Proposition~\ref{prop:canon} can then be built around this one value, with all its other values at most $T$. Letting $\tau\uparrow\lambda^\ast$ gives the buyer of the lemma.

\emph{The canonical reserve fails at one value above $T$.} By Lemma~\ref{lem:lip} and Step~4, $N_\tau(T)<1$ for $\tau<\lambda^\ast$ close to $\lambda^\ast$. Let $\mu_\tau$ have the distribution function $N_\tau$ on $[0,T)$ and the remaining mass at $T$. It satisfies~\eqref{eq:stark} with $\lambda=\tau$ for every $v\le T$, as in Step~5 of the proof of Proposition~\ref{prop:canon}. The guarantee against $F$ is smaller than $1-\tau$, so $\mu_\tau$ fails at some value $v_\tau>T$. For a value $v>T$:
\begin{itemize}
\item her first-best welfare is $w^\ast(v)=v$;
\item the reserve $T$ loses nothing, because every seller accepts it;
\item every reserve below $T$ loses at most $E(v)-(v-T)=T-m$, because she may offer $T$.
\end{itemize}
So the failure reads
\[\int_{[0,T)}L(r,v_\tau)\,dN_\tau(r)>\tau\,v_\tau,\qquad\text{and it implies}\qquad v_\tau<T/\tau ,\]
because the left-hand side is at most $(T-m)\,N_\tau(T)<T$.

\emph{The buyer.} Build a buyer as in Step~6 of the proof of Proposition~\ref{prop:canon}, with $v_\tau$ in the place of the binding value: the value $v_\tau$ with mass $1$, and for each threshold $t_i\le T$ of $v_\tau$ a copy, with weight $w_i$, of the measure $Q_i$ of~\eqref{eq:witness} for the iterate $N_\tau^{(j)}$ at $t_i$.
\begin{itemize}
\item \emph{A reserve $r<v_\tau$.} The terms $w_i\mathbf 1_{r<t_i}$ cancel as in that proof, and the slack is at least $\sum_iw_iN^{(j)}_\tau(t_i)-\tau v_\tau-\delta'$. For large $j$ and fine groups the sum is close to the left-hand side of the display above, so the slack is positive for large $j$ and small $\delta'$.
\item \emph{A reserve $r\ge v_\tau$.} The value $v_\tau$ is shut out and loses $E(v_\tau)=v_\tau-m\ge T-m$. This is at least the left-hand side of the display, and the slack is positive again.
\end{itemize}
So this buyer loses more than $\tau W^\ast$ under every reserve. It has the single value $v_\tau\in(T,T/\tau)$ above $T$, and its other values are at most $T$.

\emph{The limit.} All these buyers live on $[0,2T/\lambda^\ast]$. By the statement at the end of Step~2, a limit as $\tau\uparrow\lambda^\ast$ is a worst buyer $G$ for $F$. It has at most one value above $T$. By Step~3 it has one, $H\ge T/\gamma>T$. This proves Lemma~\ref{lem:attain}.\qed

\section{The one-switch lemma: proof of Lemma~\ref{lem:oneswitch}}\label{app:oneswitch}

\paragraph{What the lemma says.} Take the worst pair of Lemma~\ref{lem:attain}, and suppose that its high buyer never wants to bid above the reserve. Then the seller is the seller of Theorem~\ref{thm:ub}: his distribution function is flat up to some cost $a$ and of equal-revenue type from $a$ to the largest cost. The proof then constructs a buyer with whom this seller forms one of the instances of Section~\ref{sec:ub}, and shows that this instance is again a worst pair. So $\gamma\ge\rho^\ast$. The proof does not identify the buyer of the pair we started from.

\paragraph{The plan.} The proof is a first-order argument, of the kind used in the calculus of variations. A worst pair is a maximum of the adversary's problem, so no small change of the seller can make the best reserve lose a larger fraction. Writing this out for a suitable family of changes gives a condition at every cost, and the condition can only be satisfied by a seller of the stated shape.
\begin{itemize}
\item Step~1: under the hypothesis everybody offers the reserve, and the canonical reserve solves an explicit equation.
\item Step~2: replace the buyer by one with a density against whom every reserve is equally bad. With a density we can differentiate.
\item Step~3: perturb the seller and derive the first-order condition.
\item Step~4: show that the condition allows only one switch, from flat to equal-revenue.
\end{itemize}

\paragraph{Setting.} We keep the pair and the normalization fixed after Lemma~\ref{lem:attain}: largest cost $T$, one buyer value $H>T$ with unit mass, $\lambda=1-\gamma$. We assume
\[\text{(P)}\qquad P(s):=(H-s)F(s)\ \text{ is nonincreasing on }[0,T].\]
Here $P(s)$ is the high buyer's profit from the price $s$. In this appendix the letters $A$, $D$, $J$, $K$, $Y$, $b$, $h$ and $q$ denote the functions and numbers that are defined below, not those of Section~\ref{sec:bridge}.

\step{1}{Under (P) everybody offers the reserve, and the canonical reserve is explicit}

\emph{What (P) says about the seller.} Evaluate (P) at $0$ and $T$: $HF(0)\ge(H-T)F(T)=H-T$, so $F(0)\ge(H-T)/H>0$ and $F$ has an atom at $0$. For $s<t\le T$, (P) gives $(H-t)F(t)\le(H-s)F(s)$, that is,
\[F(t)-F(s)\ \le\ F(s)\,\frac{t-s}{H-t} .\]
So $F$ is Lipschitz on $[0,T]$ and has a density $f\le F/(H-s)$ there: it cannot rise faster than the equal-revenue distribution of the value $H$.

\emph{Everybody offers the reserve.} For a value $v\le H$ and a price $s<v$ the profit is
\[(v-s)F(s)=P(s)\cdot\frac{v-s}{H-s} ,\]
a product of two nonincreasing nonnegative functions of $s$. So the profit is nonincreasing in the price, and under every reserve $r<v$ the lowest optimal price is $r$. In the notation of Lemma~\ref{lem:loss} this means $T_v(c)=c$: the value $v$ misses the cost $c$ exactly under the reserves below $c$.

\emph{The equation of the canonical reserve.} Let $N=N_\lambda$. By~\eqref{eq:SN} with $T_s(c)=c$, the loss of the value $s\le T$ from the reserves below her is $S_N(s)=\int_\ell^s(s-c)N(c)f(c)\,dc$, and the least mass that she needs below her is $\psi_N(s)=\gamma-\lambda m/E(s)+S_N(s)/E(s)$. Consider the equation ``every value needs exactly the mass that is there'':
\[E\,\tilde N=\gamma E-\lambda m+S_{\tilde N}\qquad\text{on }[\ell,T].\]
This is a linear Volterra equation and has a unique solution $\tilde N$. Differentiate it once, using $E'=F$ and $S_{\tilde N}'(s)=\int_\ell^s\tilde Nf$, and then once more:
\begin{equation}\label{eq:ode1}E\tilde N'=(\gamma-\tilde N)F+A,\quad A(s)=\int_\ell^s\tilde Nf,\qquad\text{and}\qquad(E^2\tilde N')'=\gamma Ef\ \ge0 .\end{equation}
(For the second equation: differentiating the first gives $E\tilde N''+2F\tilde N'=\gamma f$, and $(E^2\tilde N')'=E\,(E\tilde N''+2F\tilde N')$.)

\emph{The solution is the canonical reserve.} At $\ell$ we have $\tilde N=0$ and $A=0$, so $\tilde N'(\ell+)=\gamma F(\ell)/E(\ell)>0$. By~\eqref{eq:ode1} the function $E^2\tilde N'$ is nondecreasing, so it stays positive, and $\tilde N$ is increasing. For an increasing function the running maximum in the definition of $\A$ changes nothing: $\A\tilde N=\tilde N$. The fixed point is unique, so $N=\tilde N$ on $[0,T]$, and $N$ is strictly increasing on $[\ell,T]$.

\emph{The high value is tight.} Let $\mu$ be the measure with distribution function $N$ on $[0,T)$ and the remaining mass $1-N(T)>0$ at $T$. As explained after Lemma~\ref{lem:attain}, $\mu$ satisfies~\eqref{eq:stark} for all $v\le T$ and for $v=H$, with equality at the buyer's values. For the high value: under a reserve $c<T$ she offers $c$ and misses the costs above it; the reserve $T$ loses nothing; and $w^\ast(H)=H$. So, by~\eqref{eq:SN},
\begin{equation}\label{eq:hightight}\int_{(0,T]}(H-c)\,N(c)\,dF(c)=\lambda H .\end{equation}

\step{2}{A buyer with a density against whom every reserve is equally bad}

\emph{In words.} The buyer of the worst pair may have atoms, which is inconvenient for calculus. We replace her low values by a density, chosen as in Section~\ref{sec:ub}: as the reserve rises, the loss from the buyers who are shut out grows exactly as fast as the loss from the buyers who shade shrinks. Then every reserve in $[\ell,T]$ loses the same amount. Because the canonical reserve is tight at every value of the new buyer, this common amount is exactly the fraction $\lambda$ of the first-best welfare. So the new pair is again a worst pair.

\emph{The density.} Let $\omega$ solve
\[\omega''=\frac{\omega f}{E}\quad\text{on }[\ell,T],\qquad\omega(T)=H-T,\quad\omega'(T)=-1 .\]
Put $q=\omega f/E\ge0$. Integrating twice from $T$, the equation is the same as
\[\omega(s)=H-s+\int_s^T(v-s)\,q(v)\,dv .\]
Let $Q$ be the measure with density $q$ on $(\ell,T]$, $b=Q(\ell,T]$ its total mass, and $Y(s)=Q(s,T]$ the mass above $s$. Then $\omega'=-(1+Y)$, and $\omega(s)\le(1+Y(s))(H-s)$ because $v-s\le H-s$.

\emph{The meaning of $\omega$.} Consider the buyer with unit mass at $H$ and the low values $Q$. The formula for $\omega$ says that $\omega(c)=(H-c)+\int_{v>c}(v-c)\,dQ(v)$ is the total gain, of all buyer values together, from trading with the cost $c$.

\emph{Every reserve in $[\ell,T]$ loses the same.} Under a reserve $r\in[0,T]$ the low values up to $r$ are shut out, and all other values offer $r$ and miss the costs above $r$. So the total loss is
\[\underbrace{\int_{(\ell,r]}E\,dQ}_{\text{shut out}}+\underbrace{\int_{(r,T]}\omega(c)\,dF(c)}_{\text{costs above the reserve are missed}} .\]
Its derivative in $r$ is $E(r)q(r)-\omega(r)f(r)$, which is zero on $(\ell,T)$ by the choice of $q$. Below $\ell$ the derivative is $-\omega f\le0$, and reserves above $T$ lose at least as much as $T$. So the loss is constant on $[\ell,T]$, and it is smallest there.

\emph{The common loss is $\lambda W^\ast$.} The measure $\mu$ is supported in $[\ell,T]$. By the equation of Step~1, which is~\eqref{eq:stark} with equality, it loses exactly $\lambda w^\ast(v)$ in expectation at every low value $v\in(\ell,T]$, and by~\eqref{eq:hightight} at the value $H$. So its expected loss against the new buyer is $\lambda W^\ast$. A reserve drawn from $\mu$ always loses the same amount, so that amount is $\lambda W^\ast$. Hence every reserve in $[\ell,T]$ loses exactly $\lambda W^\ast$ and no reserve loses less: the new pair is also a worst pair, and the new buyer has the form of the buyer of Theorem~\ref{thm:ub}.

\step{3}{Perturbing the seller: the first-order condition}

\emph{In words.} Change the seller a little, within the class (P). The new seller admits the guarantee $\gamma$, like every seller. So his own canonical reserve loses at most the fraction $\lambda$ against the buyer of Step~2. On the other hand, the old seller with the buyer of Step~2 is a worst pair, so \emph{every} random reserve loses at least the fraction $\lambda$ against it, including the canonical reserve of the new seller. Subtracting the two statements, the effect of the change of the seller, with the reserve held fixed, is not positive. To first order in the size of the change this is an inequality that is linear in the change.

\emph{A parametrization of the sellers with (P).} Write
\[F(s)=\exp\Bigl(-\int_s^T\frac{\theta(t)}{H-t}\,dt\Bigr),\qquad\theta=\frac{(H-s)f}{F}\in[0,1] .\]
Indeed $(\ln F)'=f/F=\theta/(H-s)$ and $F(T)=1$. The derivative of $(H-s)F(s)$ is $F\,(\theta-1)$, so condition (P) is exactly $\theta\le1$; and $\theta=0$ where $F$ is flat, $\theta=1$ where $F$ is of equal-revenue type.

\emph{The perturbation.} For a measurable $\eta$ with values in $[0,1]$ and $0\le\varepsilon\le1$ let $F_\varepsilon$ be the seller with $\theta_\varepsilon=\theta+\varepsilon(\eta-\theta)$. It satisfies (P) and has largest cost at most $T$. Its derivative in the direction $\eta$ is
\[h:=\frac{d}{d\varepsilon}F_\varepsilon\Big|_{\varepsilon=0}=-F(s)\int_s^T\frac{\eta-\theta}{H-t}\,dt .\]
Let $N_\varepsilon$ be the canonical distribution function of $F_\varepsilon$ at the target $\lambda$, and $E_\varepsilon$ its gain function. Since $F_\varepsilon$ admits the guarantee $\gamma$, Proposition~\ref{prop:canon} gives $N_\varepsilon\le1$; let $\mu_\varepsilon$ be the measure with distribution function $N_\varepsilon$ on $[0,T)$ and the remaining mass at $T$.

\emph{The loss of a pair under $\mu_\varepsilon$.} Let $\tilde F$ be either $F_\varepsilon$ or $F$, with gain function $\tilde E$ and mean $\tilde m$. Against $\tilde F$ everybody offers the reserve, by Step~1. So under $\mu_\varepsilon$:
\begin{itemize}
\item a low value $v$ loses $\tilde E(v)$ under the reserves at or above $v$, which have the mass $1-N_\varepsilon(v)$, and $\int_{c<v}(v-c)N_\varepsilon(c)\,d\tilde F(c)$ under the reserves below $v$;
\item the high value loses $\int_{(0,T]}(H-c)N_\varepsilon(c)\,d\tilde F(c)$.
\end{itemize}
Add up over the buyer of Step~2. The two integrals over costs combine, because $(H-c)+\int_{v>c}(v-c)\,dQ(v)=\omega(c)$. The first-best welfare is $\tilde m+\tilde E(v)$ for a low value and $H$ for the high value, and $\tilde m=T-\tilde E(T)$ because all costs are at most $T$. So the expected loss minus the fraction $\lambda$ of the first-best welfare is
\[\Phi(\tilde F)=\int\Bigl[(1-N_\varepsilon(v))\,\tilde E(v)-\lambda\bigl(\tilde E(v)-\tilde E(T)\bigr)\Bigr]dQ(v)+\int_{(0,T]}\omega(c)\,N_\varepsilon(c)\,d\tilde F(c)-\lambda\,(Tb+H).\]
\emph{The two statements.} For the new seller, $\Phi(F_\varepsilon)\le0$: his canonical reserve protects every value. For the old seller, $\Phi(F)\ge0$: every reserve loses at least $\lambda W^\ast$ against a worst pair, so every random reserve does. Subtract. With $B=E_\varepsilon-E$ and $\varphi=F_\varepsilon-F$,
\[0\ \ge\ \Phi(F_\varepsilon)-\Phi(F)=\int\Bigl[(1-N_\varepsilon(v))B(v)-\lambda\bigl(B(v)-B(T)\bigr)\Bigr]dQ(v)+\int_{(0,T]}\omega(c)\,N_\varepsilon(c)\,d\varphi(c).\]
\emph{The limit $\varepsilon\to0$.} Divide by $\varepsilon$ and let $\varepsilon\to0$. Then $\varphi/\varepsilon\to h$, $B(v)/\varepsilon\to\int_0^vh$, and $N_\varepsilon\to N$ uniformly on $[0,T]$. We justify the three limits and then state the result.

\emph{The seller.} By the parametrization, $|\ln F_\varepsilon-\ln F|\le\varepsilon\int_s^T\frac{dt}{H-t}\le\varepsilon\ln\frac H{H-T}$, so $F_\varepsilon\to F$ uniformly on $[0,T]$ with an error of order $\varepsilon$, and $\varphi/\varepsilon\to h$ boundedly. On $(0,T]$ the function $\varphi$ has the density $f_\varepsilon-f$, where $f_\varepsilon=\theta_\varepsilon F_\varepsilon/(H-s)$, and $(f_\varepsilon-f)/\varepsilon=\bigl[(\eta-\theta)F_\varepsilon+\theta\,\varphi/\varepsilon\bigr]/(H-s)$ is bounded and converges to $h'$. So integrals against $d\varphi/\varepsilon$ over $(0,T]$ converge to integrals against $dh$, as soon as the integrands converge uniformly.

\emph{The canonical reserve.} Integrate the second equation of~\eqref{eq:ode1} from $\ell$, with $E^2N'=\gamma E(\ell)F(\ell)$ at $\ell$ and $\int_\ell^sEf=E(s)F(s)-E(\ell)F(\ell)-\int_\ell^sF^2$:
\[N'(s)=\gamma\,\frac{E(s)F(s)-\int_\ell^sF^2}{E(s)^2}\quad(\ell<s<T),\qquad N=0\ \text{on }[0,\ell].\]
The seller $F_\varepsilon$ satisfies (P) as well, so the same formula gives $N_\varepsilon'$ in terms of $F_\varepsilon$, $E_\varepsilon$ and his activation price $\ell_\varepsilon$, where $E_\varepsilon(\ell_\varepsilon)=\lambda m_\varepsilon/\gamma$. Now $E_\varepsilon\to E$ uniformly, $m_\varepsilon=T-E_\varepsilon(T)\to m$, and $\ell_\varepsilon\to\ell$, because $E$ is continuous and strictly increasing. Hence $N_\varepsilon'(s)\to N'(s)$ for every $s\ne\ell$, and $0\le N'_\varepsilon\le\gamma/E_\varepsilon(\ell_\varepsilon)$, which stays bounded. By dominated convergence $N_\varepsilon\to N$ pointwise. The functions are nondecreasing and the limit is continuous, so the convergence is uniform on $[0,T]$.

\emph{The result.} We get
\[0\ \ge\ \int\Bigl[(1-N(v))\int_0^vh-\lambda\Bigl(\int_0^vh-\int_0^Th\Bigr)\Bigr]dQ(v)+\int_{(0,T]}\omega(c)\,N(c)\,dh(c).\]
\emph{Writing it as one integral against $h$.} There are three terms.
\begin{itemize}
\item In the first, exchange the order of integration: $\int(1-N(v))\int_0^vh\,ds\,dQ(v)=\int_0^Th(s)\int_{(s,T]}(1-N)\,dQ\,ds$.
\item In the second, $-\lambda\bigl(\int_0^vh-\int_0^Th\bigr)=\lambda\int_v^Th$, and exchanging the order gives $\lambda\int_0^Th(s)\,Q(\ell,s]\,ds=\lambda\int_0^Th(s)\,(b-Y(s))\,ds$.
\item In the third, integrate by parts. The boundary terms vanish because $N(0)=0$ and $h(T)=0$. With $\omega'=-(1+Y)$ we get $-\int_0^Th\,(\omega N)'\,ds=\int_0^Th\,\bigl[(1+Y)N-\omega N'\bigr]ds$.
\end{itemize}
Altogether $\int_0^Th\,J\,ds\le0$ with
\begin{equation}\label{eq:J}J=(1+Y)N-\omega N'+D,\qquad D(s)=\lambda\bigl(b-Y(s)\bigr)+\int_{(s,T]}(1-N)\,dQ\ >0\quad(s<T),\end{equation}
where $N=N'=0$ and $Y=b$ below $\ell$. The function $J(s)$ measures how much the adversary gains if the seller's distribution function is raised a little at the cost $s$.

\emph{The condition on $\theta$.} Insert the formula for $h$ and exchange the order of integration once more. With $K(t)=\int_0^tFJ$,
\begin{gather*}\int_0^Th\,J\,ds=-\int_0^TK(t)\,\frac{\eta(t)-\theta(t)}{H-t}\,dt\ \le0,\qquad\text{that is,}\\ \int_0^TK(t)\,\frac{\eta(t)-\theta(t)}{H-t}\,dt\ \ge0\quad\text{for every }\eta .\end{gather*}
Now choose $\eta$. Take $\eta=0$ where $K>0$ and $\eta=\theta$ elsewhere: the integrand is $-K\theta/(H-t)\le0$ on $\{K>0\}$ and zero elsewhere, so $\theta$ must vanish on $\{K>0\}$. Take $\eta=1$ where $K<0$ and $\eta=\theta$ elsewhere: the integrand is $K(1-\theta)/(H-t)\le0$ on $\{K<0\}$, so $\theta$ must be $1$ there. Therefore
\[\theta=0\ \text{ almost everywhere on }\{K>0\},\qquad\theta=1\ \text{ almost everywhere on }\{K<0\}.\]
In words: at every cost the seller is at one of the two extremes that (P) allows. He is flat, or he is of equal-revenue type. This is the usual outcome when a linear expression is maximized over functions with values in an interval.

\step{4}{The sign of $K$ changes only once}

\emph{In words.} It remains to see where each extreme is used. We show that $K$ is positive up to some cost $a$ and negative from there on. The reason is a monotonicity: the function $E^2J$ is increasing, so $J=K'/F$ can change sign only once.

\emph{The start.} Below $\ell$ we have $J=D>0$, so $K$ is increasing there and $K(\ell)>0$.

\emph{$E^2J$ is increasing on $(\ell,T)$.} We need three derivatives: $D'=(N-\gamma)q$, from the definition of $D$ and $Y'=-q$; $EN''=\gamma f-2FN'$, from~\eqref{eq:ode1}; and $\omega''=q=\omega f/E$. With these, $J'=2(1+Y)N'-\omega N''-\gamma q$, and a direct computation, in which $EN'+FN=\gamma F+A$ by~\eqref{eq:ode1}, gives
\[(E^2J)'=E\,(2FJ+EJ')=2E\Bigl\{\gamma\bigl[(1+Y)F-\omega f\bigr]+(1+Y)A+FD\Bigr\}>0 .\]
The bracket is nonnegative because $\omega\le(1+Y)(H-s)$ and $f\le F/(H-s)$; $A\ge0$; and $FD>0$.

\emph{The shape of $K$.} So $E^2J$ is strictly increasing on $(\ell,T)$, and $J$ changes sign at most once there, from negative to positive. Since $K'=FJ$, the function $K$ is first decreasing and then increasing on $[\ell,T]$. Two cases are impossible.
\begin{itemize}
\item \emph{$K(T)>0$.} Then $\theta=0$ near $T$, so $F=1$ on an interval below $T$. This contradicts the definition of $T$ as the largest cost.
\item \emph{$K\ge0$ on all of $(\ell,T)$.} Then $K>0$ except at one point, $\theta=0$ almost everywhere, and the seller has cost $0$ only. This contradicts $m>0$.
\end{itemize}
Hence $K$ is positive on $[0,a)$ and negative on $(a,T)$ for some $a\in(\ell,T)$.

\emph{The seller.} So $\theta=0$ on $[0,a)$ and $\theta=1$ on $(a,T)$, and
\[F(s)=\exp\Bigl(-\int_{\max\{a,s\}}^T\frac{dt}{H-t}\Bigr)=\frac{H-T}{H-\max\{a,s\}} .\]
After scaling $T$ to $1$ this is the seller of Theorem~\ref{thm:ub} with parameters $(H/T,a/T)$. The buyer of Step~2 is the buyer of that theorem: for this seller $f=F/(H-s)$ on $(a,T)$, and the equation $\omega''=\omega f/E$ is equation~\eqref{eq:ode} for $\phi=\omega-(H-s)$. The value of the pair is $1-\lambda=\gamma$. So $\gamma=\rho(H/T,a/T)$.\qed

\section{No gap at the start: proof of Lemma~\ref{lem:startup}}\label{app:startup}

We keep the notation of Section~\ref{sec:bridge}, in particular the dictionary of Table~\ref{tab:dict}, and we assume that $[1,d)$ is a gap. The aim is a contradiction.

\paragraph{Why this case needs a separate proof.} Recall what a gap is. Under a reserve $r(z)$ with $z$ in the gap, the high buyer does not offer the reserve: she earns more by bidding the higher price $r(d)$, where the gap ends. Lemma~\ref{lem:bridge}(iii) treated a gap $(a,d)$ whose left end $a$ is a contact. Its proof compared two things inside the gap: what the high buyer adds by bidding higher, and what the low buyers can take away. The bound on the low buyers came from one reserve, $r(a)$, under which the high buyer offers the reserve.

A gap that begins at $z=1$ has no such reserve, because $1$ itself lies in the gap. So the low buyers have to be bounded in another way, and the bound that we get is weaker. To make up for this we use a second effect, which the earlier proof did not need: \emph{a gap costs mean}. In a gap the high buyer earns less at the reserve than at her bid, so the seller's prices are spread out more than those of its projection, and the seller has a larger mean. By Lemma~\ref{lem:bridge}(ii), a larger difference $\Delta$ of the means leaves less room for the high buyer's loss $J$.

\paragraph{The plan.} We derive one inequality that every gap at the start must satisfy.
\begin{itemize}
\item Steps~1 and~2 bound what the low buyers can take away under a reserve in the gap.
\item Step~3 writes the density $D$ of the random reserve explicitly on the gap, and bounds $\Delta$ from below.
\item Step~4 shows that the numbers that describe the gap lie in a bounded region.
\item Step~5 puts the three effects into one inequality,~\eqref{eq:necessary}:
\begin{align*}0\ \le\ \text{(slack)}\ +\int_{\text{gap}}\bigl[\ &\text{what the low buyers take}\ -\ \text{what the high buyer adds}\\ &-\ \text{the price of the lost mean}\ \bigr].\end{align*}
\end{itemize}
Appendix~\ref{app:cert} then proves that this inequality is false for every gap. That last part uses the computer.

\paragraph{The numbers that describe the gap.} Throughout the gap the high buyer's best profit is the same number, because she always makes the same bid $r(d)$. We call it $p$. All other quantities are measured against it.

\begin{center}\small
\begin{tabular}{lll}
\toprule
symbol & definition & meaning\\
\midrule
$p$ & $P(1)=P(d)=P_0(d)$ & the high buyer's profit under every reserve of the gap\\
$q$ & $P_0(1)<p$ & her profit if she offered the first reserve $r(1)$ instead\\
$\sigma$ & $p/q-1>0$ & how much better the higher bid is at the start, as a fraction\\
$L$ & $d-1>0$ & the length of the gap, in units of gains\\
$k$ & $G(1)/p$ & her loss at the first reserve, in units of her profit\\
$J_0$ & $S-d-p=pk-L$ & her loss under every reserve of the gap ($d+p$ out of $S$)\\
$g(1+s)$ & $p-P_0(1+s)$ & what the higher bid gains her at the distance $s$ into the gap\\
$h(s)$ & $p\,(e^{(L-s)/p}-1)$ & an auxiliary function; it appears in Step~1\\
\bottomrule
\end{tabular}
\end{center}
Here $s$ runs over $[0,L)$, and we write $z=1+s$ for the corresponding reserve. Three relations between these numbers are used all the time.
\begin{itemize}
\item \emph{$S=1+p\,(1+k)$.} By definition $G(1)=S-1-p$, and $G(1)=pk$.
\item \emph{$J_0=pk-L$.} Indeed $S-d-p=(1+p+pk)-(1+L)-p$.
\item \emph{$0<g<p$ and $g(1+s)\le p-q+s$.} The first holds because no point of the gap is a contact and $P_0>0$. The second holds because the profit from offering the reserve falls at most at the rate one, property~(a) of Section~\ref{sec:bridge}: $P_0(1+s)\ge P_0(1)-s=q-s$.
\end{itemize}

\step{1}{What one low buyer can take away}

\emph{In words.} Fix a reserve $r(z)$ in the gap, $z=1+s$, and a low value with gains $u>z$. In the projected pair she realizes $\bar k(z,u)=z+p\,K(z,u)$: the seller's surplus $z$ at the reserve, plus the fraction $K(z,u)=1-\bar Y(u)/\bar Y(z)$ of the high buyer's profit $p$. In the original pair she realizes some amount $k(z,u)$. The difference $\bar k-k$ is what she ``takes away'' in the comparison of the two pairs. We bound it in two ways, and each bound comes from one offer that she can make in the original pair.
\begin{itemize}
\item \emph{She can offer the reserve.} This is good for her if her value is close to the reserve, that is, if $K$ is small.
\item \emph{She can bid $r(d)$, as the high buyer does.} This is good for her if her value is far above the reserve, that is, if $K$ is close to one.
\end{itemize}
The claim is
\begin{equation}\label{eq:twodef}\bar k(z,u)-k(z,u)\ \le\ \min\bigl\{g(z)\,K(z,u),\ h(s)\,\bigl(1-K(z,u)\bigr)\bigr\}.\end{equation}

\emph{The first bound} is~\eqref{eq:lowdef}. To repeat the reason: offering the reserve is worth $P_0(z)=p-g(z)$ to the high buyer in the original pair, and $p$ in the projected pair. A low value earns the fraction $K$ of it, or more. So she is short by at most $g(z)K$.

\emph{The second bound, for a value above the gap ($u\ge d$).} Suppose she bids $r(d)$ in the original pair. Her value is $r(u)$, the bid is accepted with probability $F(r(d))=1/x(d)$, and $r(u)-r(d)=Y(d)-Y(u)$. So her profit from this bid is
\[\frac{Y(d)-Y(u)}{x(d)}=P_0(d)\Bigl(1-\frac{Y(u)}{Y(d)}\Bigr)=p\,\Bigl(1-\frac{Y(u)}{Y(d)}\Bigr)\ \ge\ p\,\Bigl(1-\frac{\bar Y(u)}{\bar Y(d)}\Bigr),\]
where the inequality is~\eqref{eq:Yratio}. Her best profit is at least this, and the seller's surplus at her actual bid is at least $z$, because she bids at least the reserve. By (F1),
\[k(z,u)\ \ge\ z+p\,\Bigl(1-\frac{\bar Y(u)}{\bar Y(d)}\Bigr),\qquad\text{while}\qquad\bar k(z,u)=z+p\,\Bigl(1-\frac{\bar Y(u)}{\bar Y(z)}\Bigr).\]
Subtract:
\[\bar k-k\ \le\ p\,\bar Y(u)\Bigl(\frac1{\bar Y(d)}-\frac1{\bar Y(z)}\Bigr)=p\,\frac{\bar Y(u)}{\bar Y(z)}\Bigl(\frac{\bar Y(z)}{\bar Y(d)}-1\Bigr).\]
The first factor is $1-K(z,u)$. For the second, recall that the projected margin solves $\bar Y'/\bar Y=-1/P$, and $P=p$ on the gap; so $\bar Y(z)/\bar Y(d)=e^{(d-z)/p}=e^{(L-s)/p}$. The right-hand side is therefore $h(s)\,(1-K)$. This is where the function $h$ comes from: it is $p$ times the relative growth of the projected margin between the reserve and the end of the gap.

\emph{The second bound, for a value inside the gap ($z<u<d$).} Here it follows from the first. On the gap $K(z,u)=1-e^{-(u-z)/p}\le1-e^{-(L-s)/p}$, and this is the same as $K\le(e^{(L-s)/p}-1)(1-K)$. Since $g\le p$,
\[g\,K\ \le\ p\,K\ \le\ p\,(e^{(L-s)/p}-1)(1-K)=h(s)\,(1-K).\]

\step{2}{How many low buyers there can be, and what they take in total}

\emph{In words.} The bound of Step~1 is for one low buyer. We now need to know how much low mass there is. The source is the same as in Lemma~\ref{lem:bridge}(iii): no reserve realizes more than $S$ in gains,~\eqref{eq:maxS}. We apply this to reserves \emph{just below} the first reserve $r(1)$. Under such a reserve the high buyer already makes her high bid, and all low values with gains at least one trade. If there were many low buyers, the realized gains would exceed $S$.

\emph{The exposure bound.} Take reserves $r\uparrow r(1)$.
\begin{itemize}
\item \emph{The high buyer.} Offering $r(1)$ would give her $q<p$, and by upper semicontinuity of the profit the prices just below $r(1)$ also give her less than $p$. So for $r$ close to $r(1)$ she bids $r(d)$, and she realizes $d+p$: the seller's surplus at her bid, plus her profit.
\item \emph{A low value with gains $u\ge1$.} She can offer $r(1)$. As in Step~1 this gives her the profit $P_0(1)\bigl(1-Y(u)/Y(1)\bigr)\ge q\,K(1,u)$. The seller's surplus at her bid is at least $E(r)$, which tends to $1$.
\end{itemize}
The total is at most $S$. Letting $r\uparrow r(1)$,
\[d+p+Q[1,t]+q\int K(1,u)\,dQ(u)\ \le\ S,\]
that is,
\begin{equation}\label{eq:exposure}\int\bigl(1+q\,K(1,u)\bigr)\,dQ(u)\ \le\ S-d-p=J_0 .\end{equation}
Read this as a budget. The low buyers together have the budget $J_0$, and a low buyer with gains $u$ uses up $1+qK(1,u)$ of it.

\emph{The total that the low buyers take.} Fix $z=1+s$ in the gap and write $g=g(z)$, $h=h(s)$. By Step~1 a low buyer takes at most $\min\{gK,h(1-K)\}$ with $K=K(z,u)$, and she uses up at least $1+qK$ of the budget, because $K(1,u)\ge K(z,u)$. So the question is how much one can take \emph{per unit of budget}:
\[\max_{0\le K\le1}\ \frac{\min\{g\,K,\ h\,(1-K)\}}{1+q\,K}=\frac{h\,g}{g+(1+q)\,h} .\]
To see this, note that $gK/(1+qK)$ increases with $K$ and $h(1-K)/(1+qK)$ decreases. So the maximum is where the two bounds cross, at $K=h/(g+h)$, and there the value is $\frac{gh}{g+h}\big/\bigl(1+\frac{qh}{g+h}\bigr)$. With~\eqref{eq:exposure}, all low buyers together take at most $J_0\,\frac{hg}{g+(1+q)h}$.

\emph{The comparison on the gap.} Recall that $B(z)$ is the realized gains of the original pair minus those of the projected pair. The high buyer contributes $(d+p)-(z+p)=d-z=L-s$ to it, and the low buyers contribute at least minus the amount just computed. Hence
\begin{equation}\label{eq:Bgap}-B(1+s)\ \le\ \underbrace{J_0\,\frac{h(s)\,g}{g+(1+q)\,h(s)}}_{\text{the low buyers take at most this}}-\underbrace{(L-s)}_{\text{the high buyer adds this}},\qquad g=g(1+s).\end{equation}

\step{3}{The density of the reserve on the gap, and the cost of the gap in mean}

\emph{The density.} On the gap $P=p$ is constant, so the projected seller is of equal-revenue type there: $\bar x'/\bar x=-1/p$ and $\bar x(1+s)=\bar x(1)\,e^{-s/p}$. Then $I(1+s)=\int_0^se^{\tau/p}\,d\tau/\bar x(1)=p\,(e^{s/p}-1)/\bar x(1)$ and $\bar x\,I=p\,(1-e^{-s/p})$. Inserting this into $D=\frac1z-\frac{\bar xI}{z^2}$,
\begin{equation}\label{eq:Dgap}D(1+s)=\frac{1+s-p\,(1-e^{-s/p})}{(1+s)^2}.\end{equation}
So on the gap the density depends on $p$ only.

\emph{The mean, in words.} $\Delta=H-\bar H$ is the high value of the original seller minus that of its projection; it equals the difference of the two means. Both high values are a first price plus a margin. In a gap the original margin decays faster than the projected one, because $P_0<P$; read backwards from $S$, the original margin is larger. That is the cost of the gap.

\emph{The mean, in formulas.} There are four ingredients.
\begin{itemize}
\item \emph{The original high value.} $H=r(1)+Y(1)$, and $r(1)\ge x(1)=Y(1)/q$ (Section~\ref{sec:bridge}). So $H\ge(1+1/q)\,Y(1)$.
\item \emph{The projected high value.} $\bar H=\bar r(1)+\bar Y(1)=\bar x(1)+\bar Y(1)=(1+1/p)\,\bar Y(1)$.
\item \emph{The two margins.} By~\eqref{eq:Yratio}, $Y(1)/\bar Y(1)=\exp\int_1^S(\frac1{P_0}-\frac1P)$. The integrand is nonnegative, and on the gap it is $\frac1{p-g}-\frac1p=\frac{g}{p\,(p-g)}$. With $e^y\ge1+y$,
\[\frac{Y(1)}{\bar Y(1)}\ \ge\ 1+\int_0^L\frac{g}{p\,(p-g)}\,ds .\]
\item \emph{The size of the projected margin.} Since $P\le p$ everywhere, $\bar Y$ decays at least at the rate $1/p$; and $\bar Y(S-p)\ge p$ because $\bar x\ge1$. So $\bar Y(1)\ge p\,e^{(S-p-1)/p}=p\,e^k$.
\end{itemize}
Subtract the second line from the first, and insert the third and then the fourth:
\begin{equation}\label{eq:Deltagap}\Delta\ \ge\ \bar Y(1)\Bigl[\frac1q-\frac1p+\Bigl(1+\frac1q\Bigr)\int_0^L\frac{g}{p\,(p-g)}\,ds\Bigr]\ \ge\ e^k\Bigl[\sigma+\Bigl(1+\frac1q\Bigr)\int_0^L\frac{g}{p-g}\,ds\Bigr].\end{equation}
The first term, $e^k\sigma$, is paid at the first reserve: there the higher bid is better by the factor $1+\sigma$. The integral is paid along the gap, at the rate $g/(p-g)$: the more the higher bid gains, the more mean it costs.

\step{4}{The numbers $(p,k,\sigma,L)$ lie in a bounded region}

\emph{In words.} Two facts limit the gap. First, the high buyer must lose enough: under the canonical reserve she loses the fraction $\lambda$ of her welfare, and no reserve makes her lose more than $J_0$. Second, the seller's mean is $A$, which is less than $4.05$, and by Step~3 a long or deep gap needs a large mean.

\emph{The high buyer loses enough.} Under a reserve $r(z)$ with $z\ge1$ she loses at most $G(d)=J_0$: exactly $J_0$ in the gap, and at most $G(z)\le G(d)$ beyond it. The measure $\mu$ lives on such reserves, and under $\mu$ she loses $\lambda H$ on average, where $\lambda=1/(A+1)$. So
\[J_0\ \ge\ \frac{H}{A+1} .\]
\emph{The mean is small.} By Step~3, $H\ge(1+1/q)\,Y(1)\ge(1+1/q)\,p\,e^k=(1+p+\sigma)\,e^k$.

Now insert $H=A+S=A+1+p\,(1+k)$ and $J_0=pk-L$. The first inequality becomes $p\,(Ak-1)\ge(1+A)(1+L)$, and the second becomes $(1+\sigma)e^k+p\,(e^k-1-k)\le1+A$. Both remain true when $A$ is replaced by the larger number $A_+:=4.05$; for the first this uses $pk\ge1+L$, which holds because $J_0=pk-L\ge H/(A+1)>1$. So
\begin{equation}\label{eq:box}(1+\sigma)e^k+p\,(e^k-1-k)\le1+A_+,\qquad p\,(A_+k-1)\ge(1+A_+)(1+L).\end{equation}
These two inequalities confine the four numbers: $0.24\le k\le1.63$, $p\ge0.8$, $0<\sigma\le4.05$ and $L\le pk\le\sqrt{2pA_+}$. Here is how. The second inequality needs $A_+k>1$, which gives $k>0.24$. The first gives $e^k\le1+A_+$, hence $k<1.63$, and $1+\sigma\le1+A_+$. The second then gives $p\ge(1+A_+)/(A_+k-1)\ge5.05/5.61>0.8$. Finally $e^k-1-k\ge k^2/2$ and the first inequality give $pk^2/2\le A_+$, so $pk\le\sqrt{2pA_+}$; and $L\le pk$ because $J_0>0$.

\step{5}{The necessary inequality}

\emph{In words.} Lemma~\ref{lem:bridge}(i) says that the original pair, being a worst pair, cannot realize more than the projected pair on average, up to the term $J-H/A$. Lemma~\ref{lem:bridge}(ii), or any sharper statement of the same kind, bounds $J-H/A$ by a multiple of $-\Delta$. Outside the gap at the start the comparison goes the right way by Lemma~\ref{lem:bridge}(iii). So everything that is left must be paid for inside the gap.

\emph{In formulas.} Let $(\mu',\varepsilon)$ be a pair of nonnegative numbers with
\[J+\mu'\Delta\ \le\ \frac HA+\varepsilon .\]
We call such a pair \emph{admissible}; $\mu'$ is a price for the lost mean and $\varepsilon$ is a slack. Then:
\begin{itemize}
\item by Lemma~\ref{lem:bridge}(i), $\int_1^tB\,D\le J-H/A\le\varepsilon-\mu'\Delta$;
\item by Lemma~\ref{lem:bridge}(iii), $\int_d^tB\,D\ge0$, because every gap beyond $d$ has a contact at its left end and $B\ge0$ at contacts;
\item hence $\int_1^dB\,D\le\varepsilon-\mu'\Delta$, that is, $0\le\varepsilon-\mu'\Delta+\int_0^L(-B(1+s))\,D(1+s)\,ds$.
\end{itemize}
Insert the bound~\eqref{eq:Bgap} for $-B$ (recall $D\ge0$) and the bound~\eqref{eq:Deltagap} for $\Delta$:
\begin{equation}\label{eq:necessary}0\ \le\ \varepsilon-\mu'e^k\sigma+\int_0^L\Bigl[D(1+s)\Bigl(J_0\,\frac{h\,g}{g+(1+q)h}-(L-s)\Bigr)-\mu'e^k\Bigl(1+\frac1q\Bigr)\frac{g}{p-g}\Bigr]ds .\end{equation}
The three terms in the bracket are the three effects of the plan: what the low buyers take, what the high buyer adds, and the price of the lost mean. A gap at the start can exist only if this holds for \emph{every} admissible pair.

\emph{Which pairs are admissible.} By Lemma~\ref{lem:bridge}(ii) the pair $(\mu_\ast,0)$ is admissible, and $\mu_\ast=\frac1A\bigl(1+\frac{pk}{1+p}\bigr)\ge\mu_{\rm b}:=\frac1{A_+}\bigl(1+\frac{pk}{1+p}\bigr)$. Lowering the price keeps a pair admissible, because $\Delta\ge0$. So $(\mu_{\rm b},0)$ is always admissible.

\emph{Conclusion.} Lemma~\ref{lem:startup} follows from the three propositions of Appendix~\ref{app:cert}:
\begin{itemize}
\item Proposition~\ref{prop:S54}: $S<54$. So the region of Step~4 is bounded in every direction.
\item Proposition~\ref{prop:dual}: for $20\le S\le54$ the pairs of Table~\ref{tab:bands} are admissible. They have a higher price $\mu'$ than $(\mu_{\rm b},0)$, which is needed for large $S$.
\item Proposition~\ref{prop:startup}: for every point of the region, and every function $g$ that is possible in a gap, the right-hand side of~\eqref{eq:necessary} is negative for one of these admissible pairs.
\end{itemize}
So~\eqref{eq:necessary} fails, and there is no gap at the start.

\section{The three certificates}\label{app:cert}

Let $A_0=501/124$, an upper bound for $A$. This appendix proves the three propositions that were used at the end of Appendix~\ref{app:startup}.

\paragraph{What the three propositions say.} Each of them is a statement about \emph{all} sellers of some kind, or about all gaps.
\begin{itemize}
\item \emph{Proposition~\ref{prop:S54}: the high buyer's first-best gain is $S<54$.} The high buyer has to lose a fixed fraction of her welfare. If $S$ is large this is a large amount. But a seller can make her lose only by keeping her profit low at many prices, and that takes a large mean cost. With a mean of at most $A_0$ there is not enough.
\item \emph{Proposition~\ref{prop:dual}: mean has a price.} For the projected seller, every unit of mean that it lacks lowers the high buyer's loss $J$ by at least $\mu_0$. Lemma~\ref{lem:bridge}(ii) is a statement of this kind with a smaller price; the proposition gives the higher prices of Table~\ref{tab:bands}.
\item \emph{Proposition~\ref{prop:startup}: the necessary inequality fails.} With these prices, what the low buyers can take in a gap at the start never covers what the high buyer adds and what the lost mean costs.
\end{itemize}

\paragraph{How a statement about all sellers becomes a finite computation.} One cannot try all sellers. Propositions~\ref{prop:S54} and~\ref{prop:dual} are proved by the same four moves, and it helps to see them once without the details. The quantity to be bounded is the high buyer's loss $J$, and the unknown is the function $x\ge1$, the seller's price per unit of gains (Table~\ref{tab:dict}).
\begin{enumerate}[label=\arabic*.]
\item \emph{Write $J$ with ratios.} The loss $J$ is at most a constant minus a sum, with positive coefficients, of ratios $x(t)/x(s)$ with $s<t$. So the seller makes $J$ large by making these ratios small: $x$ should fall steeply.
\item \emph{Add the budget.} A steep fall has to start high, and a high $x$ is expensive: $\int(x-1)$ is the seller's mean, which is at most $A_0$. We add the unused part of this budget, times a multiplier $\mu\ge0$, to the bound. This cannot make the bound smaller.
\item \emph{Replace the curve by a tangent.} Write $x=e^f$. The bound is now a constant minus positive multiples of exponentials $e^{f(t)-f(s)}$ and $e^{f(t)}$. Such an expression is \emph{concave} in $f$, and a concave function lies below each of its tangents. We take the tangent at a fixed reference curve $X$, which is a guess of the worst seller. The result is a number, plus an expression that is \emph{linear} in $f-\ln X$.
\item \emph{Maximize the linear part.} The function $f$ is nonincreasing. A linear expression is largest, over nonincreasing functions, at a step function, and for a step function it is explicit.
\end{enumerate}
What is left is a finite sum over the cells of a mesh. The \emph{certificate} is the list of choices made on the way: the mesh, the reference curve, the multiplier, and some auxiliary weights. A bad choice gives a weak bound, never a wrong one; so the certificate needs no justification, only the final sum has to be evaluated. This is what the checking programs do. Proposition~\ref{prop:startup} is of a different kind: there the unknowns are four numbers and one function, the function is removed by an averaging argument, and the four numbers are handled by cutting their region into small boxes.

\paragraph{Notation.} In Sections~\ref{sec:certS} and~\ref{sec:certD}, $[L,U]$ is an interval of values of $S$; in Section~\ref{sec:certG}, $L$ is again the length of the gap. The letters $B,C,D,M,R,W,X,Y$ are used for auxiliary sums whose meaning is fixed anew in each subsection; they are chosen to agree with the names in the checking programs.

\subsection{Elementary facts}

The first lemma collects five elementary facts. After each one we say where it is used.

\begin{lemma}\label{lem:elem}
\begin{enumerate}[label=(\alph*)]
\item $e^v\ge e^w\,(1+v-w)$ for all real $v,w$.
\item For $d\ge1$: $\ \dfrac{2(d-1)}{d+1}\ \le\ \ln d\ \le\ \dfrac{(d-1)(d+1)}{2d}\ \le\ d-1$.
\item For $y\ge0$: $\ e^y\ge T_{16}(y):=\sum_{j=0}^{16}y^j/j!$.
\item If $R$ is continuously differentiable on an interval of length $h$, $R'$ is absolutely continuous and $-c\le R''\le0$ a.e., then $R$ lies between its chord and its chord plus $c\,h^2/8$.
\item Let $f\colon[1,U]\to[0,c]$ be nonincreasing, $b$ integrable on $[1,U]$, $b_\ast$ real and $\Gamma(s)=b_\ast+\int_1^sb$. Then
\[b_\ast f(1)+\int_1^Ub\,f\ \le\ c\,\max\Bigl\{0,\ \sup_{1\le s\le U}\Gamma(s)\Bigr\}.\]
\end{enumerate}
\end{lemma}
\emph{What they are for.} (a) is the tangent of move~3. (b) and (c) replace logarithms and exponentials by rational expressions that a program can evaluate exactly, with the error on the safe side. (d) controls a concave function between two mesh points. (e) is move~4: the largest value of a linear expression over nonincreasing functions.
\begin{proof}
(a) The tangent to the exponential at $w$ lies below it.

(b) All three functions of $d$, and $\ln d$, vanish at $d=1$. Their derivatives are $\frac4{(d+1)^2}$, $\frac1d$, $\frac{1+d^{-2}}2$ and $1$, and for $d\ge1$ these are in increasing order: $4d\le(d+1)^2$, $2d\le d^2+1$ and $d^{-2}\le1$.

(c) The terms that are left out are nonnegative.

(d) $R$ is concave, so it lies above its chord. For the other side let $s_0$ be the left end of the interval and compare $R$ with the chord plus the parabola $\frac c2(s-s_0)(s_0+h-s)$. The difference has the second derivative $R''+c\ge0$, so it is convex; it vanishes at both ends, so it is nonpositive in between. The parabola is at most $c\,h^2/8$.

(e) A nonincreasing function is a stack of steps. Precisely, $f(s)=\int_0^c\mathbf 1[f(s)>y]\,dy$, and for each height $y$ the set $\{s:f(s)>y\}$ is empty or an interval that starts at $1$ and ends at some point $\tau_y$; it is nonempty exactly when $f(1)>y$. For the step of height one that ends at $\tau$ the left-hand side is $b_\ast+\int_1^\tau b=\Gamma(\tau)$. Adding up the steps,
\[b_\ast f(1)+\int_1^Ub\,f=\int_0^c\mathbf 1[f(1)>y]\,\Gamma(\tau_y)\,dy\ \le\ c\,\max\{0,\sup\Gamma\}.\qedhere\]
\end{proof}

\paragraph{A seller with a small mean cannot keep the high buyer's profit low.} This is the fact behind all three propositions, and the next lemma makes it precise. Fix a reserve with gains $z$, and suppose that under this reserve the high buyer's best profit is only $b$. Then at \emph{every} price above the reserve her profit $Y/x$ is at most $b$. This says $x\ge Y/b$: at every price, the price per unit of gains is large compared with her remaining margin. Since $x=-Y'$, the margin then shrinks at least at the relative rate $1/b$ as the price rises. Read from the top down: the margin grows at least exponentially as the price falls. A margin that is exponentially large at the reserve means that the high value $H$ is far above the reserve, and $H=S+A$. So a small profit $b$ forces a large mean $A$. This is why the worst seller is of equal-revenue type, and it is why the mean is the resource that limits the adversary.

\begin{lemma}[Profit floors]\label{lem:floor}
Let $1\le z<S$, let $x\ge1$ be nonincreasing on $[z,S]$, and put $Y(u)=\int_u^Sx$ and $b=\sup_{z\le u<S}Y(u)/x(u)$. Suppose that $z\,x(z)+Y(z)\le S+A_0$.
\begin{enumerate}[label=(\roman*)]
\item $0<b\le S-z$ and $(z+b)\,e^{(S-z)/b-1}\le S+A_0$.
\item If $p>0$, $z+p\le L\le S$ and $(z+p)\,T_{16}\bigl(\frac{L-z-p}{p}\bigr)\ge L+A_0$, then $b\ge p$.
\end{enumerate}
\end{lemma}
\emph{How to read it.} The number $b$ is the high buyer's best profit under the reserve with gains $z$, and the hypothesis $z\,x(z)+Y(z)\le S+A_0$ says that the high value is at most $S+A_0$: the price of the reserve is at least $z\,x(z)$, and $Y(z)$ is the margin above it. Part~(i) is the inequality between the profit and the budget. Part~(ii) turns it into a test: if the number $p$ passes the test for some $L$, then for every $S\ge L$ and every seller within the budget the profit is at least $p$. We call such a number a \emph{profit floor}.
\begin{proof}
(i) \emph{The profit is at most the gains that are left.} Since $x$ is nonincreasing, $Y(u)=\int_u^Sx\le(S-u)\,x(u)$. So $Y(u)/x(u)\le S-u\le S-z$, and $b\le S-z$. Clearly $b>0$.

\emph{The margin grows exponentially towards the reserve.} By the definition of $b$, $x(u)\ge Y(u)/b$ on $[z,S)$. The function $Y$ is Lipschitz with $Y'=-x\le-Y/b$ almost everywhere. So $Y(u)\,e^{u/b}$ is nonincreasing, that is, $Y(z)\ge Y(u)\,e^{(u-z)/b}$ for $u\ge z$. Take $u=S-b$. There $Y(S-b)\ge b$, because $x\ge1$. Hence
\[Y(z)\ \ge\ b\,e^{(S-b-z)/b}=b\,e^{(S-z)/b-1}.\]
\emph{The budget.} Also $x(z)\ge Y(z)/b$. So
\[S+A_0\ \ge\ z\,x(z)+Y(z)\ \ge\ \Bigl(\frac zb+1\Bigr)Y(z)\ \ge\ (z+b)\,e^{(S-z)/b-1}.\]

(ii) Put $\psi_S(b)=(z+b)\,e^{(S-z)/b-1}$; part~(i) says $\psi_S(b)\le S+A_0$. We show that a profit below $p$ would violate this.

\emph{$\psi_S$ is decreasing in $b$.} For $0<b\le S-z$ its logarithmic derivative is $\frac1{z+b}-\frac{S-z}{b^2}$, and $\frac{S-z}{b^2}\ge\frac1b>\frac1{z+b}$. So a smaller profit needs a larger budget.

\emph{The test at $L$ implies the test at every $S\ge L$.} For fixed $p$ and $S\ge z+p$, the derivative of $\psi_S(p)-S$ with respect to $S$ is $\frac{z+p}{p}e^{(S-z)/p-1}-1>0$. By Lemma~\ref{lem:elem}(c) the hypothesis gives $\psi_L(p)=(z+p)\,e^{(L-z-p)/p}\ge L+A_0$. Hence $\psi_S(p)\ge S+A_0$.

\emph{Conclusion.} If $b<p$, then $\psi_S(b)>\psi_S(p)\ge S+A_0$, against~(i).
\end{proof}

\subsection{Large \texorpdfstring{$S$}{S}: Proposition~\ref{prop:S54}}\label{sec:certS}

\begin{proposition}[Large $S$]\label{prop:S54}
For the worst pair, $1+S/A\le J_x(S):=\int_1^S(S-z-P(z))\,D_x(z)\,dz$, where $D_x(z)=\frac1z-\frac{x(z)}{z^2}\int_1^z\frac{ds}{x(s)}$ is formed with the original seller. And for every nonincreasing $x\ge1$ on $[0,S]$ with $\int_0^Sx\le S+A_0$ and $S\ge54$, $J_x(S)<1+S/A_0$. Consequently $S<54$.
\end{proposition}

\paragraph{What the proposition says.} It has two statements that pull against each other.
\begin{itemize}
\item \emph{The high buyer must lose a lot.} In the worst pair the high value is tight: under the best random reserve she loses exactly the fraction $\lambda$ of her welfare $H$. The first statement turns this into a lower bound for an integral: $J_x(S)$ is at least $H/A=1+S/A$. This grows in proportion to $S$.
\item \emph{She cannot lose that much.} The integrand $S-z-P(z)$ is her loss when she earns her best profit at the reserve with gains $z$. By the lemma on profit floors, a seller with mean at most $A_0$ cannot keep $P$ small, so this loss is small compared with $S$: Step~1 shows that it is at most $\sqrt{2A_0S}$. A loss of order $\sqrt S$ cannot keep up with a requirement of order $S$.
\end{itemize}
The crude estimate settles $S\ge1200$ (Step~2). Between $54$ and $1200$ the same idea is carried out with care, by the four moves described at the beginning of this appendix (Steps~3 to~7). Since $A\le A_0$ we have $1+S/A\ge1+S/A_0$, so the two statements contradict each other when $S\ge54$; this is the last sentence of the proposition.

\begin{proof}[Proof of the first statement]
\emph{In words.} The canonical reserve is the \emph{smallest} distribution function that protects the low values. We write down another random reserve that also protects them. It must then put at least as much mass on low reserves as the canonical one does, and low reserves are the ones that hurt the high buyer. So she loses at least as much under the new reserve as under the canonical one, where she loses $\lambda H$.

\emph{The other random reserve.} Let $M$ be the measure on reserves that has the density $\gamma D_x$ on $[1,S]$ in gain coordinates, and write $M(u)$ for its mass below the reserve with gains $u$.

\emph{It protects the low values.} Consider a value with gains $u\ge1$. Suppose first that under each reserve $r(z)$ below her value she offers the reserve. By (F1) she then realizes the seller's surplus $z$ plus her profit, and the computation that gave~\eqref{eq:idD} shows that these gains integrate to $u-1$ against the density $D_x$. Her actual gains are at least as large, because offering the reserve is one of her options. So under $M$ she realizes at least $\gamma(u-1)$ from the reserves below her value. Her loss from these reserves is therefore at most $u\,M(u)-\gamma(u-1)$, and with the notation of Section~\ref{sec:canon}
\[\rho-\frac{\lambda A}{u}+\frac{S_M(u)}{u}\ \le\ \gamma-\frac{\lambda A}u+M(u)-\gamma+\frac\gamma u=M(u),\]
because $\rho=\gamma$ and $\lambda A=\gamma$. The left-hand side is the least mass that the reserves below $u$ must carry, given the mass further to the left. So $\mathcal AM\le M$: the measure $M$ carries enough mass everywhere.

\emph{It dominates the canonical reserve.} The map $\mathcal A$ is monotone and a contraction (Proposition~\ref{prop:canon}). Starting from $M$ its iterates decrease, and they converge to the fixed point. Hence $N_\lambda\le M$.

\emph{The high buyer.} Her loss is nonincreasing in the reserve by (F2), and a nonincreasing function integrates to at least as much against the measure with the larger distribution function. So her loss under $M$ is at least her loss under the canonical reserve, which is $\lambda H$. Under the reserve $r(z)$ she realizes at least $z+P(z)$, so she loses at most $S-z-P(z)$; under $M$ this is at most $\gamma J_x(S)$. Together $\lambda H\le\gamma J_x(S)$, and $\lambda H/\gamma=H/A=1+S/A$.
\end{proof}

The rest of this subsection proves the second statement. From now on $x\ge1$ is \emph{any} nonincreasing function on $[0,S]$ with $\int_0^Sx\le S+A_0$, and
\[Y(u)=\int_u^Sx,\qquad P(z)=\sup_{z\le u<S}\frac{Y(u)}{x(u)},\qquad G(z)=S-z-P(z),\qquad J(S)=\int_1^SG\,D_x .\]
For the original seller this is the notation of Table~\ref{tab:dict} on $[1,S]$, and we put $x=x(1)$ on $[0,1)$; only the values of $x$ on $[1,S]$ enter $Y$, $P$, $G$ and $D_x$. The condition $\int_0^Sx\le S+A_0$ is the budget. For the original seller it holds, possibly with strict inequality: $\int_1^Sx=r(S)-r(1)=H-\ell$, and $x(1)=1/F(\ell)\le\ell$ because $1=E(\ell)\le\ell F(\ell)$; so $\int_0^Sx\le H=S+A\le S+A_0$. In words, $x$ exceeds $1$ by a total of at most $A_0$.

\step{1}{Three simple bounds}

\emph{(a) The loss $G$ is nonnegative, and it falls as the reserve rises.}

\emph{In words.} Lowering the reserve gives the buyer more prices to choose from. But each new price is worth little: a price that lies below the old reserve by $z'-z$ in gains raises her profit by at most $z'-z$.

\emph{In formulas.} First, $P(z)\le S-z$ by Lemma~\ref{lem:floor}(i), so $G\ge0$. Now let $z\le z'$ and compare the best profits under the two reserves.
\begin{itemize}
\item An offer at $u\ge z'$ is allowed under both reserves; it earns at most $P(z')$.
\item An offer at $u\in[z,z')$ earns $Y(u)/x(u)$. Split the margin at $z'$: $Y(u)=\int_u^{z'}x+Y(z')$. Since $x$ is nonincreasing, $\int_u^{z'}x\le(z'-u)\,x(u)$ and $x(z')\le x(u)$. So
\[\frac{Y(u)}{x(u)}=\frac1{x(u)}\int_u^{z'}x+\frac{x(z')}{x(u)}\cdot\frac{Y(z')}{x(z')}\ \le\ (z'-z)+P(z').\]
\end{itemize}
Hence $P(z)\le(z'-z)+P(z')$, which is the same as $G(z)\ge G(z')$.

\emph{(b) The loss is at most $\sqrt{2A_0S}$.}

\emph{In words.} A large loss $G(z)$ means that her best profit $p=P(z)$ is far below the gains $S-z$ that are left. By the lemma on profit floors this is expensive for the seller, and the budget is $A_0$.

\emph{In formulas.} Fix $z$, let $p=P(z)$ and $d=G(z)=S-z-p$. Lemma~\ref{lem:floor}(i) applies with $b=p$; its hypothesis holds because $z\,x(z)\le\int_0^zx$. In its conclusion the exponent is $(S-z)/p-1=d/p$, and $S=z+p+d$:
\[(z+p)\,e^{d/p}\ \le\ z+p+d+A_0 .\]
Use $e^y\ge1+y+y^2/2$ on the left and multiply out. The terms $z+p$ and $d$ cancel against the right-hand side, and what remains is
\[\frac{z\,d}{p}+\frac{(z+p)\,d^2}{2p^2}\ \le\ A_0 .\]
Both terms are nonnegative, and $(z+p)/p\ge1$. So $\frac{d^2}{2p}\le A_0$, that is, $d\le\sqrt{2A_0p}\le\sqrt{2A_0S}$.

\emph{(c) The density $D_x$ is small: $z^{-2}\le D_x(z)\le\min\{z^{-1},(1+A_0)z^{-2}\}$, and $\int_1^SD_x<3$.}

\emph{In words.} $D_x$ is the density of the random reserve. It is concentrated on small $z$: beyond $z\approx1+A_0$ it falls like $z^{-2}$, and its total weight is bounded.

\emph{In formulas.} Write $D_x(z)=\frac1z-\frac1{z^2}\int_1^z\frac{x(z)}{x(s)}\,ds$. For $s\le z$ the ratio $x(z)/x(s)$ lies in $[0,1]$, so the integral lies in $[0,z-1]$. This gives $D_x\le\frac1z$ and $D_x\ge\frac1z-\frac{z-1}{z^2}=\frac1{z^2}$. For the third bound we need a lower bound for the integral. Since $x\ge1$ we have $x(z)/x(s)\ge1/x(s)$ and $1-\frac1{x}\le x-1$; and $\int_0^z(x-1)\le A_0$ by the budget. So
\[\int_1^z\frac{x(z)}{x(s)}\,ds\ \ge\ \int_1^z\frac{ds}{x(s)}\ \ge\ z-1-A_0,\qquad\text{and}\qquad D_x(z)\le\frac1z-\frac{z-1-A_0}{z^2}=\frac{1+A_0}{z^2}.\]
Finally use the bound $\frac1z$ up to $1+A_0$ and the bound $\frac{1+A_0}{z^2}$ beyond:
\[\int_1^SD_x\ \le\ \int_1^{1+A_0}\frac{dz}z+\int_{1+A_0}^\infty\frac{1+A_0}{z^2}\,dz=\ln(1+A_0)+1<3,\]
because $1+A_0<e^2$.

\step{2}{The case $S\ge1200$}

By (b) and (c), $J(S)=\int_1^SG\,D_x<3\sqrt{2A_0S}$. This is at most $S/A_0$ as soon as $18A_0S\le S^2/A_0^2$, that is, $S\ge18A_0^3$. Since $18\cdot501^3\le1200\cdot124^3$, this covers every $S\ge1200$, and there $J(S)<S/A_0<1+S/A_0$.

\step{3}{One computation for a whole interval of $S$}

\emph{In words.} We cannot do a computation for every $S$ in $[54,1200]$. So we show that the loss integral for $S$ is at most the loss integral for a larger number $U$, for a seller that is extended in the cheapest possible way. Then one computation at $U$ settles all $S$ in an interval $[L,U]$, provided that it beats the smaller target $1+L/A_0$.

\emph{In formulas.} Let $54\le L\le S\le U$. Extend $x$ by the value $1$ on $(S,U]$. The extension is nonincreasing, and $\int_0^Ux\le U+A_0$: the budget is respected. Write $P_U$, $G_U$, $J(U)$ for the quantities of the extended function on $[0,U]$.
\begin{itemize}
\item \emph{The density.} $D_x(z)$ depends on $x$ up to $z$ only, so it is unchanged on $[1,S)$.
\item \emph{The profit rises by at most $U-S$.} An offer at $u\le S$ now earns $\frac{Y(u)+U-S}{x(u)}\le\frac{Y(u)}{x(u)}+U-S$, because $x\ge1$. An offer at $u>S$ earns $U-u<U-S$. So $P_U\le P+U-S$ on $[1,S)$.
\item \emph{The loss does not fall.} $G_U=U-z-P_U\ge S-z-P=G$ on $[1,S)$. On $(S,U]$ the integrand $G_UD_x$ is nonnegative.
\end{itemize}
Hence $J(S)\le J(U)$. Since $1+L/A_0\le1+S/A_0$, it suffices to prove
\begin{equation}\label{eq:SgoalU}J(U)<1+\frac L{A_0}\qquad\text{for every nonincreasing $x\ge1$ on $[0,U]$ with }\int_0^Ux\le U+A_0 ,\end{equation}
for each of finitely many intervals $[L,U]$ that cover $[54,1200]$. From now on $S=U$, and $P,G,J$ refer to $[0,U]$.

\step{4}{The loss integral is a constant minus ratios $x(t)/x(s)$}

\emph{In words.} This is move~1. The function $x$ enters $J(U)$ in two places, and in both places through ratios $x(t)/x(s)$ of a later to an earlier point.
\begin{itemize}
\item \emph{The density.} $D_x(z)=\frac1{z^2}+\frac1{z^2}\int_1^z\bigl(1-\frac{x(z)}{x(s)}\bigr)ds$. The density at $z$ is large if $x$ has fallen a lot before $z$.
\item \emph{The profit.} $P(s)\ge\frac{Y(s)}{x(s)}=\int_s^U\frac{x(t)}{x(s)}\,dt$. The profit at $s$ is small if $x$ falls a lot after $s$.
\end{itemize}
So $J$ is large when the ratios are small. We make this quantitative. Two sets of numbers are chosen freely on a mesh; they belong to the certificate.

\emph{The mesh and the two sets of numbers.} Fix $1=t_0<t_1<\dots<t_n=U$ with $h_i=t_{i+1}-t_i$, and for each cell $[t_i,t_{i+1})$:
\begin{itemize}
\item a \emph{floor} $p_i\in[0,U-t_i]$ that is either $0$ or satisfies $(t_i+p_i)\,T_{16}\bigl(\frac{U-t_i-p_i}{p_i}\bigr)\ge U+A_0$. By Lemma~\ref{lem:floor}(ii) with $L=S=U$, the best profit satisfies $P(t_i)\ge p_i$. So the loss at $t_i$ is at most $U-t_i-p_i$. Put $C_i=(U-t_i-p_i)/t_i^2$ and let $C(t)=C_i$ on cell $i$. Since $G$ is nonincreasing by Step~1(a), and $z^{-2}$ is decreasing,
\[\frac{G(z)}{z^2}\ \le\ \frac{G(t_i)}{t_i^2}\ \le\ C_i\qquad\text{on cell }i .\]
\item a \emph{weight} $w_i\ge0$, constant on the cell, such that $\int_1^{t_j}w\le1-1/t_j$ for every $j$. The right-hand side is $\int_1^{t_j}z^{-2}dz$: up to every mesh point, $w$ has no more mass than $z^{-2}$. The same then holds at every point: $\Omega(\tau):=1-\frac1\tau-\int_1^\tau w\ge0$ for all $\tau\in[1,U]$, because on each cell $\int_1^\tau w$ is linear in $\tau$ and $1-1/\tau$ is concave.
\end{itemize}

\emph{Splitting $J(U)$.} With $f=\ln x$ the formula for the density reads $D_x(z)=\frac1{z^2}+\frac1{z^2}\int_1^z\bigl(1-e^{f(z)-f(s)}\bigr)ds$. So
\[J(U)=\underbrace{\int_1^U\frac{G}{z^2}\,dz}_{\text{first part}}+\underbrace{\int_1^U\frac{G(z)}{z^2}\int_1^z\bigl(1-e^{f(z)-f(s)}\bigr)\,ds\,dz}_{\text{second part}} .\]

\emph{The first part.} Here $G=U-z-P$, and $\int_1^U\frac{U-z}{z^2}dz=U-1-\ln U$. For the profit we want a lower bound for $\int_1^UP\,z^{-2}$. We first move the weight from $z^{-2}$ to $w$. The function $P$ is nonnegative and nonincreasing, so, as in Lemma~\ref{lem:elem}(e), it is a stack of steps: $P(z)=\int_0^\infty\mathbf 1[z<\tau_y]\,dy$. For one step, $\int_1^{\tau}(z^{-2}-w)\,dz=\Omega(\tau)\ge0$. Adding up, $\int_1^UP\,(z^{-2}-w)\,dz=\int_0^\infty\Omega(\tau_y)\,dy\ge0$. Then we insert $P(s)\ge\int_s^Ue^{f(t)-f(s)}dt$:
\[\int_1^U\frac G{z^2}\,dz\ \le\ U-1-\ln U-\int_1^Uw(s)P(s)\,ds\ \le\ U-1-\ln U-\iint_{1<s<t<U}w(s)\,e^{f(t)-f(s)}\,ds\,dt .\]
\emph{The second part.} The inner integral is nonnegative and $G(z)/z^2\le C(z)$. So the second part is at most
\[\int_1^UC(t)\int_1^t\bigl(1-e^{f(t)-f(s)}\bigr)\,ds\,dt=\int_1^UC(t)\,(t-1)\,dt-\iint_{1<s<t<U}C(t)\,e^{f(t)-f(s)}\,ds\,dt ,\]
and on cell $i$, $\int C_i\,(t-1)\,dt=C_ih_i\bigl(t_i-1+\frac{h_i}2\bigr)$.

\emph{Together.}
\begin{equation}\label{eq:S3}J(U)\ \le\ U-1-\ln U+\sum_iC_ih_i\Bigl(t_i-1+\frac{h_i}2\Bigr)-\iint_{1<s<t<U}\bigl(w(s)+C(t)\bigr)\,e^{f(t)-f(s)}\,ds\,dt .\end{equation}
This is the form announced in move~1: a constant, minus the ratios $x(t)/x(s)=e^{f(t)-f(s)}$ with the positive coefficients $w(s)+C(t)$.

\step{5}{The budget, and the tangent at a reference curve}

\emph{In words.} By~\eqref{eq:S3} the adversary would like to make every ratio $x(t)/x(s)$ small. Nothing in~\eqref{eq:S3} stops this. What stops it is the budget (move~2). After the budget is added, the bound is concave in $f$, and we replace it by its tangent at a reference curve $X$ (move~3).

\emph{The budget.} Since $x$ is nonincreasing, $x(1)\le\int_0^1x$, so $x(1)+\int_1^Ux\le\int_0^Ux\le U+A_0$. For any $\mu\ge0$ the number
\[\mu\Bigl(U+A_0-e^{f(1)}-\int_1^Ue^{f}\Bigr)\]
is therefore nonnegative, and we add it to the right-hand side of~\eqref{eq:S3}. Now every exponential has a coefficient that is negative or zero.

\emph{The tangent.} Choose reference values $X_0\ge X_1\ge\dots\ge X_{n-1}\ge X_n=1$, let $X(t)=X_i$ on cell $i$, and put $\varphi=f-\ln X$ on $[1,U]$, with $\varphi(1)=f(1)-\ln X_0$. The function $\varphi$ measures how far the seller is from the reference, on the logarithmic scale. By Lemma~\ref{lem:elem}(a),
\[e^{f(t)-f(s)}\ge\frac{X(t)}{X(s)}\bigl(1+\varphi(t)-\varphi(s)\bigr),\qquad e^{f(t)}\ge X(t)\bigl(1+\varphi(t)\bigr),\qquad e^{f(1)}\ge X_0\bigl(1+\varphi(1)\bigr).\]
Insert these three inequalities. The result has a part without $\varphi$ and a part that is linear in $\varphi$:
\[J(U)\ \le\ K_0+\Lambda .\]
\emph{The part without $\varphi$} is what the bound would be if the seller were the reference itself:
\begin{align*}K_0&=U-1-\ln U+\sum_iC_ih_i\Bigl(t_i-1+\frac{h_i}2\Bigr)+\mu(U+A_0)-V,\\ V&=\mu\Bigl(X_0+\sum_ih_iX_i\Bigr)+\sum_{i<j}h_ih_j(w_i+C_j)\frac{X_j}{X_i}+\frac12\sum_ih_i^2(w_i+C_i).\end{align*}
(In $V$, the first term is the budget used by the reference. The double sum is the integral of $(w(s)+C(t))X(t)/X(s)$ over pairs $s<t$ in different cells, and the last sum is the same integral over pairs in one cell, where the ratio is $1$ and the area is $h_i^2/2$.)

\emph{The linear part} is $\Lambda=b_\ast\varphi(1)+\int_1^Ub\,\varphi$ with $b_\ast=-\mu X_0$ and, for $t=t_i+u$ in cell $i$,
\[b(t)=\sum_{j>i}h_j(w_i+C_j)\frac{X_j}{X_i}-\sum_{j<i}h_j(w_j+C_i)\frac{X_i}{X_j}-\mu X_i+(w_i+C_i)(h_i-2u).\]
To see this, collect the coefficient of $\varphi$ at the point $t$. The point occurs in the double integral once as the earlier point of a pair, with a plus sign: this gives the first sum, and $(w_i+C_i)(h_i-u)$ for the later points in the same cell. It occurs once as the later point, with a minus sign: this gives the second sum, and $-(w_i+C_i)u$ for the earlier points in the same cell. The budget gives $-\mu X_i$.

\step{6}{The largest value of the linear part}

\emph{In words.} This is move~4. The linear part $\Lambda$ depends on the unknown seller. We bound it by its largest possible value. It splits into a part with $f$, which is unknown but nonincreasing and bounded, and a part with $\ln X$, which is known.

\emph{The running sum $\Gamma$.} Let $\Gamma(s)=b_\ast+\int_1^sb$; by Lemma~\ref{lem:elem}(e) this is the value of the linear expression on the step that ends at $s$. Write $\Gamma_m=\Gamma(t_m)$, $W_i=h_iw_i$ and
\begin{gather*}Y_m=\sum_{j\ge m}h_jX_j,\qquad R_m=\sum_{i<m}\frac{W_i}{X_i},\qquad D_m=\sum_{j\ge m}h_jC_jX_j,\\ B_m=\sum_{i<m}\frac{h_i}{X_i},\qquad M_m=X_0+\sum_{i<m}h_iX_i .\end{gather*}
Integrate $b$ from $1$ to $t_m$. The last term of $b$ integrates to zero over each cell. A pair of cells $i<j$ that both lie below $t_m$ occurs twice, once with each sign, and cancels. What remains are the pairs with $i<m\le j$, and the budget:
\begin{equation}\label{eq:SGamma}\begin{gathered}\Gamma_m=Y_mR_m+D_mB_m-\mu M_m,\\ \Gamma(t_i+u)=\text{chord}+(w_i+C_i)\,u\,(h_i-u)\ \le\ \max\{\Gamma_i,\Gamma_{i+1}\}+\frac{\Pi_i}4\qquad(0\le u\le h_i),\end{gathered}\end{equation}
where $\Pi_i=h_i(W_i+h_iC_i)=h_i^2(w_i+C_i)$. The second line says that inside a cell $\Gamma$ is a parabola above its chord, and a parabola $c\,u(h-u)$ is at most $c\,h^2/4$.

\emph{The part with $f$.} The function $f=\ln x$ is nonincreasing, and $0\le f\le f(1)=\ln x(1)\le\ln(1+A_0)<2$, because $x(1)\le\int_0^1x\le1+A_0$. By Lemma~\ref{lem:elem}(e) with $c=2$, and~\eqref{eq:SGamma},
\[b_\ast f(1)+\int_1^Ub\,f\ \le\ 2\max\Bigl\{0,\ \max_i\Bigl[\max\{\Gamma_i,\Gamma_{i+1}\}+\frac{\Pi_i}4\Bigr]\Bigr\}.\]
For a good certificate all $\Gamma_i$ are negative or small, and this term is zero or small. That is the sign that the reference is close to a worst seller: no step function improves on it.

\emph{The part with $\ln X$.} The function $\ln X$ is constant on cells and $\Gamma_0=b_\ast$. Summation by parts, with $\ln X_n=0$, gives the first equality below, and Lemma~\ref{lem:elem}(b), in the form $0\le\ln d\le d-1$, gives the inequality:
\[-b_\ast\ln X_0-\int_1^Ub\ln X=-\sum_{i=0}^{n-1}\Gamma_{i+1}\ln\frac{X_i}{X_{i+1}}\ \le\ \sum_{i=0}^{n-1}\max\{0,-\Gamma_{i+1}\}\,\frac{X_i-X_{i+1}}{X_{i+1}} .\]

\step{7}{The criterion, and the certificate}

Collect Steps~4 to~6. The double sum in $V$ equals $\sum_i(W_iY_{i+1}+h_iD_{i+1})/X_i$, and the last sum in $V$ is $\frac12\sum_i\Pi_i$. Both belong to $V$, so both are subtracted. So~\eqref{eq:SgoalU} holds for $[L,U]$ if, for some mesh, floors, weights, reference values and $\mu\ge0$ as above,
\begin{multline}\label{eq:Scrit}\underbrace{U-1-\ln U+\sum_iC_ih_i\Bigl(t_i-1+\frac{h_i}2\Bigr)}_{\text{the constant of~\eqref{eq:S3}}}+\underbrace{\mu\Bigl(U+A_0-X_0-\sum_ih_iX_i\Bigr)}_{\text{budget not used by the reference}}\\
-\underbrace{\Bigl[\sum_i\frac{W_iY_{i+1}+h_iD_{i+1}}{X_i}+\frac12\sum_i\Pi_i\Bigr]}_{\text{the ratios of the reference}}+\underbrace{\sum_i\max\{0,-\Gamma_{i+1}\}\frac{X_i-X_{i+1}}{X_{i+1}}}_{\text{linear part, with }\ln X}\\
+\underbrace{2\max\Bigl\{0,\max_i\Bigl[\max\{\Gamma_i,\Gamma_{i+1}\}+\frac{\Pi_i}4\Bigr]\Bigr\}}_{\text{linear part, with }f}\ <\ 1+\frac L{A_0}.\end{multline}
Every term on the left is a finite sum of rational numbers, except $\ln U$.

\emph{The certificate.} It lists, for each of $17$ consecutive intervals $[L,U]$ from $54$ to $1200$, the number $\mu$ and the rows $(t_{i+1},X_i,p_i,W_i)$. (In the checking programs $\Pi_i$ is called $P_i$.) The checker verifies the conditions on the mesh, the floors, the weights and the reference values that are stated in Steps~4 and~5, and then~\eqref{eq:Scrit}.

\emph{Rounding.} The checker works with integers at a fixed scale, and its rounding only enlarges the left-hand side: $C_i$ is rounded up; $\ln U$ is replaced by a lower bound (powers of two are removed, and the series $\ln y=2\sum_{j\text{ odd}}\frac1j\bigl(\frac{y-1}{y+1}\bigr)^j$ of positive terms is cut after $j=23$); $1/X_i$ is rounded down in the subtracted sums and in the lower bounds for $\Gamma_{i+1}$ in the first maximum, and up in the upper bounds for $\Gamma_i$ in the second.

\emph{Result.} The smallest margin in~\eqref{eq:Scrit} over the $17$ intervals is $0.062$. With Steps~2 and~3 this proves the second statement, and the two statements together give $S<54$. \qed

\subsection{Dual bounds: Proposition~\ref{prop:dual}}\label{sec:certD}

\begin{proposition}[Dual bounds for the projected seller]\label{prop:dual}
Let $20\le S\le54$ and let $\bar x\ge1$ be nonincreasing and absolutely continuous on $[1,S]$, equal to $1$ near $S$, with $P=\bar Y/\bar x$ nonincreasing, $\bar m=\bar x(1)+\int_1^S\bar x-S$ and $\Delta=A-\bar m\ge0$. Then $J+\mu_0\Delta<1+S/A+\varepsilon$ for the pair $(\mu_0,\varepsilon)$ of Table~\ref{tab:bands}.
\end{proposition}

Here $\bar Y(z)=\int_z^S\bar x$, and $I$, $D$ and $J=\int_1^S(S-z-P)\,D$ are as in Section~\ref{sec:bridge}. The hypotheses are the properties of the projected seller that were shown there.

\paragraph{What the proposition says.} $J$ is the loss of the high buyer under the random reserve that fits the projected seller, and $\Delta$ is the amount of mean that the projected seller has less than the original one. Lemma~\ref{lem:bridge}(ii) showed $J\le H/A-\mu_\ast\Delta$: \emph{a seller with less mean hurts the high buyer less, and each missing unit of mean lowers her loss by $\mu_\ast$}. The proposition says the same with a higher price $\mu_0$ per unit of mean, at the cost of a small slack $\varepsilon$ in three of the eight ranges of $S$. Recall $H/A=1+S/A$. Table~\ref{tab:bands} shows that the price rises with $S$, from $0.6$ to $1.3$. For comparison, $\mu_\ast=\frac1A\bigl(1+\frac{G(1)}{1+P(1)}\bigr)$ and $1/A\approx0.25$.

\paragraph{Why a higher price is true, and what is different from Proposition~\ref{prop:S54}.} The proof follows the same four moves. Two things are special to the projected seller, and both help.
\begin{itemize}
\item \emph{Everybody offers the reserve.} Then the loss integral collapses: $J$ is $S$ times the total weight of the random reserve, minus $S-1$ (Step~1). There is no separate profit term.
\item \emph{The profit is nonincreasing.} This limits how steeply $\bar x$ can fall: $-\bar x'/\bar x=(1+P')/P\le1/P$. Where the profit is at least $p$, the price per unit of gains falls at most at the relative rate $1/p$. In Proposition~\ref{prop:S54} the unknown function was only known to be nonincreasing, and the worst case of the linear part was a step. Here a step is impossible, and the linear part is bounded by an integral that contains $1/P$ (Steps~5 and~6). Profit floors bound $1/P$.
\end{itemize}

Fix an interval $[L,U]$ inside one column of Table~\ref{tab:bands} with $L\le S\le U$, and write $f=\ln\bar x$.

\step{1}{Two identities}

\emph{The slope of $f$.} Differentiate $P\,\bar x=\bar Y$ and use $\bar Y'=-\bar x$: this gives $P'\bar x+P\bar x'=-\bar x$, that is,
\begin{equation}\label{eq:fprime}-f'=\frac{1+P'}{P}\quad\text{a.e. on }[1,S),\qquad\text{and therefore}\qquad-1\le P'\le0 .\end{equation}
The inequality $P'\ge-1$ holds because $\bar x$ is nonincreasing, so $-f'\ge0$; and $P'\le0$ because $P$ is nonincreasing.

\emph{The loss in terms of the total weight.} Recall $D=\frac1z-\frac{\bar xI}{z^2}$ with $I(z)=\int_1^z\frac{ds}{\bar x}$. A direct computation gives $D/\bar x=(I/z)'$. Use this for the profit term, with $P=\bar Y/\bar x$, and integrate by parts; the boundary terms vanish because $\bar Y(S)=0=I(1)$:
\[\int_1^SP\,D=\int_1^S\bar Y\,\Bigl(\frac Iz\Bigr)'=\int_1^S\frac{\bar x\,I}{z}\,dz .\]
For the other term use $z\,D=1-\frac{\bar xI}{z}$:
\[\int_1^S(S-z)\,D=S\int_1^SD-\int_1^S\Bigl(1-\frac{\bar xI}{z}\Bigr)dz .\]
Subtract. The two integrals of $\bar xI/z$ cancel, and
\begin{equation}\label{eq:JD}J=1+S\Bigl(\int_1^SD-1\Bigr).\end{equation}
So for a seller against whom everybody offers the reserve, the high buyer's loss is determined by one number, the total weight $\int_1^SD$ of the random reserve.

\step{2}{One computation for a whole interval of $S$}

\emph{In words.} As in Step~3 of the previous proof, we pass from $S$ to the right end $U$ of the interval by extending the seller in the cheapest way. Because the target contains the price $\mu_0$, the multiplier has to be a little larger than $\mu_0$ to pay for the passage.

\emph{In formulas.} Extend $\bar x$ by the value $1$ on $(S,U]$. This does not change $D$ on $[1,S]$, and $D\ge0$ on $(S,U]$; so the total weight does not decrease. Put $J_U=1+U\bigl(\int_1^UD-1\bigr)$. By~\eqref{eq:JD},
\[\frac{J-1}{S}=\int_1^SD-1\ \le\ \int_1^UD-1=\frac{J_U-1}{U} .\]
The budget of the extended seller is $\bar x(1)+\int_1^U\bar x=(S+\bar m)+(U-S)=U+A-\Delta$. Suppose that for some $\mu\ge\mu_0U/L$
\begin{equation}\label{eq:dualgoal}J_U+\mu\Bigl(U+A_0-\bar x(1)-\int_1^U\bar x\Bigr)<1+\frac U{A_0}+\varepsilon .\end{equation}
The bracket equals $A_0-A+\Delta$, which is at least $\Delta$. So $J_U-1<\frac U{A_0}+\varepsilon-\mu\Delta$. Multiply by $S/U\le1$:
\[J-1\ \le\ \frac SU(J_U-1)\ <\ \frac S{A_0}+\frac SU\,\varepsilon-\frac SU\,\mu\,\Delta\ \le\ \frac SA+\varepsilon-\mu_0\Delta .\]
The last step uses three things: $A\le A_0$; $\frac SU\varepsilon\le\varepsilon$; and $\frac SU\mu\ge\frac SL\mu_0\ge\mu_0$ together with $\Delta\ge0$. So it suffices to prove~\eqref{eq:dualgoal}.

\step{3}{The left-hand side is a constant minus exponentials}

This is moves~1 and~2 at once. From the definition of $D$, $\int_1^UD=\ln U-\int_1^U\frac{\bar x(t)}{t^2}\int_1^t\frac{ds}{\bar x(s)}\,dt$. Insert this into $J_U$ and write $\bar x=e^f$. The left-hand side of~\eqref{eq:dualgoal} is
\[\Phi:=1-U+U\ln U+\mu(U+A_0)-U\iint_{1<s<t<U}e^{f(t)-f(s)}\,\frac{ds\,dt}{t^2}-\mu\,e^{f(1)}-\mu\int_1^Ue^{f(t)}\,dt .\]
Every exponential has a negative coefficient. The double integral is the total weight of the reserve: it rewards a seller whose $\bar x$ falls steeply. The last two terms are the budget, with the price $\mu$: they punish a seller whose $\bar x$ is high.

\step{4}{The tangent at a reference curve}

\emph{In words.} This is move~3. We replace each exponential by its tangent at a reference curve $X$. The result is a number $K$, which is the value of $\Phi$ at the reference, plus an expression $\Lambda$ that is linear in $\varphi=f-\ln X$.

\emph{The reference and four functions of it.} Fix a mesh $1=t_0<\dots<t_n=U$ with $h_i=t_{i+1}-t_i$ and reference values $X_0\ge\dots\ge X_{n-1}\ge X_n=1$; let $X(t)=X_i$ on $[t_i,t_{i+1})$ and
\begin{gather*}B(t)=\int_1^t\frac{ds}{X(s)},\qquad Y(t)=\int_t^U\frac{X(s)}{s^2}\,ds,\qquad M(t)=X_0+\int_1^tX,\\ R(t)=U\,B(t)\,Y(t)-\mu\,M(t).\end{gather*}
With $\varphi=f-\ln X$, Lemma~\ref{lem:elem}(a) gives the three inequalities displayed in Step~5 of the previous subsection. Inserting them, $\Phi\le K+\Lambda$ with
\[K=1-U+U\ln U+\mu\bigl(U+A_0-M(U)\bigr)-U\int_1^U\frac{X(t)B(t)}{t^2}\,dt,\qquad\Lambda=-\mu X_0\,\varphi(1)+\int_1^U\chi\,\varphi ,\]
where $\chi(t)=U\frac{Y(t)}{X(t)}-U\frac{X(t)B(t)}{t^2}-\mu X(t)$. As before, the coefficient $\chi(t)$ collects the three places where the point $t$ occurs: as the earlier point of a pair (first term, plus sign), as the later point (second term, minus sign), and in the budget.

\emph{The function $R$ is the running sum of the coefficients.} One checks $R'=\chi$ almost everywhere and $R(1)=-\mu X_0$. So $\Lambda=R(1)\varphi(1)+\int_1^UR'\varphi$. The function $R$ plays the role of $\Gamma$ in the previous proof: $R(\tau)$ is the value of the linear expression on the step that ends at $\tau$.

\emph{The number $K$.} On cell $i$, $B(t)=B(t_i)+(t-t_i)/X_i$, so
\[\int_{t_i}^{t_{i+1}}\frac{X_iB}{t^2}\,dt=B(t_i)\frac{X_ih_i}{t_it_{i+1}}+\ln\frac{t_{i+1}}{t_i}-\frac{h_i}{t_{i+1}} .\]
The logarithms add up to $\ln U$ and cancel the term $U\ln U$:
\begin{equation}\label{eq:dualK}K=1-U+\mu\bigl(U+A_0-M(U)\bigr)+U\sum_{i=0}^{n-1}\Bigl[\frac{h_i}{t_{i+1}}-B(t_i)\,\frac{X_ih_i}{t_it_{i+1}}\Bigr].\end{equation}
So $K$ contains no logarithm.

\emph{The part of $\Lambda$ with $f$.} Here the special structure enters. The function $f$ is absolutely continuous, $f(U)=0$, and $f'=0$ on $(S,U)$. Integrate by parts, and then replace $-f'$ by~\eqref{eq:fprime}:
\[R(1)f(1)+\int_1^UR'f=R(U)f(U)-\int_1^URf'=\int_1^SR\,\frac{1+P'}{P}\,dz .\]
\emph{The part of $\Lambda$ with $\ln X$.} As in Step~6 of the previous subsection, summation by parts gives $-R(1)\ln X_0-\int_1^UR'\ln X=-\sum_iR(t_{i+1})\ln\frac{X_i}{X_{i+1}}$.

\emph{Together.}
\begin{equation}\label{eq:dual3}\Phi\ \le\ K-\sum_{i=0}^{n-1}R(t_{i+1})\,\ln\frac{X_i}{X_{i+1}}+\int_1^SR(z)\,\frac{1+P'(z)}{P(z)}\,dz .\end{equation}
\emph{The logarithms in the sum} are bounded by Lemma~\ref{lem:elem}(b) with $d=X_i/X_{i+1}$, in the direction that makes the right-hand side larger. If a lower bound $\underline R\ge0$ for $R(t_{i+1})$ is known, then $-R(t_{i+1})\ln d\le-\underline R\,\frac{2(d-1)}{d+1}$. If the lower bound $\underline R$ is negative, then $-R(t_{i+1})\ln d\le-\underline R\,\frac{(d-1)(d+1)}{2d}$.

It remains to bound the integral in~\eqref{eq:dual3}. It contains the unknown profit $P$. Step~5 replaces $R$ by a simple function $W$ above it, and Step~6 uses what is known about $P$.

\step{5}{A simple function above $R$}

\emph{In words.} $R$ is known at the mesh points. Between them it is concave with a bounded second derivative, so it stays close to its chord. We replace it by a piecewise linear function $W\ge R$ that is also nonnegative.

\emph{In formulas.} On cell $i$ the functions $B$, $Y$, $M$ have the derivatives $B'=1/X_i$, $Y'=-X_i/t^2$, $M'=X_i$, and so $R''(t)=-2U\,\frac{t-X_iB(t)}{t^3}$. Since $X$ is nonincreasing, $0\le X_iB(t)\le t-1$. Hence $-2U/t_i^2\le R''\le0$ on the cell, and by Lemma~\ref{lem:elem}(d) $R$ lies below its chord plus $\delta_i=U h_i^2/(4t_i^2)$. Let $W$ be the function that is affine on each cell, with the values
\[w_i^-=\max\{0,\overline R(t_i)+\delta_i\}\ \text{ at the left end and}\quad w_i^+=\max\{0,\overline R(t_{i+1})+\delta_i\}\ \text{ at the right end},\]
where $\overline R(t_j)\ge R(t_j)$ are upper bounds. Then $W\ge0$ and $W\ge R$. By~\eqref{eq:fprime} the factor $\frac{1+P'}{P}$ is nonnegative, so
\[\int_1^SR\,\frac{1+P'}{P}\ \le\ \int_1^SW\,\frac{1+P'}{P} .\]
We also need the area under $W$: put $c_i=\int_{t_i}^{t_{i+1}}W=\frac{h_i}2(w_i^-+w_i^+)$ and $C(t)=\int_t^UW$, a nonincreasing function with $C'=-W$.

\step{6}{Using what is known about the profit}

\emph{In words.} About $P$ we know two things: it does not rise, and it does not fall faster than at the rate one. And at mesh points below $L$ we have profit floors. The factor $\frac{1+P'}{P}$ is at most $\frac1P$, and it is zero where $P$ falls at the rate one. We use the crude bound $\frac1P$ on the first cells, where the floors are large. On the later cells the crude bound is too weak, and an integration by parts gives a better one.

\emph{The floors.} For a mesh point $t_i<L$ let $p_i$ be $0$ or a number with $0<p_i\le L-t_i$ and $(t_i+p_i)\,T_{16}\bigl(\frac{L-t_i-p_i}{p_i}\bigr)\ge L+A_0$. In the second case $P(t_i)\ge p_i$. This is Lemma~\ref{lem:floor}(ii) for $\bar x$. Its hypothesis holds because $t_i\,\bar x(t_i)\le\bar x(1)+\int_1^{t_i}\bar x$ and $\bar x(1)+\int_1^S\bar x=S+\bar m\le S+A_0$; and the number $b$ of the lemma is $P(t_i)$, because $P$ is nonincreasing. Since $P$ is nonincreasing, the floor at the right end of a cell holds on the whole cell: $P\ge p_{i+1}$ on cell $i$.

\emph{The first cells.} Fix an index $k$ with $t_k<L$ and $p_k>0$, and suppose that $p_{i+1}>0$ for all $i<k$. On a cell $i<k$ we have $P'\le0$ and $P\ge p_{i+1}$, so $\frac{1+P'}{P}\le\frac1{p_{i+1}}$ and
\[\int_{t_i}^{t_{i+1}}W\,\frac{1+P'}{P}\ \le\ \frac{c_i}{p_{i+1}} .\]
\emph{From $t_k$ on.} Suppose that every cell $i\ge k$ with $C(t_i)>0$ has $t_{i+1}<L$ and $p_{i+1}>0$. Let $j\ge k$ be the first index with $C(t_j)=0$; then $W=0$ almost everywhere on $[t_j,U]$, and nothing is left to bound beyond $t_j$. Either $j=k$, or $t_j<L\le S$ and $P$ is bounded below on $[t_k,t_j]$. Split the integrand as $\frac WP+W\frac{P'}{P}$, write $W=-C'$ in the first term, and integrate that term by parts on $[t_k,t_j]$:
\[\int_{t_k}^{t_j}\frac WP=\Bigl[-\frac CP\Bigr]_{t_k}^{t_j}+\int_{t_k}^{t_j}C\,\Bigl(\frac1P\Bigr)'=\frac{C(t_k)}{P(t_k)}+\int_{t_k}^{t_j}\frac{-P'}{P}\cdot\frac CP .\]
Adding the second term,
\[\int_{t_k}^SW\,\frac{1+P'}{P}=\frac{C(t_k)}{P(t_k)}+\int_{t_k}^{t_j}\frac{-P'}{P}\Bigl(\frac CP-W\Bigr)dz .\]
The first term is the whole remaining area under $W$, divided by the profit at $t_k$. The integral is a correction that is present only where $P$ falls. On a cell $i$ with $k\le i<j$ we have $0\le-P'\le1$, $P\ge p_{i+1}$, $C\le C(t_i)$ and $W\ge\min\{w_i^-,w_i^+\}$; so the integrand is at most $\frac1{p_{i+1}}\max\bigl\{0,\frac{C(t_i)}{p_{i+1}}-\min\{w_i^-,w_i^+\}\bigr\}$. Altogether
\begin{equation}\label{eq:dual5}\int_1^SW\,\frac{1+P'}{P}\ \le\ \sum_{i<k}\frac{c_i}{p_{i+1}}+\frac{C(t_k)}{p_k}+\sum_{i\ge k,\ C(t_i)>0}\frac{h_i}{p_{i+1}}\max\Bigl\{0,\ \frac{C(t_i)}{p_{i+1}}-\min\{w_i^-,w_i^+\}\Bigr\}.\end{equation}

\step{7}{The criterion, and the certificate}

By Steps~2 to~6, the proposition holds for all $S\in[L,U]$ if, for some $\mu\ge\mu_0U/L$, mesh, reference values, floors and index $k$ as above,
\begin{equation}\label{eq:dualcrit}\underbrace{K}_{\text{value at the reference}}-\underbrace{\sum_{i=0}^{n-1}R(t_{i+1})\ln\frac{X_i}{X_{i+1}}}_{\text{linear part, with }\ln X}+\underbrace{\bigl[\text{right-hand side of~\eqref{eq:dual5}}\bigr]}_{\text{linear part, with }f}\ <\ 1+\frac U{A_0}+\varepsilon ,\end{equation}
with $K$ from~\eqref{eq:dualK} and the logarithms bounded as after~\eqref{eq:dual3}.

\emph{The certificate.} It lists, for each of $150$ consecutive intervals that cover the eight columns of Table~\ref{tab:bands}, the numbers $\mu$ and $k$ and the rows $(t_i,X_i,p_i)$. The checker verifies the conditions of Steps~2 and~4 to~6 and then~\eqref{eq:dualcrit}.

\emph{Rounding.} The checker computes lower and upper bounds for $B(t_i)$ and $Y(t_i)$ by rounding each increment $h_i/X_i$ and $X_ih_i/(t_it_{i+1})$ down and up; $M$ is exact. These give $\underline R\le R\le\overline R$ at the mesh points. The subtracted products in~\eqref{eq:dualK} use the lower bounds, $\delta_i$ and each term of~\eqref{eq:dual5} are rounded up, and the same heights $w_i^\pm$ are used for the areas $c_i$ and for the subtraction in~\eqref{eq:dual5}.

\emph{Result.} The smallest margin in~\eqref{eq:dualcrit} over the $150$ intervals is $0.0052$. \qed

\subsection{The startup inequality: Proposition~\ref{prop:startup}}\label{sec:certG}

In this subsection $L=d-1$ is again the length of the gap, as in Appendix~\ref{app:startup}.

\begin{proposition}[The startup inequality]\label{prop:startup}
Let $p>0$, $k>0$, $\sigma>0$ and $L>0$ satisfy~\eqref{eq:box} with $S=1+p(1+k)\le54$, and let $g$ be a measurable function on $[0,L]$ with $0\le g<p$ and $g(s)\le p-q+s$, where $q=p/(1+\sigma)$. Then the right-hand side of~\eqref{eq:necessary} is negative for $(\mu_{\rm b},0)$ or, if $S\ge20$, for the pair of Table~\ref{tab:bands}. Here the fraction $\frac{h\,g}{g+(1+q)h}$ is read as $0$ at a point where $g$ and $h$ both vanish; since $h>0$ on $[0,L)$, this can happen only at $s=L$.
\end{proposition}

\paragraph{The hypotheses.} The four numbers are positive in the application, because the gap is a gap (Appendix~\ref{app:startup}): $p=P(1)>q=P_0(1)>0$, so $\sigma=p/q-1>0$, and $L=d-1>0$. Also $k=G(1)/p>0$: the profit $P$ is constant on the gap and $d$ is a contact, so $p=P_0(d)=(H-r(d))F(r(d))\le\int_{r(d)}^HF=S-d$, and therefore $pk=G(1)=S-1-p\ge L$. The positivity is needed. With $\sigma=L=0$ the right-hand side of~\eqref{eq:necessary} for $(\mu_{\rm b},0)$ is zero, not negative, although for example $p=6$, $k=\frac12$ satisfy~\eqref{eq:box}.

\paragraph{What the proposition says.} A gap at the start would have to satisfy the necessary inequality~\eqref{eq:necessary} for every admissible pair $(\mu',\varepsilon)$. The proposition says that it never does: for every gap that Step~4 of Appendix~\ref{app:startup} allows, and for at least one admissible pair, the three effects do not balance. What the low buyers can take is less than what the high buyer adds plus what the lost mean costs.

\paragraph{The inequality, sorted.} Write $a=A_+=4.05$, $J_0=pk-L$, $h(s)=p\,(e^{(L-s)/p}-1)$ and $D(s)$ for the function~\eqref{eq:Dgap}, and put
\[\beta=\frac{J_0}{1+q}=\frac{(pk-L)(1+\sigma)}{1+\sigma+p},\quad\delta(s)=(1+q)\,h(s),\quad\text{so that}\quad J_0\frac{h\,g}{g+(1+q)h}=\beta\,\frac{\delta g}{\delta+g}.\]
Here $\beta$ is the budget of the low buyers per unit of $1+q$, and $\frac{\delta g}{\delta+g}$ is half the harmonic mean of $g$ and $\delta$; it is smaller than each of them. Move the terms of~\eqref{eq:necessary} that do not contain the unknown function $g$ to the right. The inequality that we want is
\begin{equation}\label{eq:st1}\underbrace{\int_0^L\Bigl[D\,\beta\,\frac{\delta g}{\delta+g}-\mu'e^k\Bigl(1+\frac1q\Bigr)\frac{g}{p-g}\Bigr]ds}_{\substack{\text{what the low buyers take, minus the mean}\\\text{that is paid along the gap}}}\ <\ \underbrace{\mu'e^k\sigma-\varepsilon}_{\substack{\text{mean paid at the start,}\\\text{minus the slack}}}+\underbrace{\int_0^L(L-s)\,D\,ds}_{\text{what the high buyer adds}} .\end{equation}
If~\eqref{eq:st1} holds for some admissible pair, then the right-hand side of~\eqref{eq:necessary} is negative for that pair.

\paragraph{Which pairs may be used.} Call a pair $(\mu',\varepsilon)$ \emph{usable} at a point $(p,k,\sigma,L)$ if it is $(\mu',0)$ with $0\le\mu'\le\mu_{\rm b}$, or $(\mu',\varepsilon)$ with $0\le\mu'\le\mu_0$ for the column of Table~\ref{tab:bands} that contains $S$. Every usable pair is admissible: $(\mu_{\rm b},0)$ and the pairs of the table are, and lowering the price $\mu'$ keeps $J+\mu'\Delta\le H/A+\varepsilon$ because $\Delta\ge0$. So the proposition follows if~\eqref{eq:st1} holds for some usable pair.

\paragraph{Why it is true, and why the proof needs care.} Both terms on the left of~\eqref{eq:st1} grow with $g$. The low buyers take more where the higher bid gains more, but the lost mean costs more there too, and its cost $\frac g{p-g}$ grows without bound as $g$ approaches $p$. So for each $s$ the bracket is largest at an intermediate value of $g$, and this maximum can be computed. The right-hand side does not depend on $g$ at all. The difficulty is that the inequality has no room to spare for short gaps: as $L\to0$ and $\sigma\to0$ both sides tend to zero. A crude bound would fail there, so near that corner the proof uses two tests that do not depend on the scale (Step~4).

\paragraph{How the proof goes.} There are four unknown numbers and one unknown function.
\begin{itemize}
\item \emph{The numbers} lie in a rectangle (Step~1). The rectangle is cut into boxes. On a box, each number is replaced by the end of its interval that makes~\eqref{eq:st1} harder to satisfy (Steps~3 and~5).
\item \emph{The function $g$} is removed in two stages. The gap is cut into $N$ cells. On each cell the bracket is concave in $g$, so by Jensen's inequality $g$ may be replaced by its average over the cell. The average is unknown, but it lies in a known interval, and we take the worst value in that interval (Steps~5 and~6).
\item \emph{If the resulting test fails} on a box, the box is cut in two and both halves are tested again (Step~7).
\end{itemize}

\step{1}{The four numbers lie in a rectangle}

This repeats Step~4 of Appendix~\ref{app:startup}, with one more bound from $S\le54$. By~\eqref{eq:box}: $ak>1$, so $k>0.24$; $e^k<1+a$, so $k<1.63$ and $\sigma<a$; $p\ge(1+a)/(ak-1)>0.8$; and $p=(S-1)/(1+k)\le53/(1+k)<43$. Since $e^k-1-k\ge k^2/2$, also $pk^2/2\le a$, and $0<L<pk\le\sqrt{2ap}<20$. So $(p,k,\sigma,L)$ lies in
\[[0.8,43]\times[0.24,1.63]\times[0,4.1]\times[0,20],\qquad\text{with }\sigma>0\text{ and }L>0 .\]

\step{2}{Three facts about the density $D$}

With $n(s)=1+s-p\,(1-e^{-s/p})$, the density on the gap is $D=n/(1+s)^2$.
\begin{itemize}
\item \emph{Size.} $(1+s)^{-2}\le D\le1$, and $D\le\bigl(1+\frac{s^2}{2p}\bigr)(1+s)^{-2}$. Both hold because $0\le p\,(1-e^{-s/p})\le s$ and $e^{-y}\le1-y+\frac{y^2}2$.
\item \emph{$D$ is nonincreasing.} $(1+s)^3D'=n'(1+s)-2n=2p\,(1-e^{-s/p})-(1+s)(1+e^{-s/p})$. This is negative because $2p\,\frac{1-e^{-y}}{1+e^{-y}}=2p\tanh\frac y2\le s$ for $y=s/p$.
\item \emph{Two consequences.} Using the lower bound for $D$: $\int_0^L(L-s)\,D\,ds\ge\int_0^L\frac{L-s}{(1+s)^2}ds=L-\ln(1+L)\ge\frac{L^2}{2(1+L)}$. Using that $D$ is nonincreasing, it puts at least as much weight on the first half of the gap as on the second, so $\int_0^Ls\,D\le\int_0^L(L-s)\,D$ (pair $s$ with $L-s$).
\end{itemize}
In words: the reserve density is at most one, it falls along the gap, and the high buyer's contribution $\int(L-s)D$ is at least of the order $L^2$.

\step{3}{Boxes, and how a box is shrunk}

\emph{In words.} A box is a product of four intervals, one for each number, considered together with a range $[S_0,S_1]$ for $S$. Many points of a box are not possible: they violate~\eqref{eq:box}, or their $S$ is outside the range. Before testing a box we cut away parts that contain no possible point. This makes the tests much stronger, and it loses nothing.

\emph{In formulas.} Let the box be $[p_-,p_+]\times[k_-,k_+]\times[\sigma_-,\sigma_+]\times[L_-,L_+]$. Each of the following operations solves one of the conditions for one coordinate, with the other coordinates at the ends of their intervals that are most favorable for the condition. So no point that satisfies~\eqref{eq:box} and $S\in[S_0,S_1]$ is removed. If an interval becomes empty, the box contains no such point.
\begin{align*}p_+&\leftarrow\min\Bigl\{p_+,\frac{S_1-1}{1+k_-}\Bigr\},&p_-&\leftarrow\max\Bigl\{p_-,\frac{S_0-1}{1+k_+}\Bigr\},\\ k_-&\leftarrow\max\Bigl\{k_-,\frac1a\Bigl(1+\frac{(1+L_-)(1+a)}{p_+}\Bigr)\Bigr\},&k_+&\leftarrow\min\Bigl\{k_+,\frac{S_1-1}{p_-}-1\Bigr\},\\ L_+&\leftarrow\min\Bigl\{L_+,\frac{p_+(ak_+-1)}{1+a}-1\Bigr\},&\sigma_+&\leftarrow\min\Bigl\{\sigma_+,\frac{1+a-p_-\,\epsilon_-}{e^{k_-}}-1\Bigr\},\end{align*}
where $\epsilon_-=e^{k_-}-1-k_-$. The first, second and fourth come from $S=1+p\,(1+k)\in[S_0,S_1]$. The third and fifth come from the second inequality of~\eqref{eq:box}, $p\,(ak-1)\ge(1+a)(1+L)$. The sixth comes from the first inequality of~\eqref{eq:box}, and uses that $e^k$ and $e^k-1-k$ are increasing. (If $ak_+\le1$ after the fourth operation, no point of the box has $ak>1$, and the box is empty.)

\emph{Two bounds that hold on the whole box.} The budget of the low buyers is largest, and the price of the mean smallest, at corners of the box:
\[\beta\le\beta_+:=\frac{(p_+k_+-L_-)(1+\sigma_+)}{1+\sigma_++p_+},\qquad\mu_{\rm b}=\frac1a\Bigl(1+\frac{pk}{1+p}\Bigr)\ge\mu_-:=\frac1a\Bigl(1+\frac{p_-k_-}{1+p_-}\Bigr),\]
because $\beta$ is increasing in $p$, $k$, $\sigma$ and decreasing in $L$, and $\mu_{\rm b}$ is increasing in $p$ and $k$. So $(\mu_-,0)$ is usable at every point of the box, and so is the pair $(\mu_0,\varepsilon)$ of the column $[S_0,S_1]$ at the points with $S\in[S_0,S_1]$.

\step{4}{Two quick tests that do not involve $g$}

\emph{In words.} Sometimes no knowledge of $g$ is needed. The low buyers never take more than $\beta\,g$ per unit of density, and $g$ is never more than $p\sigma+s$. If the gap is short, the mean that is paid at the start already covers this (first test). If $\sigma$ is small compared with the length of the gap, the high buyer's contribution covers it (second test). These two tests are what handles the corner $L\to0$, $\sigma\to0$, where both sides of~\eqref{eq:st1} vanish.

\emph{In formulas.} Suppose $\beta_+<1$. We have $\frac{\delta g}{\delta+g}\le g\le p-q+s\le p\sigma+s$, because $p-q=\frac{p\sigma}{1+\sigma}$; and $D\le1$. With the last fact of Step~2,
\begin{align*}\int_0^L\Bigl[D\,\beta\,\frac{\delta g}{\delta+g}-(L-s)\,D\Bigr]ds&\ \le\ \beta\,p\,\sigma\,L+\beta\int_0^Ls\,D-\int_0^L(L-s)\,D\\ &\ \le\ \beta\,p\,\sigma\,L-(1-\beta)\int_0^L(L-s)\,D\\ &\ \le\ \beta\,p\,\sigma\,L-(1-\beta)\frac{L^2}{2(1+L)} .\end{align*}
The term with $\mu'$ on the left of~\eqref{eq:st1} is nonpositive, so it can be dropped. Hence~\eqref{eq:st1} holds with $\varepsilon=0$ on the whole box if
\begin{equation}\label{eq:fast}\beta_+\,p_+\,L_+<\mu'e^{k_-}\qquad\text{or}\qquad\beta_+\,p_+\,\sigma_+(1+L_+)<(1-\beta_+)\frac{L_-}2 .\end{equation}
In the first case $\beta p\sigma L<\mu'e^k\sigma$: the first term of the last display is covered by the mean paid at the start. In the second case the last display is negative. Both use $\sigma>0$ and $L>0$. Note that $\sigma$ has cancelled from the first test: it applies to every sufficiently short gap, whatever $\sigma$ is. The second test applies when $\sigma$ is small compared with $L$. Neither needs a positive lower bound for $\sigma$. The first test is applied with $\mu'=\mu_-$ and, in a column with $\varepsilon=0$, with $\mu'=\mu_0$.

\step{5}{One cell of the gap}

\emph{In words.} Now the function $g$ matters. Cut the gap into $N$ equal cells. On one cell we bound the left-hand side of~\eqref{eq:st1} in five small steps: (a) bound the bracket by a fixed weight times a function $\Phi$ of two variables, the gain $g$ and the cap $\delta$; (b) $\Phi$ is concave, so its weighted average is at most $\Phi$ at the averages; (c) bound the average of $g$; (d) bound the average of $\delta$; (e) take the worst case.

\emph{Notation for a cell.} Fix a usable pair $(\mu',\varepsilon)$ for the box and an integer $N$. Substitute $s=Ly$, so that $y\in[0,1]$ is the relative position in the gap, and consider the cell $y\in[u,v]=[\frac iN,\frac{i+1}N]$. Put
\begin{gather*}W(y)=(1+L_-y)^{-2},\qquad C=1+\frac{(L_+v)^2}{2p_-},\qquad q_+=\frac{p_+}{1+\sigma_-},\\ m_0=\mu'e^{k_-}\Bigl(1+\frac1{q_+}\Bigr)\frac{(1+L_-u)^2}{C},\qquad\Phi(g,d)=\beta_+\frac{d\,g}{d+g}-m_0\,\frac{g}{p_+-g}.\end{gather*}
The function $\Phi$ is the bracket of~\eqref{eq:st1} with the density divided out and the four numbers at their worst ends: $\beta_+$ is the largest budget of the low buyers, and $m_0$ is the smallest price of the mean.

\emph{(a) The bracket is at most $C\,W(y)\,\Phi(g,\delta)$.} For the first term: by Step~2, $D\le\bigl(1+\frac{s^2}{2p}\bigr)(1+s)^{-2}\le C\,W(y)$ on the cell, and $\beta\le\beta_+$. For the subtracted term we need a lower bound: it is at least $\mu'e^{k_-}(1+\frac1{q_+})\frac{g}{p_+-g}$, because $k\ge k_-$, $q\le q_+$ and $p\le p_+$; and this is at least $C\,W(y)\,m_0\frac{g}{p_+-g}$, because $W(y)\,(1+L_-u)^2\le1$ on the cell.

\emph{(b) Jensen's inequality.} $\Phi$ is concave in the pair $(g,d)$ on $0\le g<p_+$, $d\ge0$: the function $\frac{dg}{d+g}$ has the Hessian $-\frac{2}{(d+g)^3}\binom{d}{-g}\binom{d}{-g}^{\!\top}$, which is negative semidefinite, and $\frac g{p_+-g}$ is convex. Also $\Phi$ is nondecreasing in $d$. Let $\bar g$ and $\bar\delta$ be the averages of $g(Ly)$ and $\delta(Ly)$ over the cell with the weight $W$. Then
\[\int_{Lu}^{Lv}[\ \cdot\ ]\,ds\ \le\ L\,C\int_u^vW\cdot\Phi(\bar g,\bar\delta),\qquad\int_u^vW=\frac{v-u}{(1+L_-u)(1+L_-v)} .\]
So the unknown function has been replaced by two unknown numbers.

\emph{(c) The average of $g$ is not too large.} $g(Ly)\le p-q+Ly\le\eta_++L_+y$ with $\eta_+=\frac{p_+\sigma_+}{1+\sigma_+}$. The weight $W$ is decreasing, so the weighted average of $y$ is at most the midpoint of the cell. Hence $\bar g\le\mathrm{cap}:=\eta_++L_+\frac{u+v}2$.

\emph{(d) The average of $\delta$ is not too large.} Let $\phi(x)=(e^x-1)/x$, which is increasing for $x\ge0$. Then $h(Ly)=(L-Ly)\,\phi\bigl(\frac{L-Ly}{p}\bigr)\le H_y:=L_+(1-y)\,\phi\bigl(\min\{k_+,\frac{L_+(1-y)}{p_-}\}\bigr)$, because $\frac{L-s}{p}\le\frac Lp\le k$. The function $y\mapsto h(Ly)$ is convex, so on the cell it lies below its chord, and the chord lies below the line through the heights $H_u\ge H_v$ at the two ends. A weight that is decreasing puts the average position closer to the left end, where the line is higher; but not by much: the average of $\frac{y-u}{v-u}$ for the weight $W$ is at least $w:=\frac{1+L_-u}{2(1+L_-v)}$ (bound $W$ below by $W(v)$ in the numerator). Hence
\[\bar\delta\ \le\ d_+:=(1+q_+)\bigl(H_u-w\,(H_u-H_v)\bigr).\]
\emph{(e) The bound for the cell.} Let $\Phi^\ast=\max\{\Phi(g,d_+):0\le g\le\mathrm{cap},\ g<p_+\}$; it is nonnegative because $\Phi(0,d_+)=0$. By (b), (c) and (d), and because $\Phi$ is nondecreasing in $d$, the cell contributes at most
\begin{equation}\label{eq:cell}L_+\,C\,\frac{v-u}{(1+L_-u)(1+L_-v)}\ \Phi^\ast .\end{equation}

\step{6}{The worst average gain: the maximum $\Phi^\ast$}

\emph{In words.} For a fixed cap $d$, the function $g\mapsto\Phi(g,d)$ starts at zero, is concave, and tends to $-\infty$ as $g\to p_+$. Either it decreases from the start, and then the low buyers never cover the price of the mean on this cell; or it has one interior maximum, where the marginal take of the low buyers equals the marginal price of the mean.

\emph{In formulas.} The derivative in $g$ is $\beta_+\frac{d^2}{(d+g)^2}-\frac{m_0p_+}{(p_+-g)^2}$. At $g=0$ it is $\beta_+-m_0/p_+$. If $\beta_+p_+\le m_0$ this is nonpositive and $\Phi^\ast=0$. Otherwise the derivative vanishes at $g^\ast=\frac{d\,p_+(\alpha-\nu)}{\alpha d+\nu p_+}$, where $\alpha=\sqrt{\beta_+p_+}$ and $\nu=\sqrt{m_0}$, and there
\[\Phi(g^\ast,d)=\frac{d}{p_++d}\bigl(\sqrt{\beta_+p_+}-\sqrt{m_0}\bigr)^2 .\]
This is always an upper bound for $\Phi^\ast$. It can be improved when the interior maximum lies beyond the largest possible average gain: if $\mathrm{cap}<p_+$ and the derivative at $\mathrm{cap}$ is still positive, that is $\sqrt{\beta_+}\,d\,(p_+-\mathrm{cap})>\sqrt{m_0p_+}\,(d+\mathrm{cap})$, then by concavity $\Phi^\ast=\Phi(\mathrm{cap},d)=\mathrm{cap}\bigl(\frac{\beta_+d}{d+\mathrm{cap}}-\frac{m_0}{p_+-\mathrm{cap}}\bigr)$, and the checker uses this smaller value.

\step{7}{The test with $N$ cells, and the search over boxes}

\emph{The test.} By Step~2 the right-hand side of~\eqref{eq:st1} is at least $\mu'e^{k_-}\sigma_--\varepsilon+\max\{0,L_--\ln(1+L_-)\}$, because $L-\ln(1+L)$ is increasing. So~\eqref{eq:st1} holds on the box, for the pair $(\mu',\varepsilon)$, if
\begin{equation}\label{eq:sttest}\sum_{i=0}^{N-1}\bigl[\text{the bound~\eqref{eq:cell} for cell }i\bigr]\ <\ \mu'e^{k_-}\sigma_--\varepsilon+\max\{0,L_--\ln(1+L_-)\}.\end{equation}
\emph{The search.} The program starts from the rectangle of Step~1 and one of the nine ranges $[S_0,S_1]=[1,20],[20,24],\dots,[48,54]$. On a box it does the following.
\begin{itemize}
\item It shrinks the box by the operations of Step~3. If the box becomes empty, it is done with it.
\item It tries the quick tests~\eqref{eq:fast}.
\item It tries~\eqref{eq:sttest} with $N$ between $4$ and $64$: with the pair $(\mu_0,\varepsilon)$ of the range if $\mu_0>\mu_-$; and otherwise, or if that fails and $\varepsilon>0$, with $(\mu_-,0)$.
\item If no test succeeds, it cuts the box in two at the midpoint of its relatively widest coordinate, and treats both halves in the same way.
\end{itemize}
A box is not cut further when it has reached depth $68$, or when its relatively widest coordinate is narrower than $100$ units of $10^{-9}$ on the scale that selects the coordinate. Such a box gets a last attempt with $N=2048$; if that fails, the run fails. In the third item the test is made with the larger of the two prices $\mu_0$ and $\mu_-$; the slack $\varepsilon$ is charged only when $\mu_0$ is the larger; and if a test with $\varepsilon>0$ fails, the pair $(\mu_-,0)$ is tried.

\emph{Why a successful run proves the proposition.} Every possible point $(p,k,\sigma,L)$ with $S\in[S_0,S_1]$ lies in the starting rectangle. At each cut it lies in one of the two halves, and shrinking never removes it. So it ends in an accepted box, and on an accepted box~\eqref{eq:st1} holds for a pair that is usable at that point. The run succeeds on all nine ranges.

\emph{Rounding.} All numbers are integer multiples of $10^{-9}$, and every operation is rounded in the direction that makes a test harder to pass: upper ends, $\beta_+$, $\mathrm{cap}$, $H_y$, $d_+$, $C$, $\Phi^\ast$ and~\eqref{eq:cell} upward; lower ends, $\mu_-$, $m_0$, $w$ and the right-hand side of~\eqref{eq:sttest} downward. Three series are used: $e^k\ge T_{16}(k)$; $\phi(x)\le\sum_{j=0}^{14}\frac{x^j}{(j+1)!}+\frac{2x^{15}}{16!}$ for $0\le x\le2$, since the omitted terms are at most $\frac{17}{15}$ times the first of them; and, for $1\le y<2$ and $\omega=\frac{y-1}{y+1}\le\frac13$, $\ln y\le2\sum_{j\text{ odd},\,j\le19}\frac{\omega^j}j+\frac{\omega^{21}}8$, together with $\ln2<0.693147181$, which is the same bound at $\omega=\frac13$ (an inequality between rational numbers, once the denominators are cleared). Square roots are rounded with a check of the two neighboring squares. \qed

\paragraph{How the certificates are checked.} The certificates of Propositions~\ref{prop:S54} and~\ref{prop:dual} are lists of rational numbers (meshes, reference values, profit floors, multipliers), and their checkers evaluate the bounds above in exact integer arithmetic at a fixed scale, with exponentials and logarithms replaced by truncated series rounded in the safe direction; they perform no search. The checker of Proposition~\ref{prop:startup} is the branch-and-bound itself, in integer arithmetic with every rounding outward, and needs no certificate file. For each of the three there are two independently written programs; the certificates and the programs are part of the supplementary material~\cite{Supp}.

\paragraph{The same computations in Lean.} The ancillary folder \texttt{lean\_certificates} repeats the three computations in Lean~4, with its core library only. The three checkers are ported line by line (about $190$, $190$ and $370$ lines). Every arithmetic and mathematical guard that the originals check on a computation they accept is a condition of the Lean statements. Two guards of the C++ program have no counterpart, because they are not needed: its overflow checks (Lean's integers are unbounded) and its limit on the number of boxes. A guard that fails inside one integral test makes that test fail, so that it accepts nothing; a guard that fails while a box is shrunk makes the whole run fail. The bound for $\ln2$ is checked in Lean as the inequality between integers that the series gives; it is not a theorem about the real logarithm, and the step from the series to $\ln 2$ is the argument above. In each case the statement that the computation succeeds is a theorem proved by evaluation in Lean's kernel, so that it does not depend on a compiler or an interpreter:
\begin{itemize}
\item all $17$ intervals of Proposition~\ref{prop:S54} pass ($4{,}360$ cells, least margin $0.062114217099$);
\item all $150$ intervals of Proposition~\ref{prop:dual} pass ($19{,}928$ cells, least margin $0.005183625792$);
\item the branch-and-bound of Proposition~\ref{prop:startup} succeeds on the nine ranges; it visits $142{,}221$ boxes and evaluates $1{,}187{,}990$ cells.
\end{itemize}
A single evaluation of a whole certificate needs too much memory for the kernel, so each is cut into pieces: one theorem per interval for the first two, and for the branch-and-bound $836$ subtrees of the search, with the $827$ nodes above them assembled by a short lemma. All of these numbers, and the numbers of boxes and cells on each range, coincide with those of the original programs. What Lean checks is that the computations succeed. That their success implies the three propositions is the argument given above, which is not formalized.
\section{Three and four costs: on the proof of Theorem~\ref{thm:finite}}\label{app:finite}

\paragraph{What this appendix contains.} Theorem~\ref{thm:finite} is not used in the proof of Theorem~\ref{thm:main}. Its part~(b) is proved here completely: it is one explicit instance, and checking it is a finite computation. For part~(a) we describe the proof step by step; the computer-certified inequalities and the formalization are in the supplementary material~\cite{Supp}.

\paragraph{The $k$-point instances.} For $k\ge2$ the instance of Section~\ref{sec:ub} has the following version with $k$ costs~\cite{Bel26}.
\begin{itemize}
\item \emph{Costs.} $0=c_1<\dots<c_k=1$.
\item \emph{Buyer values.} A lowest value $w<c_2$, then $c_2,\dots,c_{k-1}$, and a high value $H$.
\item \emph{Seller probabilities.} $F(0)=\frac{H-1}{H-w}$ and $F(c_j)=\frac{H-1}{H-c_j}$. They are chosen so that the high buyer is indifferent among the prices $w,c_2,\dots,c_k$, as in the continuous instance.
\item \emph{Buyer probabilities.} They are chosen to equalize the smallest loss over the $k$ nominal regimes of the reserve, again as in the continuous instance. This does not say that the loss is constant in the reserve.
\end{itemize}
Minimizing the value of this instance over its parameters gives a number $\rho_k$. Numerically $\rho_2=0.870617\ldots$, $\rho_3=0.8496333061\ldots$ and $\rho_4=0.838336\ldots$; these decimals are numerical evaluations of the definition, and the statements below about $\rho_3$ and $\rho_4$ do not depend on them. The conjecture of~\cite{Bel26} was that this instance is the worst one among sellers with $k$ costs.

\paragraph{Three costs: the conjecture is true.}
\emph{The upper bound.} $\gamma_3\le\rho_3$, because $\rho_3$ is the value of the three-point instance~\cite{Bel26}.

\emph{The lower bound, step by step.} Scale the largest cost to $1$ and let $\lambda=1-\rho_3$. We have to show that every seller with three costs admits the guarantee $\rho_3$.
\begin{itemize}
\item \emph{Use the canonical reserve.} By Proposition~\ref{prop:canon} it suffices to show that the canonical distribution function stays below one. For a seller with finitely many costs, $N_\lambda$ is given in closed form up to the largest cost, by a recursion from left to right.
\item \emph{Only the values above the largest cost remain.} The values up to the largest cost are protected by the construction. So it suffices to show $N_\lambda(1)\le1$ and the fixed-point inequality at the values $v>1$. This is the reduction of~\cite[Proposition~11]{Bel26}. It leaves two families of inequalities in the three parameters of the seller and the value $v$.
\item \emph{Turn the inequalities into polynomials.} Use coordinates in which the high buyer's profits at the two positive costs are the variables. After multiplication by positive denominators, each family says that one polynomial in four variables is nonnegative on the unit cube.
\item \emph{Prove that the polynomials are nonnegative.} On the diagonal on which the two profits are equal, the polynomial is the slack of the three-point instance, which is nonnegative by the definition of $\rho_3$. Away from the diagonal, nonnegativity is certified by Bernstein subdivision in exact integer arithmetic ($40$ and $49$ boxes).
\end{itemize}
The details of the last two steps are in the supplementary material~\cite{Supp}. The statement $\gamma_3=\rho_3$ is also formalized in Lean~4 with Mathlib~\cite{Lean4,Mathlib}, for sellers with at most three costs and arbitrary buyer distributions, from the definition of the mechanism, including the treatment of ties, to the final statement (theorem \texttt{guarantee3\_eq} in \texttt{lean/BellamMain.lean}, at the three-cost commit of~\cite{Supp}). What is formalized is the equality, with $\rho_3$ given by its definition; its decimal expansion is not a Lean theorem.

\paragraph{Four costs: the conjecture is false.}
\emph{The instance.} Consider the seller with four costs and the buyer with five values of Table~\ref{tab:four}.

\emph{Why checking it is a finite computation.} As the reserve $r$ moves, the welfare $W_r$ changes only when some buyer value changes her bid or is shut out. This happens at finitely many reserves: the costs, the buyer's values, and the reserves at which a buyer value is indifferent between offering the reserve and offering a cost. Between two consecutive such points $W_r$ is constant. For this instance there are seven such points: $0$, $\frac14$, $\frac{2787}{6272}$, $\frac{12}{25}$, $\frac34$, $1$ and $\frac{20}9$; every indifference reserve coincides with a cost or with a buyer value. Evaluating $W_r$ with adverse ties at these points, between them and above the largest, in exact rational arithmetic, gives
\[\sup_r\frac{W_r}{W^\ast}=\frac{4778825234814511301338273}{5702914156402129919923873}=0.8379619794\ldots<\frac{419}{500},\]
attained at $r=0$.

\emph{Comparison with the four-point instance.} On the other hand $\rho_4\ge419/500$. This bound for the four-point family, and the evaluation above, are certified in exact arithmetic and formalized in Lean (theorem \texttt{counterexample\_below\_rho4} in \texttt{lean/Bellam4Rho.lean}, at the four-cost commit of~\cite{Supp}). The inequality that is proved is the weak one. Since the instance above is strictly below $419/500$, still $\gamma_4<\rho_4$.

\emph{Why a fifth buyer value helps the adversary.} With four costs the buyer with value $c_3$ shades too: under a low reserve she offers the reserve and misses the cost $c_2$, and she stops doing so at a reserve strictly between $w$ and $c_2$. A fifth buyer value at that reserve, $\frac{2787}{6272}$, makes the instance worse than every instance of the four-point family.

\begin{table}[ht]
\centering\small
\begin{tabular}{lcccc}
\toprule
cost & $0$ & $12/25$ & $3/4$ & $1$\\
$\Pr[c\le\cdot]$ & $44/71$ & $275/392$ & $44/53$ & $1$\\
\bottomrule
\end{tabular}\qquad
\begin{tabular}{lccccc}
\toprule
value & $1/4$ & $2787/6272$ & $12/25$ & $3/4$ & $20/9$\\
weight & $\frac{23}{25}$ & $\frac{69134688}{2021818931}$ & $\frac{15975}{25088}$ & $\frac{2783200}{6529017}$ & $1$\\
\bottomrule
\end{tabular}
\caption{A seller with four costs and a buyer with five values (weights before normalization) against which no reserve obtains more than $0.83797$ of the optimal welfare.}
\label{tab:four}
\end{table}

\end{document}